\documentclass[british, 12pt, a4paper]{article}
\usepackage[left=0.8in,top=1in,right=0.8in,bottom=1in,nohead,paperwidth=8.5in, paperheight=11in]{geometry} 
\usepackage[utf8]{inputenc}
\usepackage{fnpct}
\usepackage[dvipsnames]{xcolor} 
\usepackage[colorlinks=true,linkcolor=RoyalBlue, citecolor=RoyalBlue, urlcolor=blue]{hyperref}
\usepackage{geometry}
\usepackage{setspace}  
\usepackage{rotating}  
\usepackage{booktabs} 
\usepackage{adjustbox}  
\usepackage{graphicx,epsfig, color, subcaption}
\usepackage{xcolor}
\usepackage{threeparttable}
\usepackage[capposition=top]{floatrow}
\usepackage{tablefootnote}
\usepackage{bm}
\usepackage[affil-it]{authblk}
\usepackage{natbib}
\usepackage{array}
\usepackage{makecell}
\usepackage{enumitem}
\usepackage{float}
\usepackage{longtable}
\usepackage{multirow}
\usepackage{dsfont}
\usepackage{amsfonts}
\usepackage{amssymb}
\usepackage{etoolbox}
\usepackage[per-mode=symbol]{siunitx}
\usepackage{adjustbox}
\usepackage{pdflscape}
\usepackage{caption}
\usepackage{subcaption}
\usepackage{xcolor}
\usepackage{lscape}
\usepackage{bbm}

\usepackage{titlesec}

\usepackage{amsmath,amssymb,amsthm,amsfonts,amsbsy}
\usepackage{mathrsfs}
\usepackage{libertine} 
\usepackage{bbm} 
\numberwithin{equation}{section} 

\def\i {\mathds{1}}

\def\E {\mathbb{E}}
\def\V {\mathbb{V}}

\def\P {\mathbb{P}}
\def\G {\mathcal{G}}

\def \En {\frac{1}{n}\sum_{i=1}^n}

\newcommand{\Gig}{G_{ig}}
\newcommand{\C}{C_i}
\newcommand{\Gi}{G_i}
\newcommand{\supp}{\operatorname{supp}}
\newcommand{\Cov}{\operatorname{Cov}}
\newcommand{\Na}{\mathcal{N}}
\newcommand{\X}{\mathbf{x}_i}
\newcommand{\dmini}{\mathbf{d}_{-i,t}}
\newcommand{\Dmini}{\mathbf{D}_{-i,t}}
\newcommand{\hi}{h_{it}}

\newcommand{\yit}{Y_{it}}
\newcommand{\ygmindelta}{Y_{i\underline{g}-1}}
\newcommand{\DeltaY}{\Delta Y_{it\underline{g}}}
\newcommand{\Si}{S_{i}}
\newcommand{\Pg}{p_g(\X)}
\newcommand{\PsC}{p_{C}^S(\X) }
\newcommand{\PsG}{p_{g}^S(\X) }
\newcommand{\Pggamma}{p_g(\X;\boldsymbol{\gamma}_g)}

\newcommand{\Pggammahat}{\hat p_g(\X;\hat{ \boldsymbol{\gamma}}_g)}
\newcommand{\PspillG}{p_{g}^S(\X; \boldsymbol{\pi}_g) }
\newcommand{\PspillGhat}{\hat p_{g}^S(\X; \hat{ \boldsymbol{\pi}}_g) }
\newcommand{\PspillGnot}{ p_{g}^S(\X;   \boldsymbol{\pi}_{g0}) }
\newcommand{\PspillC}{p_{C}^S(\X;  \boldsymbol{\pi}_C) }

\newcommand{\PspillChat}{\hat p_{C}^S(\X; \hat{\boldsymbol{\pi}}_C) }
\newcommand{\Lip}{\operatorname{Lip}}
\newcommand{\0}{\boldsymbol{0}}

\theoremstyle{plain}
\newtheorem{assumption}{Assumption}

\numberwithin{intassumption}{assumption}

\newtheorem{theorem}{Theorem}
\newtheorem{corollary}{Corollary}[theorem]
\newtheorem{lemma}[theorem]{Lemma}

\theoremstyle{definition}\newtheorem{example}{Example}

\theoremstyle{definition}
\newtheorem{remark}{Remark}

\vspace{-2cm}  

\title{Difference-in-Differences with Neighbourhood Interference and Cross-Section Dependence
}
\author{  }
\date{November 2026}

\author{Andrea Ciaccio$^a$ $^b$, Elisa Tosetti$^a$\footnote{\footnotesize {\tt e-mail}: andrea.ciaccio.1@unipd.it,    elisa.tosetti@unipd.it. This article was supported by the PRIN project n. P2022BNNEY entitled ``Board Gender Diversity and Resilience of European Firms'' funded by the MUR.}\\
\small{\textit{$^{a}$University of Padua, Department of Economics and Management, Italy}}\\
\small{\textit{$^{b}$Ca' Foscari University of Venice, Department of Economics, Italy}}\\}

\begin{document}

\maketitle

\begin{abstract}
In this paper, we study identification, estimation, and inference in Difference-in-Differences (DiD) settings with multiple time periods, staggered treatment adoption, neighbourhood interference, and residual cross-section dependence. In this context, treatment interference complicates the identification of causal parameters, while residual dependence in potential outcomes can invalidate conventional inference procedures even after spillovers have been accounted for. We develop a DiD framework that identifies four distinct population causal parameters: the average direct effect of treatment in the absence of spillovers, the average joint effect of treatment under spillover exposure, and the average spillover effects on treated and never-treated units. We propose a double inverse-probability-weighting estimator that separately adjusts for selection into treatment timing and selection into spillover exposure. In our framework, we allow the stochastic components of potential outcomes to be weakly dependent across units. We establish the consistency and joint asymptotic normality of our estimators and develop a network-HAC covariance matrix estimator and a spatial HAC Gaussian $\sup$-$t$ bootstrap for pointwise and simultaneous confidence intervals. In a set of Monte Carlo experiments we show that our estimators have small finite-sample bias and  are correctly sized. Finally, we apply our methodology
to evaluate Pay-As-You-Throw municipal waste pricing policies in Emilia-Romagna, Italy. We
find that quantity-based charging reduces residual municipal waste by 70 to 94 kg per-capita in adopting municipalities, while generating positive spatial spillovers on neighbouring
untreated municipalities of 18 to 36 kg per capita (roughly one-fifth to one-half of the direct per-capita reduction in an adopting municipality), consistent with the hypothesis of cross-border waste tourism.
\end{abstract}

\newpage

\section{Introduction}

Standard Difference-in-Differences (DiD) frameworks typically rely on the Stable Unit Treatment Value Assumption (SUTVA) \citep{rubin1980randomization, rubin1990comment}, which rules out interference by requiring potential outcomes to depend solely on own treatment status. In many empirical settings, however, this assumption is implausible because units may respond not only to their treatment but also to treatments assigned to their peers. Such spillovers arise, for example, in environmental regulation, public-health interventions, local fiscal policies and education, where policy effects propagate across municipalities, firms, schools or individuals through geographic, economic, or social  networks. In the presence of such interference, the average treatment effect on the treated is not identified and the conventional DiD estimators are generally inconsistent because they attribute changes in outcomes solely to a unit’s own treatment. In particular, the resulting estimand may reflect both direct treatment effects and spillover effects experienced by treated units. At the same time, control units that are untreated but exposed to treatment in neighbouring units no longer provide a valid counterfactual for treated units. Causal analysis under interference therefore requires defining parameters that distinguish direct treatment effects from spillover effects and establishing conditions for their identification.\newline

A growing literature addresses causal inference under interference. Early DiD developments incorporate spillovers by assuming parametric or correctly specified exposure functions within two-way fixed effects specifications \citep{ delgado2015difference, clarke2017estimating, berg2020handling}. In an experimental setting, \citet{VazquezBare2023} studies the identification and estimation of direct and spillover effects under interference within non-overlapping groups. Subsequent work develops DiD methods that accommodate interference, staggered treatment adoption, and heterogeneous treatment effects. \citet{Butts2021} uses distance rings to estimate how spillovers vary with proximity to treated units and adapts the imputation approach of \citet{Borusyak2021} to account for local spillovers under staggered adoption. Building on the fully interacted regression approach of \citet{Wooldridge2021}, \citet{Fiorini2024} identify the direct effect on the treated under the restrictions that spillovers cease once a unit is treated and that some never-treated units remain unexposed. \citet{ciaccio2025environmental} extend the chained DiD approach of \citet{Bellegoetal2025} to accommodate interference in unbalanced panels. They chain short differences within exposure groups to identify exposure-specific group-time effects, including the additional effect of spillover exposure on treated units. \citet{Huber2026} uses multiple pre-treatment periods to extrapolate counterfactual trends within groups, even when no unexposed comparison group is available. Separating direct and spillover effects additionally requires conditional spillover homogeneity and common support in exposure. He proposes doubly robust estimators based on double machine learning. Closest to our work, \citet{xu2025} develops a finite-population DiD framework for two periods and proposes doubly robust estimators of the direct effect on the treated at a given exposure level. The inference results rely on $\psi$-dependence derived from \textit{approximate neighbourhood interference} \citep{leung2022causal} and spatial $\alpha$-mixing of the underlying shocks. \citet{Xu2026AEA} extends the analysis to panels with multiple post-treatment periods and potentially staggered adoption.\newline 
 
 Incorporating interference may not, however, eliminate all forms of dependence across potential outcomes. Cross-section dependence in potential outcomes may arise not only from interference but also from unobserved determinants that remain correlated across units, even conditional on treatment assignments, spillover exposure, and observed covariates. For example, neighbouring municipalities may be jointly affected by meteorological conditions, the diffusion process of pollution, health-care supply shocks, or other common and spatially propagated disturbances that are unrelated to the causal transmission of the policy. Accounting for interference may therefore be sufficient to define and identify the relevant causal effects, yet inference may remain invalid if residual outcome dependence is ignored.\newline

In this paper, we develop a DiD framework that identifies and estimates causal effects under interference and delivers valid inference under residual weak cross-section dependence. We contribute to the literature on Difference-in-Differences with interference along several dimensions. First, we develop a staggered-adoption framework that
recovers a set of policy-relevant causal parameters. For each treatment cohort and post-adoption period, we identify both the average direct effect of own treatment in the absence of spillovers and the average joint effect of own treatment and spillover exposure; contrasting the two isolates the incremental average spillover effect on treated units. For never-treated units, we identify the spillover effect of exposure in each period from the first adoption onwards. These parameters are defined for the entire treatment cohort or the entire never-treated population, irrespective of realised exposure. Because spillovers from earlier adopters can affect later-adopting cohorts before their own treatment begins, we use the period preceding the first adoption as a common baseline. Our identification strategy relies on two conditional parallel trends assumptions. The first equates mean untreated, unexposed outcome changes between each treatment cohort and the never-treated group, while the second equates mean outcome changes from the common baseline across ever-exposed and never-exposed units, separately within each treatment cohort and within the never-treated group.
To estimate these parameters, we propose a \textit{double inverse-probability-weighting (double-IPW)} approach that adjusts separately for selection into treatment and selection into spillover exposure. Building on the group-time IPW comparison of \citet{Callaway2021}, a first set of weights reweights never-treated units to match the covariate distribution of the relevant treatment cohort. A second set of weights then adjusts for spillover exposure within each treatment cohort and within the never-treated group, standardising the mean outcome changes of each exposure subgroup to the covariate distribution of the group as a whole. Importantly, the treatment and exposure propensity-score models may depend on different
covariate sets, reflecting the fact that the determinants of policy adoption
can differ from the geographic or economic characteristics governing exposure
to other units' treatments. In our framework, we allow the stochastic components of the potential
outcomes to be weakly dependent across units, accommodating settings in which
outcomes remain cross-sectionally correlated even after conditioning on
treatment, exposure, and observed covariates. Under this dependence
structure, we establish joint asymptotic normality of the group-time
estimators and develop inferential procedures that explicitly account for
cross-section dependence. Specifically, we construct network-HAC covariance
matrix estimators and a network-HAC Gaussian $\sup$-$t$ bootstrap to deliver
valid pointwise confidence intervals and simultaneous confidence bands for
the group-time causal effects. Compared with \citet{xu2025}, our framework
therefore accommodates staggered treatment adoption, targets
population-level direct and spillover effects (complementing their
exposure-specific parameters), and delivers valid inference under residual
weak cross-section dependence. In Monte Carlo experiments with spatial dependence in both outcomes and
covariates, our estimators exhibit small finite-sample bias, and the
empirical size of both pointwise and simultaneous tests approaches the
nominal level as the sample size increases. Finally, we illustrate our
methodology through an empirical application evaluating the adoption of
Pay-As-You-Throw (PAYT) municipal waste pricing policies across
municipalities in Emilia-Romagna, Italy. Our estimates show that
quantity-based charging substantially reduces residual waste per capita in
adopting municipalities, while generating positive spillover effects on
neighbouring untreated municipalities, consistent with cross-border waste
displacement.\newline

Our setup typically involves a fixed collection of interconnected units—such as municipalities, regions, schools, or health-care markets. In such applications, the researcher usually observes the entire set of units of interest rather than a random sample drawn from a larger superpopulation, and the links governing spillover transmission and outcome dependence are defined on this specific network of units, making an i.i.d.\ sampling framework unnatural. Accordingly, in this paper, we adopt a conditional finite-population perspective. Under this approach, the population, pre-treatment covariates, and their relative location
in space  are treated as fixed, while randomness arises from the treatment assignment mechanism and the potential outcomes  \citep[for further details we refer to the conditional inference framework of][]{Abadie2014, Jin2024}. The policy-relevant objects are instead average causal effects for the population of units under study. This perspective is particularly useful under interference, as conditioning on the relative location of units retains the cross-sectional structure through which spillovers may arise, while conditioning on covariates allows treatment and spillover propensities to vary systematically across units. At the same time, treating potential outcomes as stochastic—rather than adopting a purely design-based framework with fixed potential outcomes \citep[e.g., see][]{abadie2020sampling}—allows us to accommodate weak cross-section dependence in unobserved outcome determinants and to account for the resulting uncertainty in inference. Large-sample approximations are obtained through a sequence of expanding finite populations, with the number of units diverging while the time dimension remains fixed. \newline

Our framework differs in several important respects from recent contributions, most notably \citet{xu2025, Xu2026AEA}. Whereas \citet{xu2025, Xu2026AEA} target causal effects conditional on a specific realized exposure level, our estimands capture direct and spillover effects averaged over the entire treatment cohort (or never-treated population) irrespective of realized post-treatment exposure status, yielding an exact decomposition of the total effect on treated units into a direct component and a spillover component. Moreover, rather than relying on outcome regression with fixed distance rings \citep{Butts2021, Fiorini2024} or extrapolating multi-period pre-trends under i.i.d.\ sampling \citep{Huber2026}, we achieve semiparametric identification via separate treatment and spillover propensity scores while allowing for residual cross-section dependence in potential outcomes. Finally, whereas \citet{xu2025} relies on spatial $\alpha$-mixing over regular random fields \citep{JENISH2009, jenish2012} and an i.i.d.\ multiplier bootstrap, network $\psi$-dependence accommodates irregular network topologies and spatial autoregressive processes, and our HAC Gaussian bootstrap accounts directly for residual network dependence when conducting simultaneous inference across cohorts and time periods. \newline

The rest of the paper is structured as follows. In \hyperref[identification]{Section~\ref{identification}} we define a set of group-time causal parameters and establish nonparametric identification under conditional parallel-trends and overlap conditions that account jointly for treatment timing and spillover exposure. In \hyperref[Estimation]{Section~\ref{Estimation}}  we propose a double inverse-probability-weighting estimator based on separate treatment and spillover propensity scores and show their consistency and joint asymptotic normality. We also propose network-HAC covariance estimators and a Gaussian sup-(t) bootstrap that delivers pointwise confidence intervals and simultaneous confidence bands while accounting for both cross-section network dependence and covariance across group-time effects. In \hyperref[MonteCarlo]{Section~\ref{MonteCarlo}}  we show that our estimators has small bias even for small samples, and have the correct size when using our bootstrap approach that accounts for cross section dependence. In \hyperref[EmpiricalPart]{Section~\ref{EmpiricalPart}} we develop a small empirical exercise to illustrate the usefulness of our procedure with real data. Finally, in hyperref[EmpiricalPart]{Section~\ref{Conclusions}} concludes. 

\paragraph{Notation.}
We use $\E[\cdot]$, $\V(\cdot)$, $\Cov(\cdot)$, and $\P(\cdot)$ for expectation, variance, covariance, and probability, respectively, and $\i\{\cdot\}$ for the indicator function. For a sequence $\{Z_i\}_{i=1}^n$, $\E_n[Z_i]=n^{-1}\sum_{i=1}^n Z_i$ denotes its arithmetic mean over the finite population, and $\lVert Z\rVert=\sqrt{\operatorname{trace}(Z^\prime Z)}$ denotes the Euclidean norm of $Z$. For a finite set $A$, $|A|$ denotes its cardinality. Upper-case letters denote random variables and lower-case letters their realizations, unless otherwise stated. Bold symbols denote vectors and matrices, and a prime denotes transposition. A dot above a function denotes differentiation with respect to its parameter argument; for example, $\dot{p}_g(\X;\boldsymbol{\gamma}_g)=\partial p_g(\X;\boldsymbol{\gamma}_g)/\partial\boldsymbol{\gamma}_g$. Finally, $\|f\|_\infty=\sup_{x}|f(x)|$.

\section{Framework and causal parameters}\label{identification}
\subsection{Framework}\label{Setup}
Consider a panel data set with $T>2$ time periods, indexed by $t=1, \dots, T$, and $n$ cross-section units, indexed by $i = 1, \dots, n$. Let $D_{it}$ denote a binary treatment indicator equal to $1$ if unit $i$ is treated in period $t$, and $0$ otherwise, and $\Dmini$ denote the $(n - 1)$-dimensional vector collecting treatment indicators for all units other than $i$. Lower-case $d_{it}$ and $\dmini$ denote generic realizations of $D_{it}$, and $\Dmini$, respectively. The cross-sectional units are located in a space characterized by a fixed metric of distance $\ell(i,j)$ between units $i$ and $j$, which may represent geographic, economic, or social distance. For any radius $K \geq 0$, define the $K$-neighbourhood of unit $i$ as $\mathcal N(i,K)=\{j:\ell(i,j)\leq K\}$. Units may be affected not only by their own treatment but also by
treatments assigned to other units, for example to units located within a relevant geographic, economic, or social neighbourhood. To summarise the interference structure, we follow \cite{leung2022causal} and introduce an exposure mapping that summarises how other units’ treatments affect unit $i$’s potential outcome in period $t$. Accordingly, let $\hi(\dmini,\X^S)$ denote a generic exposure mapping, where $\X^S$ is a vector of fixed pre-treatment characteristics of unit $i$, that may affect unit $i$'s exposure to other units' treatments. Most of the existing literature requires a correctly specified exposure mapping \citep{verbitsky2012causal, delgado2015difference, clarke2017estimating, berg2020handling}. Instead, for identification, estimation and inference we leave the functional form of $h_{it}(\cdot)$ unspecified and only assume that the researcher observes whether unit $i$ is exposed to spillovers or not in each period (that we define as \textit{interference} or \textit{spillover exposure}). We therefore define the binary exposure indicator as: 

\begin{equation*}
S_{it}=\i\{h_{it}(\dmini,\X^S)\neq 0\}.  
\end{equation*}
where we impose the restriction $h_{it}(\mathbf{0},\X^S)=0$, so that unit $i$ is unexposed to spillovers in any period $t$ in which no other unit is treated. 
For example, exposure may be determined by having at least one treated unit in a geographic neighbourhood, as in $S_{it} = \i\left\{\sum_{j \in \mathcal{N}(i, K) \setminus \{i\}} D_{jt} > 0\right\}$, or by the share of treated neighbours exceeding a given threshold, as in our empirical application. This is only one possible exposure rule; the identification results in \hyperref[Identification]{Section~\ref{Identification}} leave the functional form of $h_{it}(\cdot)$ completely unspecified and do not restrict how spillover exposure is generated across units.\footnote{A mild locality restriction on the exposure mapping will be introduced in Section~\ref{sec_ANI} solely for the asymptotic theory.} We impose the following assumption on the treatment assignment and spillover exposure processes:

\begin{assumption}[\textit{Irreversibility}]\label{as_irreversibility} 
\leavevmode\\[-\baselineskip]

\begin{enumerate}[label=(\alph*), topsep=0pt]
    \item\label{as_irreversibility_treat}
   $D_{i1}=0$ for all $i=1,\dots,n$. For all $t=2,\dots, T$, $D_{it-1}=1$ implies $D_{it}=1$.
    
    \item\label{as_irreversibility_sp}
    $S_{i1}=0$ for all $i=1,\dots,n$. For all $t=2,\dots,T$, $S_{it-1}=1$ implies $S_{it}=1$.
\end{enumerate}
\end{assumption}

We now define potential outcomes. To this end, it is useful to summarize exposure histories by $S_i=\max_{1\leq t\leq T}S_{it}$, distinguishing ever-exposed ($S_i=1$) from never-exposed ($S_i=0$) units.  Let $\Gi$ denote the first treatment period, with $\Gi=\infty$ if the unit is never treated, and define the cohort and never-treated indicators as $\Gig=\i\{\Gi=g\}$ and $\C=\i\{\Gi=\infty\}$, respectively. Further, let $\bar g=\max_{i=1,\dots,n}G_i$ denote the last treatment adoption period in the sample,\footnote{When a never-treated group exists, $\bar g=\infty$; otherwise, $\bar g$ corresponds to the last treatment adoption cohort.} and let $\G=\supp(\Gi)\setminus\{\bar g\}$ denote the support of $\Gi$ excluding $\bar g$. For $g\in\G$ and $s\in\{0,1\}$, let $\yit(g,s)$ denote the potential outcome for unit $i$ at time $t$, where $g$ denotes the first treatment period and $s$ indicates whether the unit belongs to the never-exposed ($s=0$) or ever-exposed ($s=1$) spillover regime.\footnote{Summarising spillover exposure through the time-invariant indicator $S_i=\max_{1\leq t\leq T}S_{it}$ keeps the set of group-time causal estimands parsimonious; when spillover exposure arises after the earliest policy adoption, $S_i=1$ captures post-policy spillover status, while averaging across differences in exposure onset within the ever-exposed group.} We use $g=0$ to denote the absence of own treatment, so that $Y_{it}(0,1)$ and $Y_{it}(0,0)$ denote untreated potential outcomes with and without spillover exposure, respectively. Then, the observed outcome for a generic unit $i$ at time $t$ is given by:
\begin{equation}\label{observed_y}
   \begin{aligned}
Y_{it}=&\; Y_{it}(0,0)\\
    &+\sum_{g \in \mathcal{G}}\Big(\yit(g,0)-\yit(0,0)\Big) \cdot \Gig \cdot(1-\Si)\\
    &+\sum_{g \in \mathcal{G}}\Big(\yit(g,1) -\yit(0,0)\Big) \cdot
    \Gig \cdot \Si \\
    &+\Big(\yit(0,1 )-\yit(0,0)\Big)\cdot C_i \cdot \Si .
    \end{aligned}
\end{equation}

\sloppy Let $\X$ denote a broader $k$-dimensional vector of fixed pre-treatment covariates used for identification, with $\X^S\subseteq\X$. Throughout the paper, we adopt a conditional finite-population perspective. The population of units, their pre-treatment covariates, and the proximity structure $\{\ell(i,j)\}_{i,j=1}^n$ are treated as fixed, while randomness arises from the treatment-assignment mechanism and the potential-outcome generating process
\citep{Abadie2014,Jin2024}. All probabilities and expectations are therefore understood to be conditional on the fixed covariate array and proximity structure. Conditioning on the latter is suppressed throughout to simplify notation.
The generalized propensity score for the treatment can then be defined as $p_{g}(\X)=\P\left(\Gig=1\mid \X, \Gig+C_i=1\right)$, which represents the probability of being first treated in period $g$, conditional on observable characteristics and either belonging to cohort $g$ or being never-treated.\footnote{When using not-yet-treated units as the comparison group, the generalized propensity score takes the form $p_{gs}(\X) = \P\left(\Gig = 1 \mid \X, \Gig + (1 - D_{is})(1 - \Gig) = 1 \right)$. In this case, $p_{gs}(\X)$ denotes the probability of being first treated in period $g$, conditional on observable characteristics and on either belonging to cohort $g$ (i.e., $\Gig = 1$) or being in the group not yet treated at time $s$.} The generalized propensity score for the spillover instead is defined as $\PsG=\P(\Si=1 \mid \X, \Gig=1)$ for units first treated in group $g$, and as $\PsC=\P(\Si=1 \mid \X, \C=1)$ for never-treated units. Throughout the paper, we allow $\PsG\neq \PsC$ to accommodate the possibility that treated and never-treated units face different conditional probabilities of spillover exposure.

\subsection{Parameters of interest}\label{causal_parameters}

In the presence of interference, the causal impact of a policy can be characterized by multiple causal parameters beyond the conventional average treatment effect on the treated. In fact, units may not only be affected by their own treatment but also by treatments assigned to neighbouring units. We distinguish these effects through four causal parameters, defined for treated cohorts and never-treated units, irrespective of their realized exposure status. For units first treated in period $g$, the \textit{ATT without interference} is the effect of own treatment in the absence of spillovers:

\begin{equation}\label{ATT0}
ATT_0(g,t)=\frac{\En \E[\Gig\mid\X]\E\left[\yit(g,0)-\yit(0,0)\mid \Gig=1,\X\right]}{\En \E[\Gig\mid\X]}.
\end{equation}
This parameter measures the average treatment effect in the absence of spillovers for units belonging to treatment cohort $g$, irrespective of their realized spillover-exposure status. For units observed under spillover exposure ($S_i=1$), $Y_{it}(g,0)$ represents the counterfactual outcome that would be observed if the unit received the treatment while remaining unexposed to spillovers. Within our conditional finite-population framework with fixed covariates $\X$ \citep{Abadie2014,Jin2024}, weighting each unit's conditional effect by its relative propensity of belonging to cohort $g$, $\E[\Gig\mid\X]/\En\E[\Gig\mid\X]$---rather than averaging with uniform weights $1/n$ across all units in the population as in \citet{xu2025}---ensures that \eqref{ATT0} reflects the covariate profile of the treated cohort and collapses to the classical superpopulation $ATT$ of \citet{Abadie2005} and \citet{Callaway2021} under i.i.d.\ sampling (see \hyperref[app:FP_to_SP]{Appendix~\ref{app:FP_to_SP}} for the formal derivation).

The \textit{ATT with interference} measures the joint effect of own treatment and spillover exposure  relative to the absence of both:
\begin{equation}\label{ATTS}
ATT_S(g,t)=\frac{\En \E[\Gig\mid\X]\E\left[\yit(g,1)-\yit(0,0)\mid \Gig=1,\X \right]}{\En \E[\Gig\mid\X]}.
\end{equation}
This parameter measures the average joint effect of treatment and spillover exposure for units belonging to treatment cohort $g$, irrespective of their realized spillover-exposure status. For units observed without spillover exposure ($S_i=0$), $Y_{it}(g,1)$ represents the counterfactual outcome that would be observed if the unit received the treatment and were also exposed to spillovers.
Comparing the two treated potential outcomes isolates the additional effect of spillover exposure, holding own treatment fixed. Accordingly, we define the \textit{average spillover effect on the treated} as:

    \begin{equation}\label{AST}
AST(g,t)=\frac{\En \E[\Gig\mid\X]\E\left[\yit(g,1)-\yit(g,0)\mid \Gig=1,\X\right]}{\En \E[\Gig\mid\X]}.
\end{equation}

By construction, $ATT_S(g,t)=ATT_0(g,t)+AST(g,t)$. Thus, the joint effect on cohort $g$ decomposes into the treatment effect in the absence of spillovers and the incremental effect of exposure. Spillovers may therefore amplify or offset the effect of own treatment.

The policy may also impact units that never receive treatment. We capture this effect through the \textit{average spillover effect on the never-treated}:    
 
    \begin{equation}\label{ASN}
ASN(t)=\frac{\En \E[\C\mid\X]\E\left[\yit(0,1)-\yit(0,0)\mid \C=1,\X\right]}{\En \E[\C\mid\X]}.
\end{equation}
This parameter measures the average effect of spillover exposure on never-treated units. Unlike $AST(g,t)$, the parameter $ASN(t)$ does not depend on $g$, since never-treated units have no treatment-adoption cohort. 

Together, the four parameters distinguish the effects of own treatment from the spillover effects on treated and never-treated units.

\subsection{Identifying assumptions}\label{Identification}

Identification of our causal parameters must account for both treatment assignment and spillover exposure. For example, identifying $ATT_0(g,t)$ requires recovering the average treatment effect in the absence of spillovers for the entire cohort $g$, irrespective of its realized spillover-exposure status. To this end, we impose conditional parallel trends between treated cohorts and never-treated units, together with additional restrictions across spillover-exposure groups, to identify the counterfactual outcome changes for the entire cohort, irrespective of realized spillover exposure.  Let $\underline{g}= \min_{i=1,\dots,n} G_i$ denote the earliest treatment adoption period in the sample. We impose the following assumptions:\footnote{Following \cite{Callaway2021}, it is possible to allow for anticipation up to $\delta$ periods before $\underline g$ and use $\underline g-\delta-1$, as a common reference period. For simplicity, in this paper we set $\delta=0$ and omit anticipation effects from our framework.}

\begin{assumption}[\textit{Limited Treatment Anticipation}]\label{as_NA}
\begin{align}
\E\left[\yit(g,0)\mid \X,\Gig=1,\Si\right]&=\E\left[\yit(0,0)\mid \X,\Gig=1,\Si\right], \tag{\theassumption.a}\label{as_NA:a}\\
\E\left[\yit(g,1)\mid \X,\Gig=1,\Si\right] &=\E\left[\yit(0,0)\mid \X,\Gig=1,\Si\right], \tag{\theassumption.b}\label{as_NA:b}\\
\E\left[\yit(0,1)\mid \X,\C=1,\Si\right]&=\E\left[\yit(0,0)\mid \X,\C=1,\Si\right]  \qquad\text{a.s.} \tag{\theassumption.c}\label{as_NA:c}
\end{align}
for all $g\in \G,$ and $t$ such that  $t<\underline{g}$. \end{assumption}

\begin{assumption}[\textit{Conditional Parallel Trends}]\label{as_PT}
\begin{equation}
     \E\left[ \yit \left(0,0 \right)- Y_{it-1}\left(0,0 \right)\mid  \X,   \Gig=1\right]=\E\left[\yit\left(0,0 \right)- Y_{it-1}\left(0,0 \right)\mid  \X,  C_i=1 \right]\quad \text{a.s.}
\end{equation}
for all $g\in \G,$ and $t$ such that $t\geq {\underline{g}}$.

\end{assumption}

\begin{assumption}[\textit{Conditional Spillover-adjusted Parallel Trends}]\label{as_PT2}
\footnotesize
\begin{allowdisplaybreaks}\begin{align}
    &\E\left[ \yit \left(0,0 \right)- \ygmindelta\left(0,0 \right)\mid  \X,   C_i=1, \Si=1\right]=\E\left[\yit\left(0,0 \right)- \ygmindelta\left(0,0 \right)\mid  \X, C_i=1, \Si=0 \right],  \tag{\theassumption.a}\label{as_PT2:a}\\
    &\E\left[ \yit \left(g, 0 \right)- \ygmindelta\left(0, 0 \right)\mid  \X,   \Gig=1, \Si=1\right]=\E\left[\yit\left(g,0 \right)- \ygmindelta\left(0,0 \right)\mid  \X, \Gig=1, \Si=0 \right], \tag{\theassumption.b}\label{as_PT2:b}\\
     &\E\left[ \yit \left(g,1 \right)- \ygmindelta\left(0,0 \right)\mid  \X,   \Gig=1, \Si=1\right]=\E\left[\yit\left(g,1 \right)- \ygmindelta\left(0, 0 \right)\mid  \X, \Gig=1, \Si=0 \right], \tag{\theassumption.c}\label{as_PT2:c}\\
    &\E\left[ \yit \left(0,1 \right)- \ygmindelta\left(0, 0 \right)\mid  \X,   C_i=1, \Si=1\right]=\E\left[\yit\left(0,1 \right)- \ygmindelta\left(0,0 \right)\mid  \X, C_i=1, \Si=0 \right] \text{ a.s.} \tag{\theassumption.d}\label{as_PT2:d}
\end{align}\end{allowdisplaybreaks}
\normalsize
for all $g\in \G,$ and $t$ such that $t\geq {\underline{g}}$.
\end{assumption}

\begin{assumption}[\textit{Overlap}]\label{as_Overlap}
There exists $\epsilon>0$ such that, for all $g\in \G$:
\begin{enumerate}[label=(\roman*)]
    \item\label{as_Overlap:i}
    $\E_n[\P(\Gig=1\mid \X)]>\epsilon$, $\E_n[\P(\C=1\mid \X)]>\epsilon$, and $\Pg<1-\epsilon$ a.s.;
    \item\label{as_Overlap:ii}
    $\epsilon<\PsG<1-\epsilon$ a.s.;
    \item\label{as_Overlap:iii}
    $\epsilon<\PsC<1-\epsilon$ a.s.
\end{enumerate}
\end{assumption}

\hyperref[as_NA]{Assumption~\ref*{as_NA}} rules out anticipation of both own treatment and spillover exposure prior to the earliest adoption date $\underline{g}$. For periods $t\geq \underline{g}$ but $t<g$, units in cohort $g$ may already be affected by spillovers generated by neighbouring units treated earlier, and $Y_{ig-1}$ may therefore be contaminated by spillovers. We therefore use $\underline g-1$ as baseline period, at which under our assumptions the relevant potential outcomes coincide in conditional expectation with the untreated and unexposed outcome. This choice requires the identifying restrictions to hold over a longer interval for later cohorts. \hyperref[as_PT]{Assumption~\ref{as_PT}} adapts the standard conditional parallel trends assumption to the interference setting by requiring equal conditional mean changes in the untreated and unexposed potential outcome across units first treated in period $g$ and never-treated units. 
We observe that \hyperref[as_NA]{Assumption~\ref*{as_NA}} and \hyperref[as_PT]{Assumption~\ref*{as_PT}} together are not sufficient to identify our causal parameters. Identification also requires recovering counterfactual changes in potential outcomes for units belonging to treatment and spillover-exposure subgroups in which the corresponding potential outcomes are not observed. \hyperref[as_PT2]{Assumption~\ref*{as_PT2}} addresses this missing source of identification by linking the outcome dynamics of ever-exposed and never-exposed units. Specifically, it requires that, conditional on observed covariates, the average long differences in potential outcomes evolve similarly across spillover-exposure types, separately within each treatment cohort and within the never-treated group. This restriction allows the observed no-spillover outcome path of units with $S_i=0$ to serve as a proxy for the unobserved no-spillover counterfactual of units with $S_i=1$, and viceversa. As a result, treatment and spillover effects can be identified for the full population rather than only for exposure-specific subpopulations. As in conventional DiD settings, the assumption allows both selection on observables and unobservables. However, unlike the standard conditional parallel trends assumption, which only concerns the evolution of untreated and unexposed potential outcomes, \hyperref[as_PT2]{Assumption~\ref*{as_PT2}} also places restrictions on potential outcomes that may already incorporate treatment and spillover effects. Hence, it is a substantively stronger identifying assumption than classical parallel trends.


Lastly, \hyperref[as_Overlap]{Assumption~\ref*{as_Overlap}} is an extension of the common overlap condition made in \cite{Callaway2021}. 

\medskip

\begin{remark}
\hyperref[as_PT2]{Assumption~\ref*{as_PT2}} implies additional homogeneity conditions across spillover-exposure types. In particular, subtracting \eqref{as_PT2:b} from \eqref{as_PT2:c} yields
\begin{equation*}
    \E\!\left[Y_{it}(g,1)-Y_{it}(g,0)\mid \X,G_{ig}=1,S_i=1\right]= \E\!\left[Y_{it}(g,1)-Y_{it}(g,0)\mid \X,G_{ig}=1,S_i=0\right],
\end{equation*}
which states that, conditional on observed covariates, the average spillover effect among treated units is the same for ever-exposed and never-exposed units. Similarly, subtracting \eqref{as_PT2:a} from \eqref{as_PT2:d} gives
\begin{equation*}
    \E\!\left[Y_{it}(0,1)-Y_{it}(0,0)\mid \X,C_i=1,S_i=1\right]=\E\!\left[Y_{it}(0,1)-Y_{it}(0,0)\mid \X,C_i=1,S_i=0\right],
\end{equation*}
implying the analogous homogeneity condition for never-treated units. These restrictions are the key identifying content of \hyperref[as_PT2]{Assumption~\ref*{as_PT2}}. Note that comparing outcome trends across exposure groups in pre-treatment periods can only assess whether ever-exposed ($S_i=1$) and never-exposed ($S_i=0$) units follow parallel baseline trends in the untreated and unexposed outcome $Y_{it}(0,0)$ (as required by \eqref{as_PT2:a}), while the post-treatment homogeneity restrictions in \eqref{as_PT2:b}--\eqref{as_PT2:d} involve treated and exposed potential outcomes and therefore cannot be directly tested using pre-treatment data (see \hyperref[rem:exposure_specific]{Remark~\ref{rem:exposure_specific}} below for identification when \eqref{as_PT2:b}--\eqref{as_PT2:d} are relaxed).
\end{remark}

Note that comparing outcome trends across ever-exposed ($S_i = 1$) and
never-exposed ($S_i = 0$) units in pre-treatment periods ($t < \underline{g}$)
can only assess whether baseline trends in the untreated, unexposed outcome
$Y_{it}(0,0)$ are parallel prior to adoption---that is, the pre-treatment
analogue of (4.a) for never-treated units and of the baseline-trend
component of (4.b)--(4.c) within treated cohorts. Because (4.b)--(4.d)
restrict post-treatment potential outcomes that already incorporate
treatment or spillover effects (and thus embed the effect-homogeneity
conditions above), they cannot be directly tested with pre-treatment data
(see Remark~2 below for exposure-specific parameters that avoid these
homogeneity restrictions).

\subsection{Identification results}\label{Non_param_Ident}

We establish identification of our causal parameters through a double-IPW approach that accounts for treatment timing and spillover exposure. The first weighting step adjusts for differences in the distribution of observed covariates between treated cohort $g$ and never-treated units, allowing the latter to serve as a comparison group. The second weighting step adjusts for differences in spillover exposure within each treatment group, allowing us to recover average potential outcome changes for the entire group from the corresponding exposure-specific subgroups. Both weighting steps are required to identify $ATT_0(g,t)$ and $ATT_S(g,t)$, whereas $AST(g,t)$ and $ASN(t)$ require only the exposure adjustment, since they compare potential outcomes within the same treatment group. For ease of exposition, we use never-treated units as the comparison group. Let $\DeltaY=\yit-\ygmindelta$, and  define the following population representations:
\begin{allowdisplaybreaks}\begin{align}
\label{ATT0estimand}
&ATT_0^{2IPW}(g,t)=\E_n\left[\E\left[\left(w^{G, 1-S}_{ig}-w_{ig}^{C,1-S}\right)\DeltaY\middle|\X\right]\right],\\
\label{ATTSestimand}
&ATT_S^{2IPW}(g,t)=\E_n\left[\E\left[\left(w_{ig}^{G,S}-w_{ig}^{C,1-S}\right)\DeltaY\middle|\X\right]\right],\\
\label{ASTestimand}
&AST^{2IPW}(g,t)=\E_n\left[\E\left[\left(w_{ig}^{G,S}-w_{ig}^{G,1-S}\right)\DeltaY\middle|\X\right]\right],\\
\label{ASNestimand}
&ASN^{2IPW}(t)=\E_n\left[\E\left[\left(w_{iC}^S-w_{iC}^{1-S}\right)\DeltaY\middle|\X\right]\right],
\end{align}\end{allowdisplaybreaks}

where:
\begin{allowdisplaybreaks}\begin{align}
&w_{ig}^{G,S}=\frac{\frac{\Gig\Si}{p^S_g(\X)}}{\E_n\left[\E\left[\frac{\Gig\Si}{p^S_g(\X)}\mid\X\right]\right]},\qquad w_{ig}^{G,1-S}=\frac{\frac{\Gig(1-\Si)}{1-p^S_g(\X)}}{\E_n\left[\E\left[\frac{\Gig(1-\Si)}{1-p^S_g(\X)}\mid\X\right]\right]},\\
&w_{ig}^{C,1-S}=\frac{\frac{\Pg C_i}{1-\Pg}\frac{1-\Si}{1-p^S_C(\X)}}{\E_n\left[\E\left[\frac{\Pg C_i}{1-\Pg}\frac{1-\Si}{1-p^S_C(\X)}\mid\X\right]\right]},\\
&w_{iC}^{S}=\frac{\frac{\C\Si}{p_C^S(\X)}}{\E_n\left[\E\left[\frac{\C\Si}{p_C^S(\X)}\mid\X\right]\right]},\qquad w_{iC}^{1-S}=\frac{\frac{\C(1-\Si)}{1-p_C^S(\X)}}{\E_n\left[\E\left[\frac{\C(1-\Si)}{1-p_C^S(\X)}\mid\X\right]\right]}.
\end{align}\end{allowdisplaybreaks}

The normalization in the above weights ensures that each weighting component has unit sample mean, yielding Hájek-type estimators. The following theorem provides the main identification result of the paper, establishing conditions for the nonparametric point identification of the parameters in \eqref{ATT0}--\eqref{ASN}:

\begin{theorem}\label{Th1}
Let Assumption \ref{as_irreversibility} hold. Then, for each $g\in\G$ and $t$ such that
$t\in\{\underline{g},\ldots,T\}$:

\begin{enumerate}
    \item[(i)] If Assumptions
    \hyperref[as_NA:a]{~\ref*{as_NA:a}},
    \hyperref[as_PT]{~\ref*{as_PT}},
    \hyperref[as_PT2]{~\ref*{as_PT2:a}}, \ref{as_PT2:b}, and
    \hyperref[as_Overlap]{~\ref*{as_Overlap}} hold, then for all $t\geq g$:
    \begin{equation*}
        ATT_0(g,t)=ATT_0^{2IPW}(g,t).
    \end{equation*}

    \item[(ii)] If Assumptions
    \hyperref[as_NA:b]{~\ref*{as_NA:b}},
    \hyperref[as_PT]{~\ref*{as_PT}},
    \hyperref[as_PT2:a]{~\ref*{as_PT2:a}}, \ref{as_PT2:c}, and
    \hyperref[as_Overlap]{~\ref*{as_Overlap}} hold, then for all $t\geq g$:
    \begin{equation*}
        ATT_S(g,t)=ATT_S^{2IPW}(g,t).
    \end{equation*}

    \item[(iii)] If Assumptions \hyperref[as_NA:a]{~\ref*{as_NA:a}} 
   and~\ref{as_NA:b},
    \hyperref[as_PT2:b]{~\ref*{as_PT2:b}} and~\ref{as_PT2:c}, and
    conditions~\ref{as_Overlap:i}--\ref{as_Overlap:ii} of Assumption
    \hyperref[as_Overlap]{~\ref*{as_Overlap}} hold, then  for all $t\geq g$:
    \begin{equation*}
        AST(g,t)=AST^{2IPW}(g,t).
    \end{equation*}

    \item[(iv)] If Assumption \hyperref[as_NA:c]{~\ref*{as_NA:c}},
    \hyperref[as_PT2:a]{~\ref*{as_PT2:a}} and ~\ref{as_PT2:d} , and conditions~\ref{as_Overlap:i} and~\ref{as_Overlap:iii} of
    \hyperref[as_Overlap]{Assumption~\ref*{as_Overlap}} hold, then: 
    \begin{equation*}
        ASN(t)=ASN^{2IPW}(t).
    \end{equation*}
\end{enumerate}
\end{theorem}
The identifying conditions are parameter-specific: each estimand requires only those conditions associated with its underlying potential-outcome contrast. This matters because some parameters can remain identified even when the conditions required for others fail. The proof of the theorem is provided in \hyperref[Appendix_A]{Appendix~\ref{Appendix_A}}.

\begin{remark}[\it Exposure-specific identification] 
\label{rem:exposure_specific}

\hyperref[as_PT2]{Assumption~\ref{as_PT2}} is needed to recover causal effects for the full treatment cohort or the full never-treated population. Without this assumption, the causal parameters can still be defined and identified, under the remaining identifying conditions, for subpopulations defined by a given spillover-exposure status ($\Si=0$ or $\Si=1$). For example, if one drops \hyperref[as_PT2]{Assumption~\ref*{as_PT2}}, one can still identify the direct treatment effect among never-exposed treated units,
\begin{equation*}
    \frac{\En \E[\Gig(1-\Si)\mid\X]\E\left[\yit(g,0)-\yit(0,0)\mid \Gig=1,\Si=0,\X\right]}{\En \E[\Gig(1-\Si)\mid\X]}.
\end{equation*}
Such exposure-specific parameters are analogous to those considered in the existing literature  on DiD with interference \citep{Butts2021,Fiorini2024,ciaccio2025environmental}.  Analogous exposure-specific effects can be defined for the other causal contrasts. \hyperref[as_PT2]{Assumption~\ref*{as_PT2}} provides the additional conditions needed to extend identification from exposure-specific effects to the full-population parameters in \eqref{ATT0}--\eqref{ASN}.
\end{remark}

Notice that in the absence of interference ($\Si=0$ for all $i=1, \dots, n$), our framework collapses to the standard staggered DiD setup: $ATT_0(g,t)$ coincides with the conventional group-time average treatment effect $ATT(g,t)$ of \cite{Callaway2021}, and the double-IPW representation in \eqref{ATT0estimand} reduces to their standard IPW formula (with $\underline{g}-1$ replacing the cohort-specific reference period $g-1$). Moreover, once the parameters in \eqref{ATT0}--\eqref{ASN} are identified, they can be 
combined using aggregation schemes analogous to those in \cite{Callaway2021}, 
allowing the researcher to summarize overall effects or study heterogeneity 
along specific dimensions. A discussion of these aggregation schemes is provided in \hyperref[Appendix_B]{Appendix~\ref{Appendix_B}}.

\section{Estimation and inference}\label{Estimation}

\subsection{Double-IPW estimators}
We now construct feasible estimators from the population representations in \hyperref[Non_param_Ident]{Section~\ref{Non_param_Ident}}, using parametric specifications for treatment and exposure propensity scores. Besides being convenient in applications, this choice provides a tractable framework for deriving the asymptotic properties of the proposed estimators under network dependence.\footnote{
While we focus on parametric specifications for the treatment and spillover propensity scores, our framework can be extended to machine-learning first-step estimators. Following the double/debiased machine-learning literature \citep{Chernozhukov2018, Chang2020, Huber2026}, one can augment our double-IPW weights with conditional outcome-regression models for $\mathbb{E}[\Delta Y_{it\underline{g}} \mid \mathbf{x}_i, G_i, S_i]$ to construct Neyman-orthogonal (doubly robust) score functions. Because orthogonal scores are locally insensitive to first-step estimation error, they allow both the propensity scores and the outcome regressions to be estimated via flexible machine-learning methods (e.g., Lasso, random forests, or boosting).}

Let $\hat p_g(\cdot;\hat{\boldsymbol{\gamma}}_g)$, $\hat p_g^S(\cdot;\hat{\boldsymbol{\pi}}_g)$, and $\hat p_C^S(\cdot;\hat{\boldsymbol{\pi}}_C)$ denote parametric estimators of $p_g(\cdot)$, $p_g^S(\cdot)$, and $p_C^S(\cdot)$, respectively,  estimated on the corresponding subsamples $\{i: \Gig+\C=1\}$, $\{i: \Gig=1\}$, and $\{i: \C=1\}$ (e.g., via maximum likelihood), and potentially relying on distinct subsets of covariates in $\X$. Substituting these estimates into the identification formulas yields the following estimators:

\begin{allowdisplaybreaks}\begin{align}
\label{ATT0estimator}
&\widehat{ATT}_0^{2IPW}(g,t)=\E_n\left[\left(\hat w_{ig}^{G,1-S}-\hat w_{ig}^{C,1-S}\right)\DeltaY\right],\\
\label{ATTSestimator}
&\widehat{ATT}_S^{2IPW}(g,t)=\E_n\left[\left(\hat w_{ig}^{G,S}-\hat w_{ig}^{C,1-S}\right)\DeltaY\right],\\
\label{ASTestimator}
&\widehat{AST}^{2IPW}(g,t)=\E_n\left[\left(\hat w_{ig}^{G,S}-\hat w_{ig}^{G,1-S}\right)\DeltaY\right],\\
\label{ASNestimator}
&\widehat{ASN}^{2IPW}(t)=\E_n\left[\left(\hat w_{iC}^{S}-\hat w_{iC}^{1-S}\right)\DeltaY\right],
\end{align}\end{allowdisplaybreaks}
where the normalized estimated weights are
\begin{allowdisplaybreaks}\begin{align}
&\hat w_{ig}^{G,S}=\frac{\frac{\Gig\Si}{\PspillGhat}}{\E_n\left[\frac{\Gig\Si}{\PspillGhat}\right]},\qquad \hat w_{ig}^{G,1-S}=\frac{\frac{\Gig(1-\Si)}{1-\PspillGhat}}{\E_n\left[\frac{\Gig(1-\Si)}{1-\PspillGhat}\right]},\qquad \hat w_{ig}^{C,1-S}=\frac{\frac{\Pggammahat C_i}{1-\Pggammahat}\frac{1-\Si}{1-\PspillChat}}{\E_n\left[\frac{\Pggammahat C_i}{1-\Pggammahat}\frac{1-\Si}{1-\PspillChat}\right]}, \label{estimatedweightsa}\\
&\hat w_{iC}^{S}=\frac{\frac{\C\Si}{\PspillChat}}{\E_n\left[\frac{\C\Si}{\PspillChat}\right]},\qquad \hat w_{iC}^{1-S}=\frac{\frac{\C(1-\Si)}{1-\PspillChat}}{\E_n\left[\frac{\C(1-\Si)}{1-\PspillChat}\right]}. \label{estimatedweightsb}
\end{align}\end{allowdisplaybreaks}

 The group-time estimators in \eqref{ATT0estimator}--\eqref{ASNestimator} can also be aggregated to estimate lower-dimensional summary parameters; estimation and inference for aggregated effects are discussed in \hyperref[Appendix_B]{Appendix~\ref{Appendix_B}}.

\begin{remark}[\it Non-degenerate exposure cells]
\label{rem:thinness}
The normalized weights in \eqref{estimatedweightsa}--\eqref{estimatedweightsb} are well defined only if each treatment--exposure cell entering the corresponding estimator is nonempty. \hyperref[as_Overlap]{Assumption~\ref{as_Overlap}} guarantees positive assignment probabilities, but does not ensure positive realized cell counts. Hence, if a required cell is empty, the corresponding normalized weight and estimator are undefined.
\end{remark}

\subsection{Approximate neighbourhood interference}\label{sec_ANI}
To establish the asymptotic properties of the proposed estimators, we first characterize how dependence across units arises from treatment interference and from the stochastic components of potential outcomes.

Let $\mathbf D=(\mathbf D_1,\ldots,\mathbf D_n)$ denote the $T \times n$ treatment-assignment matrix, where $\mathbf D_i=(D_{i1}, \dots, D_{iT})'$ is unit $i$'s treatment-history vector, and let $\zeta_{it}$ collect the stochastic, possibly multivariate, factors independent of $\mathbf D$ and affecting the potential-outcome path of unit $i$. We write the potential outcome of unit $i$ at time $t$ as $Y_{it}(\mathbf D,\zeta_{it})$. This notation is used only to study the dependence structure of potential outcomes; elsewhere, we retain the notation $Y_{it}(g,s)$ introduced in \hyperref[causal_parameters]{Section~\ref*{causal_parameters}}.\newline

Conditional on the fixed covariates and proximity structure, we maintain that the individual treatment adoption timings $\{G_i\}_{i=1}^n$ are independently distributed across units (though not necessarily identically distributed). In contrast, spillover exposure $S_i$ is inherently cross-sectionally dependent, as it reflects the treatment decisions of neighbouring units. Accordingly, we impose a locality condition on the observed spillover-exposure indicator. 

\begin{assumption}[\textit{Locality of spillover exposure}]\label{as_exp_map}
There exists a finite integer $K$, independent of $n$, such that, for every $n$ and $i$, and for any two treatment-assignment paths $\mathbf d=(\mathbf d_1,\ldots,\mathbf d_n)$ and $\mathbf d'=(\mathbf d_1',\ldots,\mathbf d_n')$ satisfying $\mathbf d_j=\mathbf d_j'$ for all $j\in\mathcal N(i,K)$, we have $S_i(\mathbf d)=S_i(\mathbf d')$.
\end{assumption}

\hyperref[as_exp_map]{Assumption~\ref{as_exp_map}} is not needed for identification or for the construction of the estimators, while it is required for asymptotic analysis, where it ensures that perturbing treatment histories outside $\mathcal N(i,K)$ leaves the ever-exposed indicator $S_i$ unchanged. Since unit $i$'s own treatment history is also preserved, the corresponding IPW weights remain unchanged. We now introduce the notion of \textit{approximate neighbourhood interference}. This condition controls the sensitivity of potential outcomes to treatment assignments of increasingly distant units, while holding  $\zeta_{it}$ fixed. 

Let $\mathbf D^\ast=(\mathbf D_1^\ast,\ldots,\mathbf D_n^\ast)$ be an independent copy of $\mathbf D$, thus with the same joint distribution but independent of $\mathbf D$, conditional on the fixed covariates and proximity structure. For any unit $i$ and radius $s\ge 0$, define $\mathbf D_{\Na(i,s)}=(\mathbf D_{j}:j\in\Na(i,s))$ and $\mathbf D_{-\Na(i,s)}=(\mathbf D _{j}:j\notin\Na(i,s))$ and consider the perturbed assignment path:
\begin{equation*}
\mathbf D^{(i,s)}=\left(\mathbf D_{\Na(i,s)},\mathbf D^\ast_{-\Na(i,s)}\right).
\end{equation*}
Thus, $\mathbf D^{(i,s)}$ preserves the entire treatment histories of units within the $s$-neighbourhood of unit $i$, while independently redrawing those of units outside that neighbourhood. Let $Y_{it}(\mathbf D^{(i,s)},\zeta_{it})$ be the potential outcome under the perturbed assignment path, while holding $\zeta_{it}$ fixed. Define
\begin{equation}\label{theta_ani}
\theta_{t,n,s}=\max_{i}\E\left[\left|Y_{it}(\mathbf D,\zeta_{it})-Y_{it}(\mathbf D^{(i,s)},\zeta_{it})\right|\right].
\end{equation}
We assume:
\begin{assumption}[\textit{Approximate Neighbourhood Interference}]\label{as_ANI}
$\sup_{n,t}\theta_{t,n,s}\to0\qquad\text{as }s\to\infty$.
\end{assumption}

\hyperref[as_ANI]{Assumption~\ref{as_ANI}} requires the influence of increasingly distant treatment assignments on potential outcomes to vanish asymptotically, without requiring the $K$-neighbourhood exposure mapping used to construct $S_i$ to fully characterize the underlying interference structure. Thus, assignments outside the neighbourhood entering the exposure mapping may still affect outcomes, provided that their influence becomes negligible as the distance from unit $i$ increases. The assumption does not restrict the cross-section dependence of the stochastic potential-outcome process, which will be addressed below when deriving the asymptotic distribution of the estimators.

Since our estimators depend on outcome changes from the baseline, to control their sensitivity to distant treatment assignments, we need to bound the effect of perturbing assignments on both the period-$t$ and baseline outcomes. Let
\begin{equation}\label{theta_delta}
\theta_{t,n,s}^{\Delta}=\theta_{t,n,s}+\theta_{\underline{g}-1,n,s}.
\end{equation}
By the triangle inequality,
\begin{equation*}
\max_i \E\!\left[\left|\left\{Y_{it}(\mathbf D,\zeta_{it})-Y_{i\underline g-1}(\mathbf D,\zeta_{i\underline g-1})\right\}-\left\{Y_{it}(\mathbf D^{(i,s)},\zeta_{it})-Y_{i\underline g-1}(\mathbf D^{(i,s)},\zeta_{i\underline g-1})\right\}\right|\right]\leq\theta_{t,n,s}^{\Delta}.
\end{equation*}
Because $T$ is fixed and \hyperref[as_ANI]{Assumption~\ref*{as_ANI}} holds uniformly over $t$, $\sup_n\theta_{t,n,s}^{\Delta}\to0$ as $s\to\infty$, it immediately implies that $\sup_{n,t}\theta_{t,n,s}^{\Delta}\to0$ as $s\to\infty$, thus extending the sensitivity bound from outcome levels to the long differences entering the estimators.

\subsection{Residual cross-section dependence}

A central feature of our asymptotic framework is that potential outcomes may remain cross-sectionally dependent even after conditioning on treatment assignments, spillover exposure, and observed covariates. This dependence is conceptually distinct from policy interference: while interference captures the causal transmission of treatments across interconnected units, residual cross-section dependence arises from unobserved, spatially correlated shocks (e.g., local macroeconomic conditions, environmental factors, or common regional shocks). In a purely design-based setting with fixed potential outcomes, such as \citet{leung2022causal}, cross-sectional dependence in the observed outcomes is entirely driven by the randomness of treatment assignments over the network. In contrast, under our conditional finite-population perspective, potential outcomes incorporate stochastic disturbances whose cross-sectional dependence must be accounted for to ensure valid asymptotic inference.

We formalize this residual dependence structure using the notion of $\psi$-dependence introduced by \citet{DOUKHAN1999313}, extended to network settings by \citet{Kojevnikov2021}, and applied to causal inference under interference by \citet{leung2022causal}. Roughly speaking, $\psi$-dependence requires that the covariance between bounded Lipschitz transformations of observations associated with two sets of units decays to zero as the network distance between those sets diverges. 

For any two subsets $H', H'' \subseteq \{1, \dots, n\}$, let 
\begin{equation*}
\ell(H', H'') = \min\{\ell(i, j) : i \in H', j \in H''\}
\end{equation*}
denote the distance between the two sets in the network metric $\ell(\cdot, \cdot)$. For positive integers $h', h''> 0$ and distance $s>0$, define the collection of pairs of subsets of sizes $h'$ and $h''$ separated by at least distance $s$:
\begin{equation}\label{def_Pn_sets}
\mathcal{P}_n(h', h''; s) = \left\{(H', H'') : H', H'' \subseteq \{1, \dots, n\}, |H'| = h', |H''| = h'', \ell(H', H'') \ge s\right\}.
\end{equation}

Recall from \hyperref[sec_ANI]{Section~\ref{sec_ANI}} that $\zeta_{it}$ collects the stochastic unobserved factors affecting unit $i$'s potential outcome $Y_{it}(\mathbf{D}, \zeta_{it})$ at time $t$. Let $\boldsymbol{\zeta}_i := (\zeta_{i1}, \dots, \zeta_{iT})'$ denote the full vector collecting unit $i$'s shocks across all periods, and for any subset $H \subseteq \{1, \dots, n\}$, let $\boldsymbol{\zeta}_H = (\boldsymbol{\zeta}_i : i \in H)$. Further, let $\mathcal{L}_h^\zeta$ denote the class of bounded Lipschitz functions defined on the support of $\boldsymbol{\zeta}_H$ (with $|H| = h$) and taking values in $\mathbb{R}$.
The long difference between period $t$ and the common baseline period $\underline{g}-1$ is therefore a function of the treatment path $\mathbf{D}$ and the shock trajectory $\boldsymbol{\zeta}_i$:
\begin{equation}\label{long_diff_def}
\Delta Y_{it\underline{g}}(\mathbf{D}, \boldsymbol{\zeta}_i) = Y_{it}(\mathbf{D}, \zeta_{it}) - Y_{i,\underline{g}-1}(\mathbf{D}, \zeta_{i,\underline{g}-1}).
\end{equation}
We formalize the weak dependence of the outcome shocks in the following assumption:

\begin{assumption}[\textit{Weak Dependence of Outcome Shocks}]\label{as_shocks} Suppose:
\begin{enumerate}[label=(\roman*), topsep=0pt]
    \item\label{as_shocksi} The triangular array of vectors $\{\boldsymbol{\zeta}_i\}_{i=1}^n$ is $\psi$-dependent in the sense of \citet{Kojevnikov2021}: there exist nonnegative dependence coefficients $\widetilde{\theta}_{n,s}^\zeta$ satisfying $\sup_n \widetilde{\theta}_{n,s}^\zeta \to 0$ as $s \to \infty$ such that
    \begin{equation}\label{psi_shocks_bound}
    \left|\Cov\left(f'(\boldsymbol{\zeta}_{H'}), f''(\boldsymbol{\zeta}_{H''})\right)\right| \le \psi_{h',h''}(f', f'')\,\widetilde{\theta}_{n,s}^\zeta,
    \end{equation}
    for all $n$, positive integers $h', h'', s > 0$, $(H', H'') \in \mathcal{P}_n(h', h''; s)$, $f' \in \mathcal{L}_{h'}^\zeta$, and $f'' \in \mathcal{L}_{h''}^\zeta$, where the functional $\psi_{h',h''}$ is defined by
    \begin{equation}\label{psi_functional_def}
    \psi_{h',h''}(f', f'') := 2\left(\|f'\|_\infty \|f''\|_\infty + h'\|f''\|_\infty \Lip(f') + h''\|f'\|_\infty \Lip(f'')\right).
    \end{equation}
    
    \item \label{as_shocksii} There exists a finite constant $L_\Delta < \infty$ such that, uniformly over $n$, $i$, admissible $(g, t)$, treatment-path realizations $\mathbf{d} \in \operatorname{supp}(\mathbf{D})$, and shock realizations $\mathbf{z}_i, \mathbf{z}_i^\dagger \in \operatorname{supp}(\boldsymbol{\zeta}_i)$,
    \begin{equation}\label{Lipschitz_long_diff}
    \left|\Delta Y_{it\underline{g}}(\mathbf{d}, \mathbf{z}_i) - \Delta Y_{it\underline{g}}(\mathbf{d}, \mathbf{z}_i^\dagger)\right| \le L_\Delta \|\mathbf{z}_i - \mathbf{z}_i^\dagger\|.
    \end{equation}  
\end{enumerate}
\end{assumption}

Condition (i) controls the spatial persistence of the unobserved shock vector $\boldsymbol{\zeta}_i$ across distant network subsets. Condition (ii) is a mild smoothness restriction requiring potential-outcome long differences to be Lipschitz continuous in the shock realizations for any fixed treatment path (which holds with $L_\Delta = \sqrt{2}L_Y$ whenever the level potential outcomes $Y_{it}$ are Lipschitz in the period-$t$ shock with constant $L_Y$). Condition \eqref{Lipschitz_long_diff} is used in the proof of Theorem~\ref{thm_oracle_psi} to transfer the $\psi$-dependence of the primitive shock array $\{\boldsymbol{\zeta}_i\}_{i=1}^n$ to the individual oracle score contributions, ensuring that each score is a Lipschitz transformation of $\boldsymbol{\zeta}_i$ conditional on treatment assignments.

We observe that the notion of $\psi$-dependence is more general than classical mixing concepts for spatial random fields \citep[e.g.,][]{JENISH2009, jenish2012}. In a related DiD framework with interference, \citet{xu2025} imposes spatial $\alpha$-mixing directly on the joint field of treatments and outcomes. In contrast, our combination of approximate neighbourhood interference and $\psi$-dependence holds on general network graphs and accommodates standard spatial processes. To illustrate this, the following example introduces a familiar spatial outcome process generating residual cross-sectional dependence that satisfies \hyperref[as_shocks]{Assumption~\ref{as_shocks}}.

\begin{example}[Spatial Autoregressive Residuals]\label{ex_sar}
Consider the vector of untreated potential outcomes in the absence of spillovers at period $t$, $\mathbf{Y}_t(0, 0) = (Y_{1t}(0, 0), \dots, Y_{nt}(0, 0))'$, generated by the reduced form of a spatial autoregressive (SAR) model:
\begin{equation}\label{sar_y00}
\mathbf{Y}_t(0, 0) = (\mathbf{I}_n - \rho_Y \mathbf{W})^{-1} \left[ \boldsymbol{\alpha} + \eta_t \mathbf{1}_n + f(\mathbf{x}, \boldsymbol{\beta}) + \boldsymbol{\varepsilon}_t \right],
\end{equation}
where $|\rho_Y| < 1$, $\mathbf{W}$ is an $n \times n$ row-normalized spatial-weights matrix, $\mathbf{I}_n$ is the $n \times n$ identity matrix, $\mathbf{1}_n = (1, \dots, 1)'$ is an $n \times 1$ vector of ones, $\boldsymbol{\alpha} = (\alpha_1, \dots, \alpha_n)'$ collects fixed unit-specific unobserved heterogeneity, $\eta_t$ is a common time effect, $\mathbf{x}$ collects predetermined covariates, and $\boldsymbol{\varepsilon}_t = (\varepsilon_{1t}, \dots, \varepsilon_{nt})'$ collects time-varying idiosyncratic innovations, that we assume to be independent across units and satisfy standard moment conditions. The reduced-form stochastic disturbance vector
\begin{equation*}
\widetilde{\boldsymbol{\varepsilon}}_t = (\mathbf{I}_n - \rho_Y \mathbf{W})^{-1} \boldsymbol{\varepsilon}_t
\end{equation*}
is cross-sectionally correlated due to the spatial multiplier $(\mathbf{I}_n - \rho_Y \mathbf{W})^{-1} = \sum_{k=0}^\infty \rho_Y^k \mathbf{W}^k$. For post-treatment periods $t\geq g$ (with potential outcomes coinciding with $\mathbf{Y}_t(0,0)$ for $t < \underline{g}$), the remaining potential outcome vectors are given by:
\begin{align}
\mathbf{Y}_t(0, 1) &= \mathbf{Y}_t(0, 0) + \lambda_C \mathbf{1}_n + \widetilde{\boldsymbol{\nu}}_t - \widetilde{\boldsymbol{\varepsilon}}_t, \label{sar_y01} \\
\mathbf{Y}_t(g, 0) &= \mathbf{Y}_t(0, 0) + \delta_e \mathbf{1}_n + \widetilde{\mathbf{v}}_t - \widetilde{\boldsymbol{\varepsilon}}_t, \label{sar_yg0} \\
\mathbf{Y}_t(g, 1) &= \mathbf{Y}_t(0, 0) + \delta_e \mathbf{1}_n + \lambda_g \mathbf{1}_n + \widetilde{\mathbf{u}}_t - \widetilde{\boldsymbol{\varepsilon}}_t, \label{sar_yg1}
\end{align}
where $\delta_e$ denotes the direct treatment effect at event time $e = t - g$, $\lambda_g$ and $\lambda_C$ denote the spillover effects on treated and untreated units, $\boldsymbol{\nu}_t, \mathbf{v}_t$, and $\mathbf{u}_t$ are vectors of additional primitive idiosyncratic shocks, and for any generic vector $\mathbf{Z}_t$, we define $\widetilde{\mathbf{Z}}_t = (\mathbf{I}_n - \rho_Y \mathbf{W})^{-1} \mathbf{Z}_t$. In this model, the stochastic component for unit $i$ at period $t$ is $\zeta_{it} = (\widetilde{\varepsilon}_{it}, \widetilde{\nu}_{it}, \widetilde{v}_{it}, \widetilde{u}_{it})'$. Under standard spectral radius restrictions on $\mathbf{W}$ and network diameter growth conditions \citep[see][Section~3.3]{Kojevnikov2021}, it is possible to show that the array $\{\boldsymbol{\zeta}_i\}_{i=1}^n$ is $\psi$-dependent, and the resulting potential outcomes and long differences satisfy the Lipschitz conditions of \hyperref[as_shocks]{Assumption~\ref{as_shocks}}.

\end{example}

\subsection{Asymptotic results}\label{asy_results}
We now study the asymptotic properties of our double-IPW estimators as $n \to \infty$ with $T$ fixed. Let 
\begin{equation*}
W_i = \left(Y_{i1}, \dots, Y_{iT}, \mathbf{x}_i', S_i, D_{i1}, \dots, D_{iT}\right)'
\end{equation*}
collect the observable data vector for unit $i$. For each causal parameter $\tau \in \{ATT_0, ATT_S, AST, ASN\}$, the corresponding population IPW representation can be written as an average of individual-level score contributions, denoted by $b_{igt}^\tau(W_i; \boldsymbol{\kappa}_{gc})$, where $\boldsymbol{\kappa}_{gc} = (\boldsymbol{\pi}_g', \boldsymbol{\pi}_C', \boldsymbol{\gamma}_g')'$ collects the propensity-score parameters. Let $\boldsymbol{\kappa}_{gc0} = (\boldsymbol{\pi}_{g0}', \boldsymbol{\pi}_{C0}', \boldsymbol{\gamma}_{g0}')'$ denote the true propensity score parameter vector. 
These score contributions are constructed from the population-normalized versions of the weights introduced in \hyperref[identification]{Section~\ref{identification}}. For instance, the oracle score contribution associated with $ATT_0(g, t)$ is given by
\begin{equation}\label{oracle_score_att0}
b_{igt}^{ATT_0}(W_i; \boldsymbol{\kappa}_{gc0}) = \left[ w_{ig}^{G,1-S}(W_i; \boldsymbol{\pi}_{g0}) - w_{ig}^{C,1-S}(W_i; \boldsymbol{\gamma}_{g0}, \boldsymbol{\pi}_{C0}) \right]\DeltaY,
\end{equation}
with analogous definitions for $ATT_S(g, t)$, $AST(g, t)$, and $ASN(t)$. The complete expressions for all score contributions and their population-normalized weights are reported in \hyperref[sec:app_IF]{Appendix~\ref{sec:app_IF}}. 

Our asymptotic analysis proceeds in two steps. First, we establish that the oracle score array $\{b_{igt}^\tau(W_i; \boldsymbol{\kappa}_{gc0})\}_{i=1}^n$ satisfies a weak cross-section dependence condition. Second, we account for the first-step estimation of the treatment and spillover propensity scores and derive the asymptotic linear representation and joint limiting distribution of the feasible estimators. To limit the extent of the dependence of the oracle scores, we impose a uniform moment condition on the individual contributions:

\begin{assumption}[\textit{Moment Condition for Oracle Scores}]\label{as_oracle_moment}
There exists a constant $p > 4$ such that, for every admissible $(g, t)$ and each causal parameter $\tau \in \{ATT_0, ATT_S, AST, ASN\}$,
\begin{equation*}
\sup_n \max_{1 \le i \le n} \mathbb{E}\left[ \left| b_{igt}^\tau(W_i; \boldsymbol{\kappa}_{gc0}) \right|^p \right] < \infty.
\end{equation*}
\end{assumption}

\hyperref[as_oracle_moment]{Assumption~\ref{as_oracle_moment}} adapts the regularity conditions of \citet{Callaway2021} to the network setting of \citet{Kojevnikov2021}, while accommodating unbounded outcomes. The moment restriction $p > 4$ is used to extend the covariance bounds under $\psi$-dependence from bounded Lipschitz transformations to the unbounded identity function.
Let $\operatorname{id}: \mathbb{R} \to \mathbb{R}$ denote the identity map. For any function $f: \mathbb{R}^d \to \mathbb{R}$, let $\operatorname{Lip}(f)$ denote its Lipschitz constant and $\|f\|_\infty = \sup_{x \in \mathbb{R}^d} |f(x)|$. Let $\mathcal{L}_d$ denote the class of bounded Lipschitz functions on $\mathbb{R}^d$. Finally, let $K$ be the exposure radius from \hyperref[as_exp_map]{Assumption~\ref{as_exp_map}} and, for any $s > 0$, define the decoupled network radius $r_s = \lfloor \frac{\lceil s \rceil - 1}{3} \rfloor$.

\begin{theorem}[\textit{Weak Dependence of Oracle Scores}]\label{thm_oracle_psi}
Let Assumptions~\ref{as_irreversibility}--\ref{as_oracle_moment} hold. Then, for each $g \in \mathcal{G}$, $t \in \{\underline{g}, \dots, T\}$, and $\tau \in \{ATT_0, ATT_S, AST, ASN\}$ with $t \ge g$ whenever $\tau \in \{ATT_0, ATT_S, AST\}$, the array $\{b_{igt}^\tau(W_i; \boldsymbol{\kappa}_{gc0})\}_{i=1}^n$ is $\psi$-dependent with dependence coefficient
\begin{equation}\label{theta_delta_def}
\widetilde{\theta}_{t,n,s}^\Delta = \left( C_{w,\tau} \theta_{t,n,r_s}^\Delta + C_{Y,\tau} \widetilde{\theta}_{n,s}^\zeta \right) \i \{s > 3\max\{K, 1\}\} + \i \{s \le 3\max\{K, 1\}\},
\end{equation}
for all $n \in \mathbb{N}$ and $s > 0$, where $C_{w,\tau} < \infty$ is a uniform bound on the normalized weight differences, $C_{Y,\tau} = \max\{1, C_{w,\tau} L_\Delta\}$, and the functional $\psi_{h, h^*}$ is defined as in \eqref{psi_functional_def}.

Moreover, for the identity map, there exists a finite constant $C < \infty$, independent of $n, i, j$, such that
\begin{equation}\label{cov_bound_identity}
\left| \Cov\left( b_{igt}^\tau(W_i; \boldsymbol{\kappa}_{gc0}), b_{jgt}^\tau(W_j; \boldsymbol{\kappa}_{gc0}) \right) \right| \le C \left( \min\left\{\widetilde{\theta}_{t,n,s}^\Delta, 1\right\} \right)^{1 - 2/p},
\end{equation}
whenever $\ell(i, j) \ge s > 0$, where $p > 4$ is as in \hyperref[as_oracle_moment]{Assumption~\ref{as_oracle_moment}}.
\end{theorem}

\hyperref[thm_oracle_psi]{Theorem~\ref{thm_oracle_psi}} establishes that the oracle score contributions are weakly dependent over the network. The dependence coefficient $\widetilde{\theta}_{t,n,s}^\Delta$ in \eqref{theta_delta_def} combines two distinct channels: (i) the decay of treatment interference at distance $r_s$ governed by $\theta_{t,n,r_s}^\Delta$ (\hyperref[as_ANI]{Assumption~\ref{as_ANI}}), and (ii) the spatial decay of the unobserved outcome shocks at distance $s$ governed by $\widetilde{\theta}_{n,s}^\zeta$ (\hyperref[as_shocks]{Assumption~\ref{as_shocks}}). Since $\sup_n \theta_{t,n,r_s}^\Delta \to 0$ and $\sup_n \widetilde{\theta}_{n,s}^\zeta \to 0$ as $s \to \infty$, it follows that $\sup_n \widetilde{\theta}_{t,n,s}^\Delta \to 0$ as $s \to \infty$.

We now turn to the feasible estimators $\widehat{\tau}^{2IPW}(g, t)$ defined in \eqref{ATT0estimator}--\eqref{ASNestimator}, which substitute estimated propensity scores $\widehat{p}_g(\mathbf{x}_i; \widehat{\boldsymbol{\gamma}}_g)$, $\widehat{p}_g^S(\mathbf{x}_i; \widehat{\boldsymbol{\pi}}_g)$, and $\widehat{p}_C^S(\mathbf{x}_i; \widehat{\boldsymbol{\pi}}_C)$ in place of the true probabilities. To account for first-step parameter estimation and establish central limit theory, we impose standard regularity conditions on the propensity score models and the density of network connections:

\begin{assumption}[\textit{Generalized Treatment Propensity Score}]\label{as_treat_ps}
For each $g \in \mathcal{G}$:
\begin{enumerate}
    \item[(i)] $p_g(\mathbf{x}_i; \boldsymbol{\gamma}_g)$ is a correctly specified parametric model for $p_g(\mathbf{x}_i)$, with $\boldsymbol{\gamma}_g \in \Theta_g \subset \mathbb{R}^{k_g}$ and $\Theta_g$ compact;
    \item[(ii)] there exists a unique $\boldsymbol{\gamma}_{g0} \in \operatorname{int}(\Theta_g)$ such that $p_g(\mathbf{x}_i) = p_g(\mathbf{x}_i; \boldsymbol{\gamma}_{g0})$ almost surely;
    \item[(iii)] $p_g(\mathbf{x}_i; \boldsymbol{\gamma}_g)$ is almost surely continuous in $\boldsymbol{\gamma}_g$ on $\Theta_g$ and twice continuously differentiable in a neighbourhood of $\boldsymbol{\gamma}_{g0}$;
    \item[(iv)] the estimator $\widehat{\boldsymbol{\gamma}}_g$ is consistent for $\boldsymbol{\gamma}_{g0}$ and admits the asymptotic linear representation
    \begin{equation}\label{linear_rep_gamma}
    \sqrt{n}(\widehat{\boldsymbol{\gamma}}_g - \boldsymbol{\gamma}_{g0}) = \frac{1}{\sqrt{n}} \sum_{i=1}^n \mathbf{l}_{ig}(W_i; \boldsymbol{\gamma}_{g0}) + o_p(1),
    \end{equation}
    where $\mathbb{E}[\mathbf{l}_{ig}(W_i; \boldsymbol{\gamma}_{g0})] = \mathbf{0}$, $\mathbb{E}[\mathbf{l}_{ig}(W_i; \boldsymbol{\gamma}_{g0})\mathbf{l}_{ig}(W_i; \boldsymbol{\gamma}_{g0})']$ exists and is positive definite, and the influence function $\mathbf{l}_{ig}(W_i; \boldsymbol{\gamma}_{g0})$ is measurable, uniformly bounded, and depends on the treatment-assignment process only through unit $i$'s own treatment history;
    \item[(v)] there exists $\epsilon > 0$ such that $\epsilon \le p_g(\mathbf{x}_i; \boldsymbol{\gamma}_g) \le 1 - \epsilon$ a.s. for all $\boldsymbol{\gamma}_g \in \operatorname{int}(\Theta_g)$;
    \item[(vi)] there exists a neighbourhood $\mathcal{N}_g$ of $\boldsymbol{\gamma}_{g0}$ such that $\dot{p}_g(\mathbf{x}_i; \boldsymbol{\gamma}_g) = \partial p_g(\mathbf{x}_i; \boldsymbol{\gamma}_g) / \partial \boldsymbol{\gamma}_g$ is uniformly bounded over $n, i$, and $\boldsymbol{\gamma}_g \in \mathcal{N}_g$.
\end{enumerate}
\end{assumption}

\begin{assumption}[\textit{Generalized Spillover Propensity Scores}]\label{as_spill_ps}
For each $r \in \{g, C\}$:
\begin{enumerate}
    \item[(i)] $p_r^S(\mathbf{x}_i; \boldsymbol{\pi}_r)$ is a correctly specified parametric model for $p_r^S(\mathbf{x}_i)$, with $\boldsymbol{\pi}_r \in \Theta_r^S \subset \mathbb{R}^{k_r^S}$ and $\Theta_r^S$ compact;
    \item[(ii)] there exists a unique $\boldsymbol{\pi}_{r0} \in \operatorname{int}(\Theta_r^S)$ such that $p_r^S(\mathbf{x}_i) = p_r^S(\mathbf{x}_i; \boldsymbol{\pi}_{r0})$ almost surely;
    \item[(iii)] $p_r^S(\mathbf{x}_i; \boldsymbol{\pi}_r)$ is almost surely continuous in $\boldsymbol{\pi}_r$ on $\Theta_r^S$ and twice continuously differentiable in a neighbourhood of $\boldsymbol{\pi}_{r0}$;
    \item[(iv)] the estimator $\widehat{\boldsymbol{\pi}}_r$ is consistent for $\boldsymbol{\pi}_{r0}$ and admits the asymptotic linear representation
    \begin{equation}\label{linear_rep_pi}
    \sqrt{n}(\widehat{\boldsymbol{\pi}}_r - \boldsymbol{\pi}_{r0}) = \frac{1}{\sqrt{n}} \sum_{i=1}^n \mathbf{l}_{ir}(W_i; \boldsymbol{\pi}_{r0}) + o_p(1),
    \end{equation}
    where $\mathbb{E}[\mathbf{l}_{ir}(W_i; \boldsymbol{\pi}_{r0})] = \mathbf{0}$, the array $\{\mathbf{l}_{ir}(W_i; \boldsymbol{\pi}_{r0})\}_{i=1}^n$ satisfies the moment and weak-dependence conditions required for its central limit theorem, and $\mathbf{l}_{ir}(W_i; \boldsymbol{\pi}_{r0})$ is measurable, uniformly bounded, and depends on the treatment-assignment process only through the $K$-neighbourhood $\mathcal{N}(i, K)$;
    \item[(v)] there exists $\epsilon > 0$ such that $\epsilon \le p_r^S(\mathbf{x}_i; \boldsymbol{\pi}_r) \le 1 - \epsilon$ a.s. for all $\boldsymbol{\pi}_r \in \operatorname{int}(\Theta_r^S)$;
    \item[(vi)] there exists a neighbourhood $\mathcal{N}_r^S$ of $\boldsymbol{\pi}_{r0}$ such that $\dot{p}_r^S(\mathbf{x}_i; \boldsymbol{\pi}_r) = \partial p_r^S(\mathbf{x}_i; \boldsymbol{\pi}_r) / \partial \boldsymbol{\pi}_r$ is uniformly bounded over $n, i$, and $\boldsymbol{\pi}_r \in \mathcal{N}_r^S$.
\end{enumerate}
\end{assumption}

In \hyperref[as_spill_ps]{Assumption~\ref{as_spill_ps}}~(iv), the fact that $\mathbf{l}_{ir}(W_i; \boldsymbol{\pi}_{r0})$ depends on treatments only within $\mathcal{N}(i, K)$ is an immediate consequence of the exposure locality in \hyperref[as_exp_map]{Assumption~\ref{as_exp_map}}. As shown by \citet{sasaki2025gmm}, the asymptotic linear representation in \eqref{linear_rep_pi} holds under standard conditions for network $M$-estimators.

To derive the asymptotic properties of the proposed estimators, we impose local smoothness on the score functions:

\begin{assumption}[\textit{Score Regularity}]\label{as_score_smoothness}
For each $\tau \in \{ATT_0, ATT_S, AST, ASN\}$ and admissible $(g, t)$, the score function $b_{igt}^\tau(W_i; \boldsymbol{\kappa})$ is continuously differentiable in $\boldsymbol{\kappa}$ on a neighbourhood $\mathcal{K}_{gc}$ of $\boldsymbol{\kappa}_{gc0}$, and satisfies
\begin{equation*}
\sup_n \max_{1 \le i \le n} \mathbb{E}\left[ \sup_{\boldsymbol{\kappa} \in \mathcal{K}_{gc}} \left\| \frac{\partial b_{igt}^\tau(W_i; \boldsymbol{\kappa})}{\partial \boldsymbol{\kappa}} \right\| \right] < \infty.
\end{equation*}
\end{assumption}

Finally, $\psi$-dependence alone does not guarantee the law of large numbers and central limit theorem to hold if the network is too dense. We therefore link the rate of dependence decay to the growth of network neighbourhoods:

\begin{assumption}[\textit{Network Dependence Decay and Neighbourhood Growth}]\label{as_clt_rates}
For each unit $i$ and distance $s \ge 0$, let $\mathcal{N}^\partial(i, s) = \{j : \ell(i, j) = s\}$ denote the boundary of its $s$-neighbourhood, and define $M_n^\partial(s) = n^{-1} \sum_{i=1}^n |\mathcal{N}^\partial(i, s)|$. For $k \ge 1$, let $M_n(s, k) = n^{-1} \sum_{i=1}^n |\mathcal{N}(i, s)|^k$.
\begin{enumerate}[label=(\alph*), topsep=0pt]
    \item \label{as_clt_rates_a} For every admissible $(g, t)$ and $\tau \in \{ATT_0, ATT_S, AST, ASN\}$,
    \begin{equation}\label{rate_lln}
    \sum_{s=0}^n M_n^\partial(s)\,\widetilde{\theta}_{t,n,s}^\Delta = o(n).
    \end{equation}
    \item \label{as_clt_rates_b} There exist $\epsilon > 0$ and a sequence of positive integers $\{m_n\}_{n \in \mathbb{N}}$ with $m_n \to \infty$ such that
    \begin{equation}\label{rate_clt}
    \max \left\{ \sigma_{\tau,n}^{-4} \frac{1}{n^2} \sum_{s=0}^n |\mathcal{H}_n(s, m_n)| \left(\widetilde{\theta}_{t,n,s}^\Delta\right)^{1-\epsilon}, \; \sigma_{\tau,n}^{-3} n^{-1/2} M_n(m_n, 2), \; \sigma_{\tau,n}^{-1} n^{3/2} \left(\widetilde{\theta}_{t,n,m_n}^\Delta\right)^{1-\epsilon} \right\} \to 0,
    \end{equation}
    where
    \begin{equation*}
    \mathcal{H}_n(s, m) = \left\{ (i, j, k, r) : k \in \mathcal{N}(i, m), r \in \mathcal{N}(j, m), \ell(\{i, k\}, \{j, r\}) = s \right\},
    \end{equation*}
    and $\sigma_{\tau,n}^2 := \mathbb{V}\left( n^{-1/2} \sum_{i=1}^n b_{igt}^\tau(W_i; \boldsymbol{\kappa}_{gc0}) \right)$.
\end{enumerate}
\end{assumption}

Assumption~\ref{as_clt_rates}~(a) controls cumulative cross-sectional dependence to ensure a law of large numbers, while part~(b) imposes rate restrictions on higher-order graph interactions sufficient for asymptotic normality \citep{Kojevnikov2021, leung2022causal}.

The following theorem delivers the main asymptotic result of the paper:

\begin{theorem}[Asymptotic Normality of Feasible Double-IPW Estimators]\label{thm_asymptotic_normality}

Suppose that Assumptions~\ref{as_irreversibility}--\ref{as_clt_rates} hold. Then, for each $g \in \mathcal{G}$, $t \in \{\underline{g}, \dots, T\}$, and $\tau \in \{ATT_0, ATT_S, AST, ASN\}$ with $t \ge g$ whenever $\tau \in \{ATT_0, ATT_S, AST\}$:
\begin{equation}\label{asymptotic_linear_rep}
\sqrt{n}\left( \widehat{\tau}^{2IPW}(g, t) - \tau(g, t) \right) = \frac{1}{\sqrt{n}} \sum_{i=1}^n \psi_{igt}^\tau(W_i; \boldsymbol{\kappa}_{gc0}) + o_p(1),
\end{equation}
where $\psi_{igt}^\tau(W_i; \boldsymbol{\kappa}_{gc0}) = \psi_{igt}^{\operatorname{oracle},\tau}(W_i; \boldsymbol{\kappa}_{gc0}) + \psi_{igt}^{\operatorname{est},\tau}(W_i;\boldsymbol{\kappa}_{gc0} )$ is the full influence function whose components are explicitly defined in \hyperref[sec:app_IF]{Appendix~\ref{sec:app_IF}}. Furthermore, let $\boldsymbol{\tau}_{t \ge g}$ and $\widehat{\boldsymbol{\tau}}_{t \ge g}^{2IPW}$ denote the vectors stacking $\tau(g, t)$ and $\widehat{\tau}^{2IPW}(g, t)$, respectively, across all admissible $(g, t)$ pairs, and let $\boldsymbol{\Psi}_{t \ge g}^\tau(W_i)$ stack the corresponding influence functions. Define the asymptotic covariance matrix
\begin{equation}\label{def_asymptotic_cov}
\boldsymbol{\Sigma}_n^\tau = \mathbb{V}\left( \frac{1}{\sqrt{n}} \sum_{i=1}^n \boldsymbol{\Psi}_{t \ge g}^\tau(W_i) \right).
\end{equation}
Then, as $n \to \infty$,
\begin{equation}\label{joint_clt}
\left(\boldsymbol{\Sigma}_n^\tau\right)^{-1/2} \sqrt{n}\left( \widehat{\boldsymbol{\tau}}_{t \ge g}^{2IPW} - \boldsymbol{\tau}_{t \ge g} \right) \xrightarrow{d} \mathcal{N}\left(\mathbf{0}, \mathbf{I}_{d_\tau}\right),
\end{equation}
provided that $\boldsymbol{\Sigma}_n^\tau$ is nonsingular and its eigenvalues are bounded away from zero and infinity.
\end{theorem}

\subsection{Covariance estimation and inference}

\hyperref[thm_asymptotic_normality]{Theorem~\ref{thm_asymptotic_normality}} establishes that the proposed double-IPW estimators are asymptotically normally distributed with asymptotic covariance matrix $\boldsymbol{\Sigma}_n^\tau$ defined in \eqref{def_asymptotic_cov}. Valid inference therefore requires accounting for the cross-sectional network dependence of the underlying influence functions. In this section, we discuss the estimation of the asymptotic covariance matrix and propose two inference procedures: analytical standard errors based on a network-HAC estimator, and a spatial HAC Gaussian bootstrap that delivers both pointwise confidence intervals and simultaneous confidence bands for the group-time causal effects.

Let $\widehat{\boldsymbol{\Psi}}_{t \ge g}^\tau(W_i)$ denote the sample plug-in estimator of the full influence function vector $\boldsymbol{\Psi}_{t \ge g}^\tau(W_i)$, obtained by replacing the true propensity score parameters $\boldsymbol{\kappa}_{gc0}$ with their consistent estimators $(\widehat{\boldsymbol{\gamma}}_g, \widehat{\boldsymbol{\pi}}_g, \widehat{\boldsymbol{\pi}}_C)$, and the population expectations with sample averages. Following \citet{Conley1999} and \citet{Kojevnikov2021}, we estimate the asymptotic covariance matrix $\boldsymbol{\Sigma}_n^\tau$ using the following spatial heteroskedasticity-and-autocorrelation consistent (HAC) estimator:
\begin{equation}\label{cov_hac}
\widehat{\boldsymbol{\Sigma}}_n^\tau = \frac{1}{n} \sum_{i=1}^n \sum_{j=1}^n \widehat{\boldsymbol{\Psi}}_{t \ge g}^\tau(W_i) \widehat{\boldsymbol{\Psi}}_{t \ge g}^\tau(W_j)'\,\omega\left( \frac{\ell(i, j)}{d_n} \right),
\end{equation}
where $\ell(i, j)$ is the network distance between units $i$ and $j$, $\omega: \mathbb{R} \to [0, 1]$ is a kernel function satisfying $\omega(0) = 1$, $\omega(u) = \omega(-u)$, and $\omega(u) = 0$ for $|u| > 1$, and $d_n$ is a bandwidth sequence that determines the distance threshold beyond which cross-unit covariance terms are discounted or truncated.

As shown in Theorem~4.1 of \citet{Kojevnikov2021}, under standard kernel smoothness, a bandwidth sequence satisfying $d_n \to \infty$ with $d_n M_n(d_n, 1)/n \to 0$ as $n \to \infty$, and the dependence decay conditions in Assumption~\ref{as_clt_rates}, the network-HAC estimator is consistent:
\begin{equation*}
\left\| \widehat{\boldsymbol{\Sigma}}_n^\tau - \boldsymbol{\Sigma}_n^\tau \right\| \xrightarrow{p} 0 \quad \text{as } n \to \infty.
\end{equation*}
As a benchmark, when $d_n = 0$, formula \eqref{cov_hac} retains only the diagonal terms $i = j$, collapsing to the conventional i.i.d.-type covariance estimator that ignores cross-sectional dependence.

Analytical standard errors for any specific $(g, t)$ effect can be obtained directly as the square root of the corresponding diagonal element of $\widehat{\boldsymbol{\Sigma}}_n^\tau / n$. However, in staggered DiD settings, empirical applications frequently require constructing simultaneous confidence bands across multiple time periods or cohorts (e.g., in event-study plots) to account for multiple hypothesis testing. To this end, we propose a Gaussian bootstrap based on the network-HAC covariance matrix $\widehat{\boldsymbol{\Sigma}}_n^\tau$. 

Unlike the standard multiplier bootstrap \citep[e.g.,][]{Callaway2021}, which perturbs individual observations using independent multipliers and therefore fails under cross-sectional dependence, our procedure draws pseudo-vectors directly from a multivariate Gaussian distribution with covariance $\widehat{\boldsymbol{\Sigma}}_n^\tau$. This directly incorporates the estimated network dependence and the covariance across different $(g, t)$ pairs into the bootstrap distribution. Moreover, the procedure exploits the joint asymptotic normality established in \hyperref[thm_asymptotic_normality]{Theorem~\ref{thm_asymptotic_normality}} and avoids the computational burden of re-estimating the propensity score models in each bootstrap replication.

Let $\widehat{\boldsymbol{\Sigma}}_n^\tau(g, t)$ denote the diagonal element of $\widehat{\boldsymbol{\Sigma}}_n^\tau$ associated with the group-time parameter $\tau(g, t)$. The bootstrap procedure is implemented as follows:\newline

\paragraph{Algorithm 1 -- HAC Gaussian Bootstrap}
\begin{enumerate}
    \item[(i)] Compute the estimated influence function vectors $\widehat{\mathbf{\Psi}}_{t \ge g}^\tau(W_i)$ for all $i = 1, \dots, n$, and evaluate the network-HAC covariance matrix $\widehat{\boldsymbol{\Sigma}}_n^\tau$ as in \eqref{cov_hac}.
    
    \item[(ii)] For each bootstrap replication $b = 1, \dots, B$, independently draw a pseudo-vector
    \begin{equation*}
    \boldsymbol{\xi}^{\tau b} \sim \mathcal{N}\left(\mathbf{0}, \widehat{\boldsymbol{\Sigma}}_n^\tau\right).
    \end{equation*}
    
    \item[(iii)] For each draw, compute the standardized bootstrap test statistic for each $(g, t)$:
    \begin{equation}\label{boot_t_stat}
    t_{gt}^{\tau b} = \frac{\xi^{\tau b}(g, t)}{\sqrt{\widehat{\boldsymbol{\Sigma}}_n^\tau(g, t)}}.
    \end{equation}
    
    \item[(iv a)] \textbf{Pointwise inference:} For a given $(g, t)$, let $\widehat{c}_{\alpha/2}^\tau(g, t)$ and $\widehat{c}_{1-\alpha/2}^\tau(g, t)$ denote the empirical $(\alpha/2)$ and $(1-\alpha/2)$ quantiles of $\{t_{gt}^{\tau b}\}_{b=1}^B$. An asymptotically valid $(1 - \alpha)$ pointwise confidence interval for $\tau(g, t)$ is given by
    \begin{equation}\label{ci_pointwise}
    \widehat{C}_{\operatorname{point}}^\tau(g, t) = \left[ \widehat{\tau}^{2IPW}(g, t) - \widehat{c}_{1-\alpha/2}^\tau(g, t)\,\frac{\sqrt{\widehat{\boldsymbol{\Sigma}}_n^\tau(g, t)}}{\sqrt{n}}, \; \widehat{\tau}^{2IPW}(g, t) + \widehat{c}_{\alpha/2}^\tau(g, t)\,\frac{\sqrt{\widehat{\boldsymbol{\Sigma}}_n^\tau(g, t)}}{\sqrt{n}} \right].
    \end{equation}
    
    \item[(iv b)] \textbf{Simultaneous inference:} To construct uniform confidence bands across all admissible $(g, t)$ pairs, calculate for each bootstrap replication $b$:
    \begin{equation}\label{boot_supt_stat}
    t_{\sup}^{\tau b} = \max_{(g, t)} \frac{|\xi^{\tau b}(g, t)|}{\sqrt{\widehat{\boldsymbol{\Sigma}}_n^\tau(g, t)}},
    \end{equation}
    where the maximum is taken over all admissible $(g, t)$ pairs. Let $\widehat{c}_{1-\alpha}^{\tau,\operatorname{unif}}$ denote the empirical $(1 - \alpha)$ quantile of $\{t_{\sup}^{\tau b}\}_{b=1}^B$. An asymptotically valid $(1 - \alpha)$ simultaneous confidence band for $\tau(g, t)$ is given by
    \begin{equation}\label{ci_simultaneous}
    \widehat{C}_{\operatorname{unif}}^\tau(g, t) = \left[ \widehat{\tau}^{2IPW}(g, t) - \widehat{c}_{1-\alpha}^{\tau,\operatorname{unif}}\,\frac{\sqrt{\widehat{\boldsymbol{\Sigma}}_n^\tau(g, t)}}{\sqrt{n}}, \; \widehat{\tau}^{2IPW}(g, t) + \widehat{c}_{1-\alpha}^{\tau,\operatorname{unif}}\,\frac{\sqrt{\widehat{\boldsymbol{\Sigma}}_n^\tau(g, t)}}{\sqrt{n}} \right],
    \end{equation}
    simultaneously for all admissible $(g, t)$.
\end{enumerate}

Because the draws $\boldsymbol{\xi}^{\tau b}$ are zero-mean Gaussian, the pointwise critical values $\widehat{c}_{1-\alpha/2}^\tau(g, t)$ coincide asymptotically with the standard normal quantiles $z_{1-\alpha/2}$. The primary advantage of the above algorithm lies in step~(iv b), where the simultaneous critical value $\widehat{c}_{1-\alpha}^{\tau,\operatorname{unif}}$ accounts non-parametrically for the arbitrary cross-correlation between different group-time estimators, thus ensuring that
\begin{equation*}
\lim_{n \to \infty} \mathbb{P}\left( \tau(g, t) \in \widehat{C}_{\operatorname{unif}}^\tau(g, t) \quad \forall (g, t) \right) = 1 - \alpha.
\end{equation*}

\section{Monte Carlo experiments}\label{MonteCarlo}
\subsection{Design}

We examine the finite-sample performance of the proposed double-IPW estimators for $ATT_0$, $ATT_S$, $ASN$, and $AST$. We consider the data-generating process introduced in equations \eqref{sar_y00}--\eqref{sar_yg1} in \hyperref[ex_sar]{Example~\ref*{ex_sar}}, where the untreated potential outcome depends nonlinearly on covariates through the component $\beta_t(1+0.5x_i)^2$, with $\beta_t=t$, $\eta_t=t$, $\lambda_C=0.5$, $\lambda_g=1$, and the treatment effect as $\delta_e=t-g+1$. 
In line with our conditional finite-population framework, $\mathbf{W}$, $\alpha_i$, and $x_i$ are generated once for each Monte Carlo design and held fixed across replications, while treatment timing, spillover exposure, and the idiosyncratic shocks are instead redrawn in each Monte Carlo replication. Specifically, $\mathbf{W}=(W_{ij})$ is generated as a row-normalized adjacency matrix based on first- and second-order neighbourhood links on a circular lattice. We draw $\alpha_i \sim\mathcal{N}(0,0.5)$, while $\mathbf{x}=(\mathbf{I}_n-\rho_X\mathbf{W})^{-1}\boldsymbol{\mu}$, with $\boldsymbol{\mu}\sim\mathcal{N}(\0,0.25\mathbf{I}_n)$. As for the spatial parameters, we consider $\rho_Y \in \{0,0.3,0.6\}$ and $\rho_X \in \{0,0.3,0.6\}$.
All idiosyncratic shocks entering the potential outcomes, namely $\varepsilon_{it},v_{it},\nu_{it},u_{it}$, are generated as $\sim \mathcal{N}(0,0.5)$.
Assignment probabilities are generated according to
\begin{equation*}
\P(G_i=g\mid x_i)=
\frac{\exp(x_i\kappa_g)}
{1+\sum_{g'\in\mathcal{G}}\exp(x_i\kappa_{g'})}\quad\text{for }g\in\mathcal{G},\qquad \P(G_i=\infty\mid x_i)=\frac{1}{1+\sum_{g'\in\mathcal{G}}\exp(x_i\kappa_{g'})},
\end{equation*}
where $\kappa_g=\sqrt{\frac{g}{5T}}$. Further, spillover exposure is generated from the treatment assignments of neighbouring units. We define
\begin{equation*}
S_i=\i\left(0.5\sum_{j=1}^n W_{ij}\i\{G_j<\infty\}+\varphi_i>0\right),
\end{equation*}
where $\varphi_i\sim\text{Logistic}(0,1)$, and we impose $\Si=0$ if $\sum_{j=1}^n W_{ij}\i\{G_j<\infty\}=0$. Spillover exposure is therefore more likely for units with a larger share of treated neighbours. The resulting DGP is constructed so as to satisfy Assumptions \hyperref[as_exp_map]{\ref*{as_irreversibility}}--\hyperref[as_ANI]{\ref*{as_ANI}}.

We set $T=4$, $\mathcal G=\{2,3,4\}$, and $n\in\{300,500,1000,3000\}$. The exposure indicator is set equal to zero in the first period and, for treated units, prior to treatment adoption. We report results for $ATT_0(2,2)$, $ATT_S(2,2)$, $ASN(2)$, and $AST(2,2)$, using never-treated units as the comparison group. The results obtained for the remaining group-time parameters are available upon request.
Under our specification,
\begin{equation*}
    ATT_0(2,2)=1,\qquad ATT_S(2,2)=2,\qquad ASN(2)=0.5,\qquad AST(2,2)=1.
\end{equation*}
Performance is evaluated in terms of bias, Root Mean Square Error (RMSE), empirical size, and power (at the $5\%$ nominal level). Power is computed against an alternative that differs from the true parameter value by $0.2$. All results are based on $2{,}000$ Monte Carlo replications. We report results for three inference procedures that account for cross-section dependence: analytical network-HAC confidence intervals (HAC), pointwise HAC Gaussian bootstrap confidence intervals (HAC Bootstrap), and simultaneous HAC Gaussian bootstrap confidence bands (HAC Bootstrap Uniform), using $10{,}000$ bootstrap replications in each Monte Carlo replication.

\subsection{Monte Carlo results}

Tables~\ref{tableATT0}--\ref{tableAST} report the finite-sample performance of the proposed estimators for $ATT_0$, $ATT_S$, $ASN$, and $AST$, respectively. Three patterns emerge consistently across the designs. First, bias is small in all cases and becomes negligible as the sample size increases. Second, RMSE declines with $n$, although stronger dependence in the outcome process generally reduces precision. Third, the network-HAC and pointwise bootstrap procedures deliver very similar rejection probabilities, with empirical size approaching the nominal level as $n$ increases.

The simultaneous procedure is more conservative in terms of power, particularly in smaller samples and under stronger network dependence, but its performance improves rapidly with sample size. Overall, the results indicate that the proposed estimators remain well behaved in the presence of substantial dependence in covariates and outcomes, while the network-based inference procedures provide increasingly accurate inference as the size of the network grows.
\renewcommand\arraystretch{0.75}
  
\begin{table}[htpb!]
    \centering
    \caption{$ATT_0$}
    \label{tableATT0}
\begin{tabular}[t]{ccccccccccc}
\toprule

&  &  &  &  & \multicolumn{2}{c}{HAC}  & \multicolumn{2}{c}{HAC Bootstrap}  & \multicolumn{2}{c}{HAC Bootstrap}\\
&&&&& & & & & \multicolumn{2}{c}{(Uniform)}\\

\cmidrule(lr){6-7} 
\cmidrule(lr){8-9} 
\cmidrule(lr){10-11}

N& $\rho_X$ & $\rho_Y$ & Bias & RMSE & Size & Power & Size & Power & Size & Power\\

\midrule
\addlinespace[0.3em]
\multicolumn{11}{l}{\textbf{ }}\\
\hspace{1em}300 & 0.0 & 0.0 & 0.004 & 0.254 & 0.070 & 0.149 & 0.070 & 0.148 & 0.082 & 0.194\\
\hspace{1em}500 & 0.0 & 0.0 & -0.003 & 0.197 & 0.062 & 0.208 & 0.062 & 0.208 & 0.079 & 0.282\\
\hspace{1em}1000 & 0.0 & 0.0 & -0.002 & 0.134 & 0.056 & 0.339 & 0.058 & 0.340 & 0.060 & 0.444\\
\hspace{1em}3000 & 0.0 & 0.0 & -0.001 & 0.077 & 0.058 & 0.745 & 0.055 & 0.748 & 0.062 & 0.891\\
\addlinespace[0.3em]
\multicolumn{11}{l}{\textbf{ }}\\
\hspace{1em}300 & 0.3 & 0.0 & 0.013 & 0.258 & 0.074 & 0.140 & 0.075 & 0.141 & 0.089 & 0.178\\
\hspace{1em}500 & 0.3 & 0.0 & -0.007 & 0.200 & 0.064 & 0.202 & 0.065 & 0.203 & 0.074 & 0.245\\
\hspace{1em}1000 & 0.3 & 0.0 & 0.001 & 0.135 & 0.054 & 0.320 & 0.053 & 0.321 & 0.057 & 0.442\\
\hspace{1em}3000 & 0.3 & 0.0 & 0.002 & 0.077 & 0.053 & 0.737 & 0.054 & 0.738 & 0.060 & 0.882\\
\addlinespace[0.3em]
\multicolumn{11}{l}{\textbf{ }}\\
\hspace{1em}300 & 0.6 & 0.0 & 0.003 & 0.260 & 0.070 & 0.142 & 0.071 & 0.142 & 0.084 & 0.194\\
\hspace{1em}500 & 0.6 & 0.0 & 0.000 & 0.196 & 0.062 & 0.205 & 0.062 & 0.204 & 0.064 & 0.252\\
\hspace{1em}1000 & 0.6 & 0.0 & -0.002 & 0.138 & 0.051 & 0.318 & 0.051 & 0.318 & 0.058 & 0.388\\
\hspace{1em}3000 & 0.6 & 0.0 & -0.001 & 0.078 & 0.054 & 0.728 & 0.054 & 0.723 & 0.054 & 0.865\\
\addlinespace[0.3em]
\multicolumn{11}{l}{\textbf{ }}\\
\hspace{1em}300 & 0.3 & 0.3 & 0.015 & 0.275 & 0.076 & 0.134 & 0.076 & 0.132 & 0.094 & 0.163\\
\hspace{1em}500 & 0.3 & 0.3 & -0.007 & 0.211 & 0.062 & 0.192 & 0.060 & 0.191 & 0.070 & 0.228\\
\hspace{1em}1000 & 0.3 & 0.3 & 0.002 & 0.144 & 0.056 & 0.290 & 0.058 & 0.290 & 0.061 & 0.404\\
\hspace{1em}3000 & 0.3 & 0.3 & 0.001 & 0.083 & 0.056 & 0.675 & 0.057 & 0.676 & 0.059 & 0.841\\
\addlinespace[0.3em]
\multicolumn{11}{l}{\textbf{ }}\\
\hspace{1em}300 & 0.3 & 0.6 & 0.019 & 0.347 & 0.077 & 0.118 & 0.077 & 0.119 & 0.090 & 0.139\\
\hspace{1em}500 & 0.3 & 0.6 & -0.010 & 0.265 & 0.064 & 0.153 & 0.063 & 0.153 & 0.078 & 0.172\\
\hspace{1em}1000 & 0.3 & 0.6 & 0.003 & 0.183 & 0.060 & 0.205 & 0.060 & 0.205 & 0.072 & 0.288\\
\hspace{1em}3000 & 0.3 & 0.6 & 0.000 & 0.106 & 0.060 & 0.497 & 0.060 & 0.498 & 0.060 & 0.639\\
\addlinespace[0.3em]
\multicolumn{11}{l}{\textbf{ }}\\
\hspace{1em}300 & 0.6 & 0.3 & 0.013 & 0.283 & 0.076 & 0.142 & 0.077 & 0.143 & 0.074 & 0.142\\
\hspace{1em}500 & 0.6 & 0.3 & -0.010 & 0.216 & 0.065 & 0.184 & 0.066 & 0.186 & 0.056 & 0.184\\
\hspace{1em}1000 & 0.6 & 0.3 & 0.003 & 0.145 & 0.050 & 0.282 & 0.050 & 0.282 & 0.059 & 0.355\\
\hspace{1em}3000 & 0.6 & 0.3 & 0.000 & 0.084 & 0.053 & 0.666 & 0.054 & 0.666 & 0.054 & 0.767\\
\addlinespace[0.3em]
\multicolumn{11}{l}{\textbf{ }}\\
\hspace{1em}300 & 0.6 & 0.6 & 0.017 & 0.361 & 0.080 & 0.120 & 0.078 & 0.119 & 0.078 & 0.117\\
\hspace{1em}500 & 0.6 & 0.6 & -0.013 & 0.273 & 0.072 & 0.152 & 0.072 & 0.152 & 0.061 & 0.137\\
\hspace{1em}1000 & 0.6 & 0.6 & 0.005 & 0.187 & 0.056 & 0.196 & 0.056 & 0.196 & 0.068 & 0.244\\
\hspace{1em}3000 & 0.6 & 0.6 & -0.001 & 0.107 & 0.054 & 0.488 & 0.054 & 0.487 & 0.054 & 0.564\\
\addlinespace[0.3em]
\multicolumn{11}{l}{\textbf{ }}\\
\hspace{1em}300 & 0.0 & 0.3 & 0.015 & 0.276 & 0.073 & 0.140 & 0.072 & 0.138 & 0.080 & 0.176\\
\hspace{1em}500 & 0.0 & 0.3 & -0.010 & 0.210 & 0.062 & 0.198 & 0.062 & 0.197 & 0.071 & 0.250\\
\hspace{1em}1000 & 0.0 & 0.3 & 0.002 & 0.144 & 0.056 & 0.286 & 0.056 & 0.286 & 0.062 & 0.396\\
\hspace{1em}3000 & 0.0 & 0.3 & 0.001 & 0.083 & 0.056 & 0.675 & 0.058 & 0.677 & 0.058 & 0.852\\
\addlinespace[0.3em]
\multicolumn{11}{l}{\textbf{ }}\\
\hspace{1em}300 & 0.0 & 0.6 & 0.019 & 0.347 & 0.081 & 0.117 & 0.082 & 0.120 & 0.092 & 0.154\\
\hspace{1em}500 & 0.0 & 0.6 & -0.012 & 0.264 & 0.072 & 0.156 & 0.070 & 0.154 & 0.082 & 0.202\\
\hspace{1em}1000 & 0.0 & 0.6 & 0.004 & 0.184 & 0.061 & 0.208 & 0.061 & 0.208 & 0.073 & 0.304\\
\hspace{1em}3000 & 0.0 & 0.6 & 0.000 & 0.106 & 0.061 & 0.496 & 0.060 & 0.497 & 0.064 & 0.672\\
\bottomrule
\end{tabular}
\end{table}

\begin{table}[htpb!]
    \centering
    \caption{$ATT_S$}
    \label{tableATTS}
    
\begin{tabular}[t]{ccccccccccc}
\toprule

&  &  &  &  & \multicolumn{2}{c}{HAC}  & \multicolumn{2}{c}{HAC Bootstrap}  & \multicolumn{2}{c}{HAC Bootstrap}\\
&&&&& & & & & \multicolumn{2}{c}{(Uniform)}\\

\cmidrule(lr){6-7} 
\cmidrule(lr){8-9} 
\cmidrule(lr){10-11}

N& $\rho_X$ & $\rho_Y$ & Bias & RMSE & Size & Power & Size & Power & Size & Power\\
\midrule
\addlinespace[0.3em]
\multicolumn{11}{l}{\textbf{ }}\\
\hspace{1em}300 & 0.0 & 0.0 & 0.004 & 0.291 & 0.072 & 0.134 & 0.074 & 0.134 & 0.077 & 0.176\\
\hspace{1em}500 & 0.0 & 0.0 & -0.001 & 0.221 & 0.058 & 0.166 & 0.058 & 0.166 & 0.078 & 0.246\\
\hspace{1em}1000 & 0.0 & 0.0 & -0.003 & 0.159 & 0.062 & 0.272 & 0.062 & 0.274 & 0.062 & 0.395\\
\hspace{1em}3000 & 0.0 & 0.0 & 0.002 & 0.088 & 0.049 & 0.613 & 0.048 & 0.613 & 0.058 & 0.836\\
\addlinespace[0.3em]
\multicolumn{11}{l}{\textbf{ }}\\
\hspace{1em}300 & 0.3 & 0.0 & 0.001 & 0.290 & 0.068 & 0.130 & 0.070 & 0.131 & 0.070 & 0.174\\
\hspace{1em}500 & 0.3 & 0.0 & -0.002 & 0.223 & 0.058 & 0.168 & 0.059 & 0.169 & 0.068 & 0.215\\
\hspace{1em}1000 & 0.3 & 0.0 & -0.001 & 0.161 & 0.070 & 0.255 & 0.071 & 0.255 & 0.064 & 0.389\\
\hspace{1em}3000 & 0.3 & 0.0 & 0.000 & 0.090 & 0.051 & 0.618 & 0.053 & 0.619 & 0.052 & 0.814\\
\addlinespace[0.3em]
\multicolumn{11}{l}{\textbf{ }}\\
\hspace{1em}300 & 0.6 & 0.0 & 0.003 & 0.291 & 0.064 & 0.134 & 0.064 & 0.136 & 0.082 & 0.168\\
\hspace{1em}500 & 0.6 & 0.0 & 0.002 & 0.224 & 0.058 & 0.160 & 0.058 & 0.158 & 0.070 & 0.219\\
\hspace{1em}1000 & 0.6 & 0.0 & -0.007 & 0.161 & 0.056 & 0.276 & 0.056 & 0.276 & 0.057 & 0.360\\
\hspace{1em}3000 & 0.6 & 0.0 & 0.002 & 0.089 & 0.052 & 0.597 & 0.052 & 0.599 & 0.052 & 0.785\\
\addlinespace[0.3em]
\multicolumn{11}{l}{\textbf{ }}\\
\hspace{1em}300 & 0.3 & 0.3 & 0.002 & 0.320 & 0.073 & 0.126 & 0.073 & 0.124 & 0.082 & 0.170\\
\hspace{1em}500 & 0.3 & 0.3 & -0.003 & 0.242 & 0.058 & 0.156 & 0.059 & 0.156 & 0.074 & 0.198\\
\hspace{1em}1000 & 0.3 & 0.3 & -0.002 & 0.176 & 0.069 & 0.236 & 0.068 & 0.236 & 0.072 & 0.350\\
\hspace{1em}3000 & 0.3 & 0.3 & 0.000 & 0.099 & 0.057 & 0.547 & 0.057 & 0.544 & 0.060 & 0.745\\
\addlinespace[0.3em]
\multicolumn{11}{l}{\textbf{ }}\\
\hspace{1em}300 & 0.3 & 0.6 & 0.003 & 0.427 & 0.082 & 0.126 & 0.084 & 0.126 & 0.102 & 0.154\\
\hspace{1em}500 & 0.3 & 0.6 & -0.005 & 0.319 & 0.065 & 0.130 & 0.064 & 0.130 & 0.094 & 0.168\\
\hspace{1em}1000 & 0.3 & 0.6 & -0.002 & 0.234 & 0.080 & 0.176 & 0.080 & 0.176 & 0.074 & 0.248\\
\hspace{1em}3000 & 0.3 & 0.6 & 0.000 & 0.133 & 0.061 & 0.360 & 0.062 & 0.362 & 0.073 & 0.515\\
\addlinespace[0.3em]
\multicolumn{11}{l}{\textbf{ }}\\
\hspace{1em}300 & 0.6 & 0.3 & -0.001 & 0.327 & 0.078 & 0.128 & 0.078 & 0.126 & 0.067 & 0.154\\
\hspace{1em}500 & 0.6 & 0.3 & -0.002 & 0.245 & 0.062 & 0.154 & 0.063 & 0.154 & 0.068 & 0.173\\
\hspace{1em}1000 & 0.6 & 0.3 & 0.000 & 0.179 & 0.077 & 0.232 & 0.076 & 0.234 & 0.063 & 0.304\\
\hspace{1em}3000 & 0.6 & 0.3 & 0.000 & 0.100 & 0.058 & 0.535 & 0.057 & 0.533 & 0.056 & 0.685\\
\addlinespace[0.3em]
\multicolumn{11}{l}{\textbf{ }}\\
\hspace{1em}300 & 0.6 & 0.6 & 0.000 & 0.437 & 0.095 & 0.115 & 0.096 & 0.114 & 0.083 & 0.135\\
\hspace{1em}500 & 0.6 & 0.6 & -0.004 & 0.327 & 0.068 & 0.125 & 0.066 & 0.126 & 0.078 & 0.141\\
\hspace{1em}1000 & 0.6 & 0.6 & 0.000 & 0.238 & 0.074 & 0.168 & 0.075 & 0.167 & 0.084 & 0.220\\
\hspace{1em}3000 & 0.6 & 0.6 & 0.000 & 0.134 & 0.059 & 0.352 & 0.060 & 0.351 & 0.062 & 0.452\\
\addlinespace[0.3em]
\multicolumn{11}{l}{\textbf{ }}\\
\hspace{1em}300 & 0.0 & 0.3 & 0.003 & 0.319 & 0.072 & 0.125 & 0.074 & 0.128 & 0.074 & 0.166\\
\hspace{1em}500 & 0.0 & 0.3 & -0.009 & 0.243 & 0.062 & 0.160 & 0.063 & 0.158 & 0.082 & 0.214\\
\hspace{1em}1000 & 0.0 & 0.3 & -0.002 & 0.175 & 0.066 & 0.238 & 0.068 & 0.238 & 0.067 & 0.358\\
\hspace{1em}3000 & 0.0 & 0.3 & -0.001 & 0.099 & 0.059 & 0.554 & 0.060 & 0.551 & 0.056 & 0.751\\
\addlinespace[0.3em]
\multicolumn{11}{l}{\textbf{ }}\\
\hspace{1em}300 & 0.0 & 0.6 & 0.004 & 0.425 & 0.084 & 0.123 & 0.083 & 0.124 & 0.107 & 0.160\\
\hspace{1em}500 & 0.0 & 0.6 & -0.012 & 0.321 & 0.068 & 0.133 & 0.067 & 0.132 & 0.098 & 0.177\\
\hspace{1em}1000 & 0.0 & 0.6 & -0.002 & 0.233 & 0.070 & 0.178 & 0.071 & 0.178 & 0.086 & 0.257\\
\hspace{1em}3000 & 0.0 & 0.6 & 0.000 & 0.133 & 0.065 & 0.362 & 0.064 & 0.360 & 0.066 & 0.521\\
\bottomrule
\end{tabular}

\end{table}

\begin{table}[htpb!]
    \centering
    \caption{$ASN$}
    \label{tableASN}
\begin{tabular}[t]{ccccccccccc}
\toprule

&  &  &  &  & \multicolumn{2}{c}{HAC}  & \multicolumn{2}{c}{HAC Bootstrap}  & \multicolumn{2}{c}{HAC Bootstrap}\\
&&&&& & & & & \multicolumn{2}{c}{(Uniform)}\\

\cmidrule(lr){6-7} 
\cmidrule(lr){8-9} 
\cmidrule(lr){10-11}

N& $\rho_X$ & $\rho_Y$ & Bias & RMSE & Size & Power & Size & Power & Size & Power\\
\midrule
\addlinespace[0.3em]
\multicolumn{11}{l}{\textbf{ }}\\
\hspace{1em}300 & 0.0 & 0.0 & 0.005 & 0.185 & 0.060 & 0.199 & 0.062 & 0.199 & 0.082 & 0.280\\
\hspace{1em}500 & 0.0 & 0.0 & 0.002 & 0.146 & 0.059 & 0.311 & 0.059 & 0.312 & 0.073 & 0.381\\
\hspace{1em}1000 & 0.0 & 0.0 & 0.000 & 0.102 & 0.052 & 0.505 & 0.052 & 0.504 & 0.068 & 0.633\\
\hspace{1em}3000 & 0.0 & 0.0 & 0.002 & 0.059 & 0.056 & 0.918 & 0.055 & 0.918 & 0.069 & 0.975\\
\addlinespace[0.3em]
\multicolumn{11}{l}{\textbf{ }}\\
\hspace{1em}300 & 0.3 & 0.0 & 0.004 & 0.191 & 0.070 & 0.203 & 0.069 & 0.202 & 0.090 & 0.282\\
\hspace{1em}500 & 0.3 & 0.0 & 0.001 & 0.145 & 0.064 & 0.290 & 0.062 & 0.290 & 0.067 & 0.368\\
\hspace{1em}1000 & 0.3 & 0.0 & -0.002 & 0.107 & 0.062 & 0.518 & 0.064 & 0.516 & 0.071 & 0.624\\
\hspace{1em}3000 & 0.3 & 0.0 & 0.002 & 0.058 & 0.046 & 0.919 & 0.044 & 0.920 & 0.051 & 0.974\\
\addlinespace[0.3em]
\multicolumn{11}{l}{\textbf{ }}\\
\hspace{1em}300 & 0.6 & 0.0 & 0.007 & 0.184 & 0.061 & 0.194 & 0.062 & 0.193 & 0.081 & 0.262\\
\hspace{1em}500 & 0.6 & 0.0 & 0.003 & 0.146 & 0.056 & 0.293 & 0.056 & 0.294 & 0.086 & 0.382\\
\hspace{1em}1000 & 0.6 & 0.0 & 0.000 & 0.102 & 0.060 & 0.500 & 0.060 & 0.499 & 0.066 & 0.602\\
\hspace{1em}3000 & 0.6 & 0.0 & 0.002 & 0.059 & 0.055 & 0.917 & 0.057 & 0.917 & 0.070 & 0.962\\
\addlinespace[0.3em]
\multicolumn{11}{l}{\textbf{ }}\\
\hspace{1em}300 & 0.3 & 0.3 & 0.005 & 0.207 & 0.076 & 0.193 & 0.074 & 0.192 & 0.092 & 0.262\\
\hspace{1em}500 & 0.3 & 0.3 & 0.001 & 0.157 & 0.064 & 0.265 & 0.064 & 0.264 & 0.076 & 0.362\\
\hspace{1em}1000 & 0.3 & 0.3 & -0.002 & 0.115 & 0.064 & 0.462 & 0.064 & 0.464 & 0.076 & 0.582\\
\hspace{1em}3000 & 0.3 & 0.3 & 0.003 & 0.063 & 0.053 & 0.875 & 0.052 & 0.874 & 0.055 & 0.947\\
\addlinespace[0.3em]
\multicolumn{11}{l}{\textbf{ }}\\
\hspace{1em}300 & 0.3 & 0.6 & 0.006 & 0.271 & 0.078 & 0.154 & 0.078 & 0.154 & 0.114 & 0.228\\
\hspace{1em}500 & 0.3 & 0.6 & 0.001 & 0.207 & 0.070 & 0.198 & 0.070 & 0.196 & 0.090 & 0.280\\
\hspace{1em}1000 & 0.3 & 0.6 & -0.001 & 0.150 & 0.064 & 0.330 & 0.063 & 0.333 & 0.086 & 0.423\\
\hspace{1em}3000 & 0.3 & 0.6 & 0.003 & 0.085 & 0.060 & 0.673 & 0.059 & 0.674 & 0.071 & 0.783\\
\addlinespace[0.3em]
\multicolumn{11}{l}{\textbf{ }}\\
\hspace{1em}300 & 0.6 & 0.3 & 0.006 & 0.210 & 0.074 & 0.196 & 0.072 & 0.196 & 0.092 & 0.246\\
\hspace{1em}500 & 0.6 & 0.3 & -0.002 & 0.157 & 0.064 & 0.272 & 0.064 & 0.274 & 0.080 & 0.347\\
\hspace{1em}1000 & 0.6 & 0.3 & 0.000 & 0.116 & 0.070 & 0.464 & 0.070 & 0.464 & 0.081 & 0.561\\
\hspace{1em}3000 & 0.6 & 0.3 & 0.003 & 0.063 & 0.052 & 0.868 & 0.051 & 0.866 & 0.058 & 0.941\\
\addlinespace[0.3em]
\multicolumn{11}{l}{\textbf{ }}\\
\hspace{1em}300 & 0.6 & 0.6 & 0.008 & 0.275 & 0.080 & 0.162 & 0.082 & 0.162 & 0.116 & 0.220\\
\hspace{1em}500 & 0.6 & 0.6 & -0.002 & 0.208 & 0.070 & 0.203 & 0.069 & 0.203 & 0.105 & 0.273\\
\hspace{1em}1000 & 0.6 & 0.6 & 0.001 & 0.152 & 0.074 & 0.316 & 0.074 & 0.316 & 0.103 & 0.409\\
\hspace{1em}3000 & 0.6 & 0.6 & 0.004 & 0.085 & 0.060 & 0.668 & 0.060 & 0.667 & 0.073 & 0.765\\
\addlinespace[0.3em]
\multicolumn{11}{l}{\textbf{ }}\\
\hspace{1em}300 & 0.0 & 0.3 & 0.003 & 0.206 & 0.071 & 0.193 & 0.070 & 0.192 & 0.094 & 0.275\\
\hspace{1em}500 & 0.0 & 0.3 & 0.001 & 0.156 & 0.060 & 0.274 & 0.061 & 0.270 & 0.075 & 0.361\\
\hspace{1em}1000 & 0.0 & 0.3 & 0.000 & 0.114 & 0.058 & 0.470 & 0.058 & 0.472 & 0.076 & 0.583\\
\hspace{1em}3000 & 0.0 & 0.3 & 0.003 & 0.064 & 0.056 & 0.875 & 0.055 & 0.874 & 0.064 & 0.947\\
\addlinespace[0.3em]
\multicolumn{11}{l}{\textbf{ }}\\
\hspace{1em}300 & 0.0 & 0.6 & 0.004 & 0.270 & 0.080 & 0.165 & 0.080 & 0.162 & 0.112 & 0.236\\
\hspace{1em}500 & 0.0 & 0.6 & 0.001 & 0.205 & 0.070 & 0.198 & 0.072 & 0.200 & 0.094 & 0.288\\
\hspace{1em}1000 & 0.0 & 0.6 & 0.001 & 0.150 & 0.068 & 0.323 & 0.068 & 0.323 & 0.090 & 0.428\\
\hspace{1em}3000 & 0.0 & 0.6 & 0.004 & 0.085 & 0.062 & 0.674 & 0.063 & 0.674 & 0.076 & 0.791\\
\bottomrule
\end{tabular}
\end{table}

\begin{table}[htpb!]
    \centering
    \caption{$AST$}
    \label{tableAST}
\begin{tabular}[t]{ccccccccccc}
\toprule

&  &  &  &  & \multicolumn{2}{c}{HAC}  & \multicolumn{2}{c}{HAC Bootstrap}  & \multicolumn{2}{c}{HAC Bootstrap}\\
&&&&& & & & & \multicolumn{2}{c}{(Uniform)}\\

\cmidrule(lr){6-7} 
\cmidrule(lr){8-9} 
\cmidrule(lr){10-11}

N& $\rho_X$ & $\rho_Y$ & Bias & RMSE & Size & Power & Size & Power & Size & Power\\
\midrule
\addlinespace[0.3em]
\multicolumn{11}{l}{\textbf{ }}\\
\hspace{1em}300 & 0.0 & 0.0 & 0.000 & 0.325 & 0.066 & 0.121 & 0.066 & 0.122 & 0.106 & 0.190\\
\hspace{1em}500 & 0.0 & 0.0 & 0.002 & 0.249 & 0.058 & 0.136 & 0.059 & 0.138 & 0.091 & 0.240\\
\hspace{1em}1000 & 0.0 & 0.0 & -0.001 & 0.174 & 0.056 & 0.229 & 0.055 & 0.230 & 0.068 & 0.378\\
\hspace{1em}3000 & 0.0 & 0.0 & 0.003 & 0.097 & 0.052 & 0.516 & 0.050 & 0.517 & 0.059 & 0.790\\
\addlinespace[0.3em]
\multicolumn{11}{l}{\textbf{ }}\\
\hspace{1em}300 & 0.3 & 0.0 & -0.012 & 0.323 & 0.076 & 0.135 & 0.076 & 0.135 & 0.100 & 0.210\\
\hspace{1em}500 & 0.3 & 0.0 & 0.005 & 0.249 & 0.068 & 0.149 & 0.067 & 0.148 & 0.076 & 0.216\\
\hspace{1em}1000 & 0.3 & 0.0 & -0.002 & 0.173 & 0.055 & 0.224 & 0.056 & 0.226 & 0.080 & 0.370\\
\hspace{1em}3000 & 0.3 & 0.0 & -0.002 & 0.102 & 0.060 & 0.535 & 0.060 & 0.537 & 0.058 & 0.800\\
\addlinespace[0.3em]
\multicolumn{11}{l}{\textbf{ }}\\
\hspace{1em}300 & 0.6 & 0.0 & 0.000 & 0.326 & 0.068 & 0.114 & 0.072 & 0.114 & 0.100 & 0.195\\
\hspace{1em}500 & 0.6 & 0.0 & 0.003 & 0.251 & 0.060 & 0.152 & 0.060 & 0.153 & 0.088 & 0.228\\
\hspace{1em}1000 & 0.6 & 0.0 & -0.005 & 0.176 & 0.061 & 0.237 & 0.060 & 0.238 & 0.061 & 0.342\\
\hspace{1em}3000 & 0.6 & 0.0 & 0.003 & 0.097 & 0.050 & 0.498 & 0.050 & 0.496 & 0.045 & 0.770\\
\addlinespace[0.3em]
\multicolumn{11}{l}{\textbf{ }}\\
\hspace{1em}300 & 0.3 & 0.3 & -0.013 & 0.345 & 0.080 & 0.130 & 0.080 & 0.130 & 0.109 & 0.201\\
\hspace{1em}500 & 0.3 & 0.3 & 0.004 & 0.265 & 0.067 & 0.131 & 0.067 & 0.130 & 0.071 & 0.208\\
\hspace{1em}1000 & 0.3 & 0.3 & -0.003 & 0.185 & 0.058 & 0.210 & 0.059 & 0.210 & 0.076 & 0.338\\
\hspace{1em}3000 & 0.3 & 0.3 & -0.001 & 0.109 & 0.056 & 0.496 & 0.058 & 0.495 & 0.059 & 0.736\\
\addlinespace[0.3em]
\multicolumn{11}{l}{\textbf{ }}\\
\hspace{1em}300 & 0.3 & 0.6 & -0.016 & 0.441 & 0.091 & 0.117 & 0.091 & 0.117 & 0.116 & 0.189\\
\hspace{1em}500 & 0.3 & 0.6 & 0.004 & 0.334 & 0.068 & 0.110 & 0.069 & 0.110 & 0.092 & 0.179\\
\hspace{1em}1000 & 0.3 & 0.6 & -0.005 & 0.238 & 0.064 & 0.165 & 0.065 & 0.164 & 0.077 & 0.252\\
\hspace{1em}3000 & 0.3 & 0.6 & 0.000 & 0.140 & 0.060 & 0.324 & 0.062 & 0.324 & 0.066 & 0.524\\
\addlinespace[0.3em]
\multicolumn{11}{l}{\textbf{ }}\\
\hspace{1em}300 & 0.6 & 0.3 & -0.014 & 0.346 & 0.076 & 0.126 & 0.076 & 0.126 & 0.090 & 0.191\\
\hspace{1em}500 & 0.6 & 0.3 & 0.008 & 0.266 & 0.064 & 0.124 & 0.064 & 0.126 & 0.076 & 0.178\\
\hspace{1em}1000 & 0.6 & 0.3 & -0.003 & 0.185 & 0.060 & 0.197 & 0.060 & 0.196 & 0.071 & 0.328\\
\hspace{1em}3000 & 0.6 & 0.3 & -0.001 & 0.110 & 0.060 & 0.481 & 0.060 & 0.482 & 0.056 & 0.708\\
\addlinespace[0.3em]
\multicolumn{11}{l}{\textbf{ }}\\
\hspace{1em}300 & 0.6 & 0.6 & -0.017 & 0.444 & 0.085 & 0.116 & 0.086 & 0.116 & 0.106 & 0.174\\
\hspace{1em}500 & 0.6 & 0.6 & 0.008 & 0.337 & 0.068 & 0.100 & 0.066 & 0.102 & 0.082 & 0.144\\
\hspace{1em}1000 & 0.6 & 0.6 & -0.005 & 0.238 & 0.062 & 0.158 & 0.062 & 0.158 & 0.082 & 0.236\\
\hspace{1em}3000 & 0.6 & 0.6 & 0.001 & 0.141 & 0.060 & 0.322 & 0.062 & 0.324 & 0.064 & 0.485\\
\addlinespace[0.3em]
\multicolumn{11}{l}{\textbf{ }}\\
\hspace{1em}300 & 0.0 & 0.3 & -0.012 & 0.343 & 0.078 & 0.122 & 0.074 & 0.122 & 0.097 & 0.196\\
\hspace{1em}500 & 0.0 & 0.3 & 0.000 & 0.263 & 0.062 & 0.128 & 0.063 & 0.132 & 0.071 & 0.206\\
\hspace{1em}1000 & 0.0 & 0.3 & -0.004 & 0.185 & 0.060 & 0.210 & 0.060 & 0.214 & 0.070 & 0.338\\
\hspace{1em}3000 & 0.0 & 0.3 & -0.002 & 0.108 & 0.052 & 0.494 & 0.051 & 0.494 & 0.063 & 0.747\\
\addlinespace[0.3em]
\multicolumn{11}{l}{\textbf{ }}\\
\hspace{1em}300 & 0.0 & 0.6 & -0.015 & 0.439 & 0.091 & 0.113 & 0.092 & 0.112 & 0.120 & 0.184\\
\hspace{1em}500 & 0.0 & 0.6 & 0.000 & 0.333 & 0.064 & 0.106 & 0.065 & 0.107 & 0.080 & 0.170\\
\hspace{1em}1000 & 0.0 & 0.6 & -0.006 & 0.238 & 0.062 & 0.165 & 0.063 & 0.163 & 0.070 & 0.244\\
\hspace{1em}3000 & 0.0 & 0.6 & 0.000 & 0.139 & 0.060 & 0.331 & 0.060 & 0.330 & 0.067 & 0.530\\
\bottomrule
\end{tabular}
\end{table}

\renewcommand\arraystretch{1}

\section{An empirical illustration: Pay-As-You-Throw policies in Italy}\label{EmpiricalPart}

We apply the proposed methodology to estimate the direct and spillover effects of Pay-As-You-Throw (PAYT) municipal waste pricing schemes on residual household waste in Emilia-Romagna, a large region in northern Italy with over $4.4$ million inhabitants across $328$ municipalities. Under the standard flat-rate waste tax, the marginal cost of disposing of an extra bag of unsorted waste is zero. PAYT instead
links the fee to the volume or frequency of residual waste collection, so households face a positive marginal price and have an incentive to generate
less waste and recycle more  \citep{FullertonKinnaman1996, Kinnaman2006, BelGradus2016}. For Italian municipalities, \citet{Bucciol2015} find that such unit-based schemes lead to sizeable reductions in unsorted waste and
higher recycling rates.

At the same time, charging per unit of residual waste can induce illegal dumping or ``waste tourism'', as residents dispose of unsorted waste in neighbouring municipalities that still rely on flat-rate fees or open
roadside containers \citep{FullertonKinnaman1996, Carattini2018,
Bucciol2025}. Because Italian municipalities organise waste collection and set tariffs independently across contiguous jurisdictions, local PAYT
adoption is likely to generate both direct effects and cross-border
spillovers. Ignoring positive spillovers on neighbouring non-adopting
municipalities contaminates the control group in standard DiD estimation:
the estimated direct reduction in waste is overstated, and cross-border
waste displacement goes undetected.

In Italy, unit-based municipal waste charging takes two main legal forms. The
first is the \emph{Tariffa Corrispettiva Puntuale} (TCP), a private-law
service fee that can be introduced when the waste operator installs
individual metering systems (such as microchipped bins or tagged bags) to
record each user's disposals. The second is the \emph{TARI Tributo Puntuale}
(TTP), which remains a municipal tax but includes a variable, quantity-based
component. Our empirical analysis focuses on the rollout of TCP as the
policy of interest, while accounting for TTP adoption when defining exposure
to unit-based pricing in neighbouring municipalities.

In Italy, municipalities moving away from the standard flat-rate waste tax
(\emph{TARI}) can adopt unit-based pricing in two forms. Under the \emph{Tariffa Corrispettiva Puntuale} (TCP), the waste operator bills households directly for the service, using microchipped bins or tagged bags to track residual waste. Under the \emph{TARI Tributo Puntuale} (TTP), the charge remains a municipal tax, though part of the bill depends on measured waste. We focus on the rollout of TCP as our treatment, but we also include TTP when defining exposure to neighbouring municipalities, since TTP also uses microchipped containers and can generate similar cross-border spillovers.

\subsection{Institutional background and data}
\label{sec:institutional_background_data}

Our primary data source is the annual municipal waste database maintained by the Regional Agency for Environmental Protection and Energy of Emilia-Romagna (ARPAE) over the period 2015--2023. The data set covers all $328$ regional municipalities, identified through their official ISTAT codes, and reports annual municipal waste flows expressed in kilograms per inhabitant. Our outcome of interest, $Y_{it}$, is annual residual (unsorted) municipal waste per capita (in kg/person), which represents the direct target of unit-based charging. We merge these data with an institutional data set on the year and type of tariff adoption (TCP or TTP) across Emilia-Romagna municipalities, and with predetermined municipal characteristics including total municipal waste per capita in 2015 and population density (inhabitants per $\text{km}^2$) from the 2011 Italian Population Census. In the spillover propensity score model, we include both predetermined characteristics and their spatial lags. To this end, we have constructed a spatial weights matrix of the $328$ municipalities from official ISTAT administrative boundary polygons, using a first-order queen-contiguity criterion, with $w_{ij}=1$ if municipalities $i$ and $j$ share a common boundary point and $w_{ij}=0$ otherwise.

After Emilia-Romagna Regional Law 16/2015, many municipalities adopted TCP between 2017 and 2019. In our baseline specification, we pool municipalities
that that officially adopted TCP in 2017, 2018, or 2019 into a single treatment cohort and assign it a common policy onset of $g=2017$. We use $g-1=2016$ as the reference year for estimating post-treatment effects over 2017--2023 and assess pre-treatment trends using changes in outcomes from 2015 to 2016. Pooling the 2017--2019 adopters with onset in 2017 is motivated by an important institutional feature of PAYT implementation: before the formal accounting transition to TCP, adopting municipalities typically undergo a preparatory phase lasting several months, during which open roadside containers are replaced with door-to-door microchipped bins, measurement transponders are distributed to households, and dry-run trial collections are conducted. Setting the common onset at 2017 captures these operational and behavioural adjustments from the beginning of the transition phase while ensuring a sufficiently large number of treated and exposed units in each cell. To work with a completely balanced panel and a clean never-treated control group over the entire 2015--2023 period, we exclude from the outset $11$ municipalities formed through administrative mergers between 2014 and 2019 (which lack continuous 2015--2023 waste series or 2011 Census density under their post-merger ISTAT code) and $18$ late-adopting municipalities that introduced TCP between 2020 and 2023. This yields a balanced panel of $N = 299$ municipalities observed every year from 2015 to 2023 ($58$ treated municipalities in the 2017--2019 TCP wave and $241$ never-treated municipalities).

To define spatial spillover exposure $S_i$, we consider the share of municipality $i$'s first-order geographical neighbours ($\Na(i,1)\setminus\{i\}$) that have adopted unit-based pricing (TCP or TTP) by 2019. Specifically, let $\widetilde{D}_j \in \{0,1\}$ denote the indicator equal to $1$ if neighbour $j$ has adopted TCP or TTP by 2019. We define the binary exposure indicator as
\begin{equation}\label{eq:emp_exposure}
S_i = \i\left\{ \frac{1}{|\Na(i,1)\setminus\{i\}|} \sum_{j \in \Na(i,1)\setminus\{i\}} \widetilde{D}_j \ge \bar{s} \right\},
\end{equation}
where $\bar{s} \in (0,1)$ is a pre-specified exposure threshold. In our main specification we set $\bar{s} = 0.40$ (so that a municipality is classified as exposed when at least $40\%$ of its contiguous neighbours implement unit-based pricing), and we examine the sensitivity of our estimates across thresholds $\bar{s} \in \{0.30, 0.40, 0.50\}$.

\begin{figure}[H]
    \centering
    \caption{Geographical distribution of treatment and spatial exposure across Emilia-Romagna municipalities ($\bar{s} = 0.40$)}
    \includegraphics[width=0.82\linewidth]{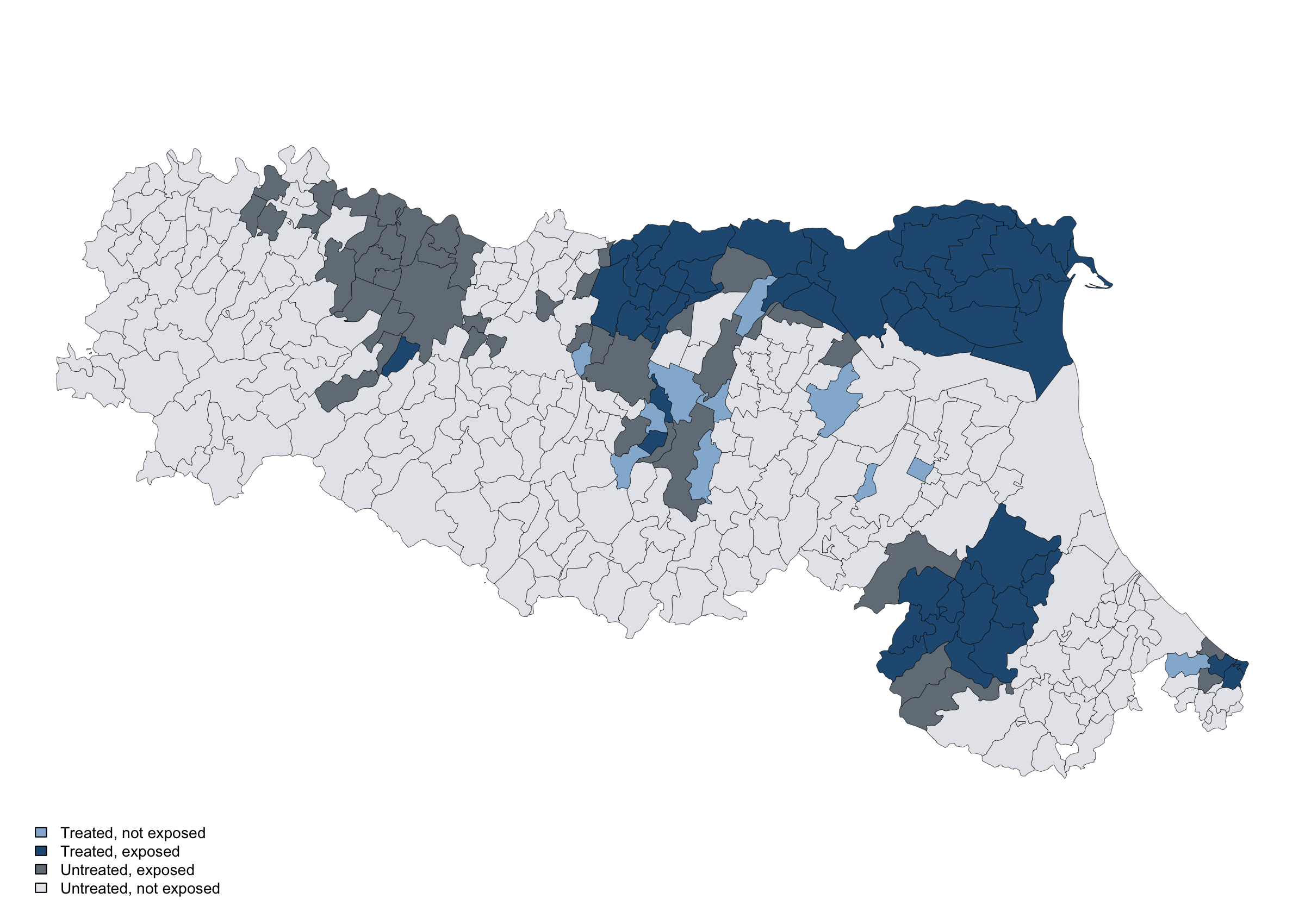}
    \label{map}
    \vspace{1mm}
    \begin{minipage}{\linewidth}\footnotesize
    \textit{Notes:} The map displays all $328$ Emilia-Romagna municipalities in the 2019 regional network used to construct the spatial exposure indicator $S_i$ at $\bar{s} = 0.40$. The balanced estimation sample ($N = 299$) excludes $11$ municipalities formed by 2014--2019 administrative mergers and $18$ late TCP adopters in 2020--2023.
    \end{minipage}
\end{figure}

\hyperref[map]{Figure~\ref{map}} displays the geographical distribution of the four treatment--exposure groups across Emilia-Romagna at the baseline threshold $\bar{s} = 0.40$: isolated untreated municipalities ($G_i=0, S_i=0$), exposed untreated municipalities ($G_i=0, S_i=1$), isolated treated municipalities ($G_i=1, S_i=0$), and exposed treated municipalities ($G_i=1, S_i=1$). The map shows pronounced spatial clustering of TCP adoption in the central plains and along the Via Emilia corridor, generating substantial spatial exposure both among neighbouring adopters and along the borders of non-adopting municipalities.

\begin{figure}[H]
    \centering
    \caption{Trends in residual waste per capita (kg/person) by treatment and exposure status ($\bar{s} = 0.40$)}
    \label{fig:trends}
    \includegraphics[width=0.82\linewidth]{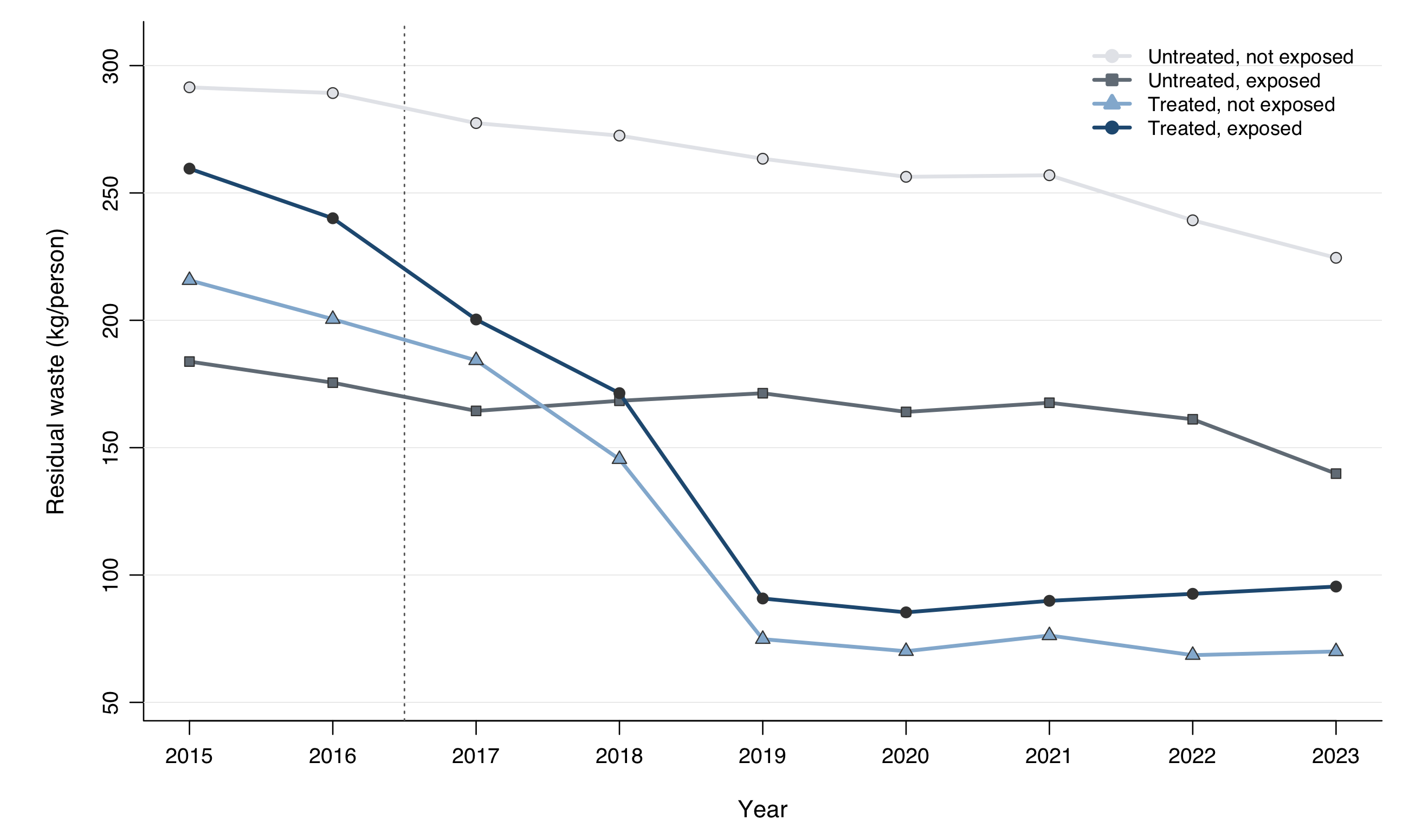}
\end{figure}

\hyperref[tab:payt_pre_post_descriptives]{Table~\ref{tab:payt_pre_post_descriptives}} reports descriptive statistics for the balanced panel ($N = 299$) before (2015--2016) and after (2017--2023) the 2017 policy adoption, disaggregated across the four treatment--exposure cells at $\bar{s} = 0.40$, while \hyperref[fig:trends]{Figure~\ref{fig:trends}} plots the evolution of average residual waste per capita over 2015--2023 across the four groups. Prior to 2017, treated municipalities and exposed untreated municipalities exhibit substantially higher population density ($295.0$, $254.1$, and $287.8$ inhabitants/$\text{km}^2$, respectively) than unexposed untreated municipalities ($191.9$ inhabitants/$\text{km}^2$), as well as higher neighbouring population density ($407.6$, $233.5$, and $267.0$ vs.\ $201.6$ inhabitants/$\text{km}^2$), confirming that PAYT adoption and spatial exposure are systematically related to local urbanization and motivating our double-IPW adjustment. At the same time, \hyperref[fig:trends]{Figure~\ref{fig:trends}} shows that between 2015 and 2016 the four treatment--exposure groups follow parallel trajectories in residual waste per capita, while a sharp divergence emerges starting from 2017: average residual waste per capita falls from $208.1$ to $98.5$ kg/person in unexposed treated municipalities and from $249.8$ to $118.0$ kg/person in exposed treated municipalities between the pre- and post-policy periods, while the time evolution of untreated municipalities is much flatter.

\begin{table}[H]
\centering
\caption{Descriptive statistics before and after policy adoption ($\bar{s} = 0.40$)}
\label{tab:payt_pre_post_descriptives}
\small
\setlength{\tabcolsep}{3.5pt}
\begin{tabular}{lrrrrrrrr}
\toprule
 & \multicolumn{4}{c}{Pre (2015--2016)} & \multicolumn{4}{c}{Post (2017--2023)} \\
\cmidrule(lr){2-5} \cmidrule(lr){6-9}
 & \multicolumn{2}{c}{Untreated} & \multicolumn{2}{c}{Treated} & \multicolumn{2}{c}{Untreated} & \multicolumn{2}{c}{Treated} \\
\cmidrule(lr){2-3} \cmidrule(lr){4-5} \cmidrule(lr){6-7} \cmidrule(lr){8-9}
Variable & Unexp. & Exp. & Unexp. & Exp. & Unexp. & Exp. & Unexp. & Exp. \\
\midrule
\multicolumn{9}{l}{\textit{Outcome}} \\
Residual waste (kg/person) & 290.3 & 179.7 & 208.1 & 249.8 & 255.8 & 162.4 & 98.5 & 118.0 \\
\addlinespace[3pt]
\multicolumn{9}{l}{\textit{Explanatory variables}} \\
Tot. waste in 2015 (kg/person) & 643.4 & 628.2 & 669.0 & 651.9 & -- & -- & -- & -- \\
Pop. dens. in 2011 (people/km$^2$) & 191.9 & 287.8 & 295.0 & 254.1 & -- & -- & -- & -- \\
Spatial lag of tot. waste (2015) & 640.5 & 630.7 & 649.7 & 662.9 & -- & -- & -- & -- \\
Spatial lag of pop. dens. (2011) & 201.6 & 267.0 & 407.6 & 233.5 & -- & -- & -- & -- \\
\midrule
Number of municipalities & 206 & 35 & 11 & 47 & 206 & 35 & 11 & 47 \\
\bottomrule
\end{tabular}
\begin{minipage}{\linewidth}\footnotesize
\textit{Notes:} Balanced panel of $N = 299$ municipalities observed over 2015--2023. Treated municipalities are those adopting TCP in the 2017--2019 wave; untreated municipalities are never-treated over 2015--2023. Spatial exposure is defined as having at least $\bar{s} = 40\%$ of first-order neighbouring municipalities adopting TCP or TTP by 2019. Explanatory variables are total municipal waste in 2015 and Census population density in 2011 and their their spatial lags.
\end{minipage}
\end{table}

\subsection{Empirical results}
\label{sec:empirical_results}

To control for differences in observable municipal characteristics, we estimate the treatment and spillover propensity scores by binary logit on the relevant subsamples described in \hyperref[Estimation]{Section~\ref{Estimation}}, using predetermined total municipal waste per capita in 2015 and population density from the 2011 Census. At the baseline threshold $\bar{s} = 0.40$, the balanced estimation panel across 2015--2023 comprises $N = 299$ municipalities in every year: $n_{C,0} = 206$ unexposed untreated municipalities, $n_{C,S} = 35$ exposed untreated municipalities, $n_{G,0} = 11$ unexposed treated municipalities, and $n_{G,S} = 47$ exposed treated municipalities. Pointwise $90\%$ and $95\%$ confidence intervals are computed using our network-HAC Gaussian bootstrap procedure ($B = 9,999$ replications).

\begin{figure}[H]
    \centering
    \caption{Dynamic treatment and spatial spillover effects on residual waste per capita ($\bar{s} = 0.40$)}
    \label{fig:event_study}
    \includegraphics[width=1\linewidth]{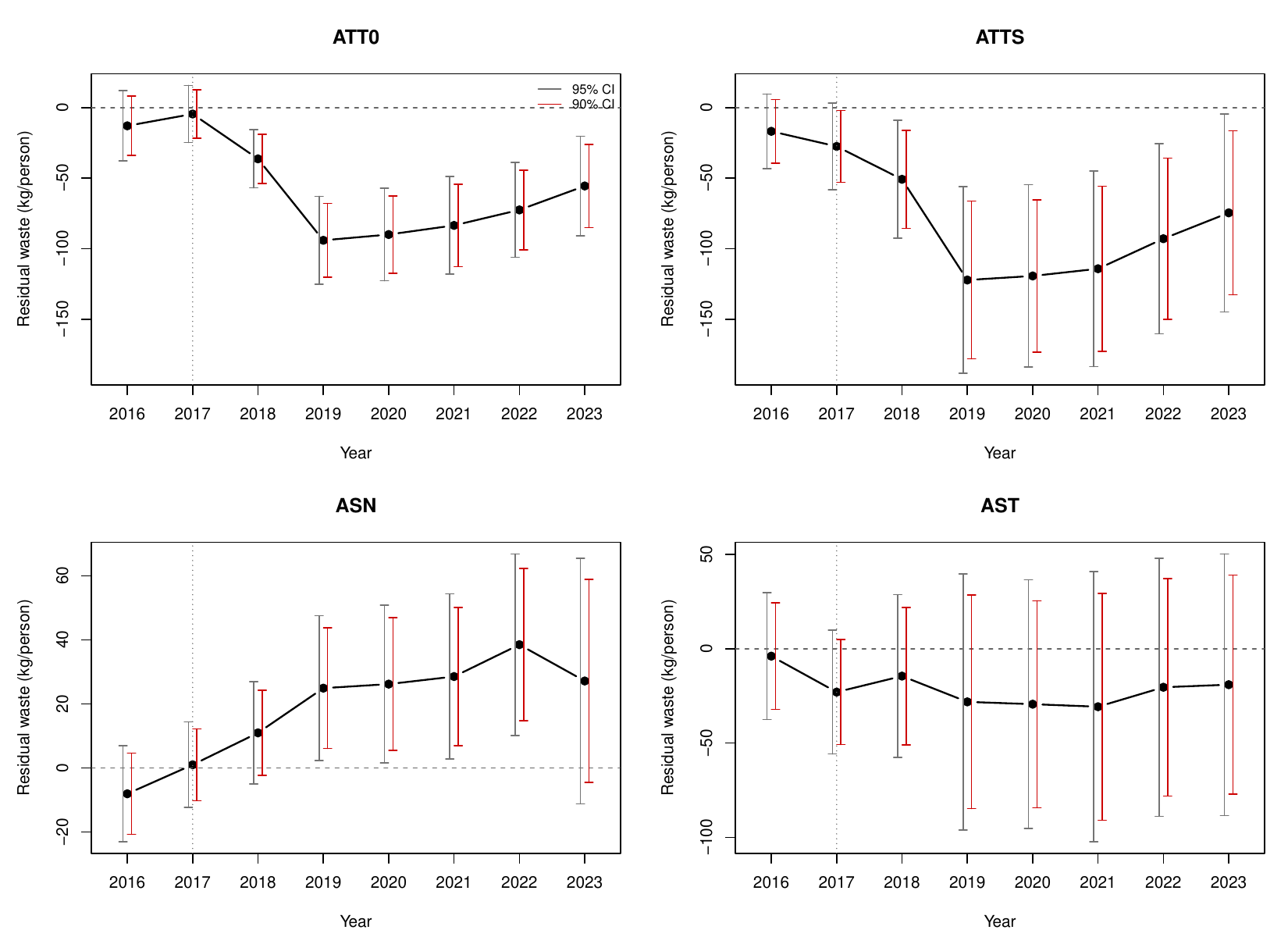}
    \vspace{1mm}
    \begin{minipage}{\linewidth}\footnotesize
    \textit{Notes:} Point estimates of $\widehat{ATT}^{2IPW}_0(t)$, $\widehat{ATT}^{2IPW}_S(t)$, $\widehat{ASN}^{2IPW}(t)$, and $\widehat{AST}^{2IPW}(t)$ (in kg per inhabitant) on the balanced panel ($N = 299$) for exposure threshold $\bar{s} = 0.40$. Vertical error bars denote $95\%$ (grey) and $90\%$ (red) network-HAC Gaussian bootstrap confidence intervals ($B = 9,999$).
    \end{minipage}
\end{figure}

\hyperref[fig:event_study]{Figure~\ref{fig:event_study}} plots the dynamic point estimates and $90\%$ and $95\%$ network-HAC bootstrap confidence intervals for the four causal parameters---denoted for brevity by $\widehat{ATT}^{2IPW}_0(t)$, $\widehat{ATT}^{2IPW}_S(t)$, $\widehat{ASN}^{2IPW}(t)$, and $\widehat{AST}^{2IPW}(t)$ for our pooled $g=2017$ cohort---over 2016--2023 at the baseline exposure threshold $\bar{s} = 0.40$. The two top-row panels share a common vertical scale to highlight the difference between the direct effect $\widehat{ATT}^{2IPW}_0(t)$ and the joint effect $\widehat{ATT}^{2IPW}_S(t)$.

In all four panels, the estimated parameters for the year 2016 are small and statistically indistinguishable from zero. Under \hyperref[as_NA]{Assumption~\ref*{as_NA}}, these results are consistent with the absence of differential pre-treatment trends in the untreated and unexposed potential outcome $Y_{it}(0,0)$ across the groups compared in each panel. 

In all four panels, the 2016 estimates are small and statistically
indistinguishable from zero. Under \hyperref[as_NA]{Assumption~\ref*{as_NA}},
this is consistent with parallel pre-treatment trends in $Y_{it}(0,0)$
across the compared groups, supporting the pre-policy analogues of
\hyperref[as_PT]{Assumption~\ref*{as_PT}} and \hyperref[as_PT2:a]{Assumption~\ref*{as_PT2:a}}. As noted in Remark~1, however, pre-treatment data cannot test the
post-treatment restrictions in Assumptions 4.b--4.d, which involve treated and
exposed potential outcomes. The direct effect of TCP adoption in the absence of exposure, $\widehat{ATT}^{2IPW}_0(t)$, is negative and statistically significant, ranging from $-4.57$ kg/person in 2017 to $-36.37$ kg/person in 2018 and $-94.08$ kg/person in 2019, and remaining persistent between $-55.59$ and $-89.99$ kg/person from 2020 through 2023. Further, for treated municipalities surrounded by at least $40\%$ of treated neighbours the joint effect $\widehat{ATT}^{2IPW}_S(t)$ drops further below zero, reaching $-50.85$ kg/person in 2018 and $-122.22$ kg/person in 2019, and remaining between $-74.62$ and $-119.35$ kg/person over 2020--2023. Hence, the estimated spillover effect on treated municipalities, $\widehat{AST}^{2IPW}(t)$, is consistently negative throughout the post-policy period (ranging from $-14.48$ to $-30.72$ kg/person between 2017 and 2023). Although the confidence intervals for $\widehat{AST}^{2IPW}(t)$ include zero, its negative values indicate that geographical clustering of PAYT adoption may reinforce compliance, for example through shared collection infrastructure or social norms. The bottom-left panel of \hyperref[fig:event_study]{Figure~\ref{fig:event_study}} shows a positive and statistically significant spillover effect on never-treated municipalities, $\widehat{ASN}^{2IPW}(t)$. While close to zero in 2017 ($+1.00$ kg/person) and moderate in 2018 ($+10.97$ kg/person), it becomes statistically significant at the $95\%$ level from 2019 to 2022, rising from $+24.92$ kg/person in 2019 up to $+38.49$ kg/person in 2022 before settling at $+27.14$ kg/person in 2023. This provides clear empirical evidence of spatial waste displacement (``waste tourism''): when neighbouring municipalities introduce quantity-based pricing and restrict access to unsorted waste collection, households and commuters along municipal borders partially divert waste toward contiguous non-PAYT municipalities where disposal remains subject to flat-rate taxation. At the municipality level, the $+25$ to $+38$ kg/person annual increase in residual waste experienced by an exposed non-PAYT municipality between 2019 and 2022 corresponds to roughly one-fourth to one-half of the direct per-capita waste reduction achieved by an adopting municipality over the same period.

\begin{figure}[H]
    \centering
    \caption{Sensitivity of dynamic treatment and spillover effects across spatial exposure thresholds $\bar{s} \in \{0.30, 0.40, 0.50\}$}
    \label{fig:event_study_sensitivity}
    \includegraphics[width=1\linewidth]{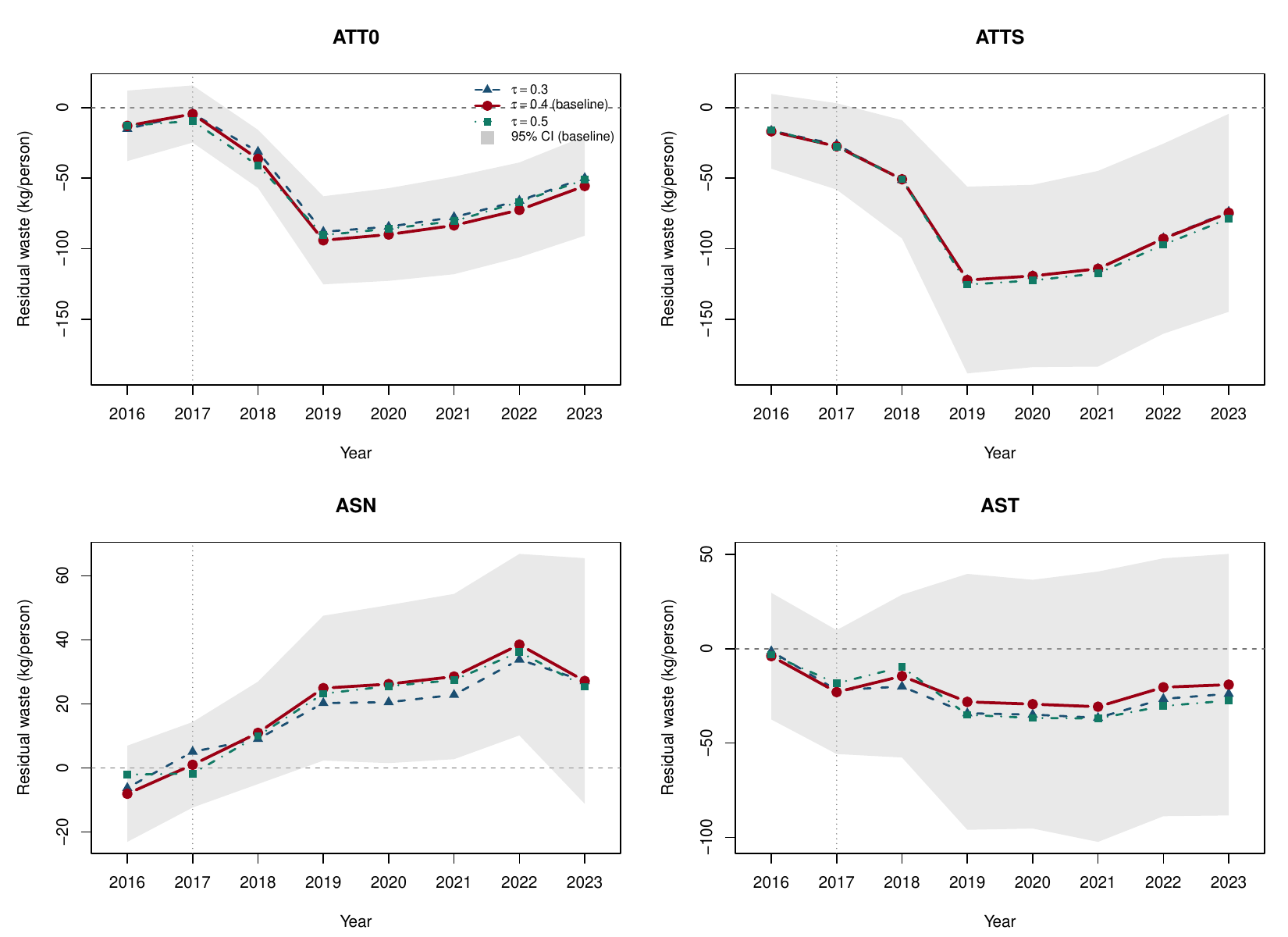}
    \vspace{1mm}
    \begin{minipage}{\linewidth}\footnotesize
    \textit{Notes:} Point estimates of $\widehat{ATT}^{2IPW}_0(t)$, $\widehat{ATT}^{2IPW}_S(t)$, $\widehat{ASN}^{2IPW}(t)$, and $\widehat{AST}^{2IPW}(t)$ (in kg per inhabitant) on the balanced panel ($N = 299$) across exposure thresholds $\bar{s} = 0.30$ (blue dashed line with triangles; $n_{C,0}=195, n_{C,S}=46, n_{G,0}=10, n_{G,S}=48$), $\bar{s} = 0.40$ (red solid line with circles, baseline; $n_{C,0}=206, n_{C,S}=35, n_{G,0}=11, n_{G,S}=47$), and $\bar{s} = 0.50$ (teal dot-dashed line with squares; $n_{C,0}=217, n_{C,S}=24, n_{G,0}=13, n_{G,S}=45$). The shaded grey area represents the $95\%$ network-HAC Gaussian bootstrap confidence band for the baseline specification ($\bar{s} = 0.40$).
    \end{minipage}
\end{figure}

Finally, \hyperref[fig:event_study_sensitivity]{Figure~\ref{fig:event_study_sensitivity}} examines the robustness of our findings to varying the spatial exposure threshold across $\bar{s} \in \{0.30, 0.40, 0.50\}$, ranging from at least $30\%$ of contiguous neighbours adopting unit-based pricing up to a strict majority ($\ge 50\%$) of adopting neighbours. Across all four panels, the dynamic trajectories for $\bar{s} = 0.30$, $\bar{s} = 0.40$, and $\bar{s} = 0.50$ lie within the $95\%$ confidence band of the baseline $\bar{s} = 0.40$ estimates. In particular, $\widehat{ATT}^{2IPW}_S(t)$ is similar across the three exposure cut-offs (ranging between $-122.22$ and $-125.49$ kg/person in 2019 across the three cut-offs), while the spillover on untreated municipalities $\widehat{ASN}^{2IPW}(t)$ peaks in 2022 at a value ranging between $+33.83$ and $+38.49$ kg/person, confirming that our conclusions are not driven by the specific choice of exposure cut-off.

\section{Conclusions}\label{Conclusions}
This paper has developed a Difference-in-Differences framework for settings with staggered treatment adoption, neighbourhood interference, and residual network dependence in potential outcomes. We define and identify four policy-relevant population parameters that disentangle the average direct effect of treatment in the absence of interference, the average joint effect of own treatment and spillover exposure, the incremental spillover effect on treated units, and the spillover effect on never-treated units. To estimate these parameters, we have proposed a double inverse-probability-weighting approach that adjusts separately for selection into treatment timing and selection into spillover exposure, allowing the two propensity-score models to depend on distinct sets of covariates. Adopting a conditional finite-population perspective, we allow the stochastic components of potential outcomes to remain weakly dependent across interconnected units even after conditioning on treatment assignments, spillover exposure, and observed covariates. Under approximate neighbourhood interference and network $\psi$-dependence, we have established asymptotic linearity and joint asymptotic normality of our group-time estimators, and developed network-HAC covariance estimators alongside a computationally convenient HAC Gaussian $\sup$-$t$ bootstrap for pointwise and simultaneous inference.

Our Monte Carlo experiments confirm that the proposed double-IPW estimators exhibit negligible finite-sample bias and that our network-HAC analytical and bootstrap procedures deliver accurate empirical size and power in the presence of substantial cross-sectional dependence in both covariates and outcomes.

Finally, our empirical analysis of the Pay-As-You-Throw  municipal waste pricing policy in Emilia-Romagna illustrates the practical importance of disentangling direct and spillover effects. While adopting unit-based charging leads to a large and persistent direct reduction in residual municipal waste (between $71$ and $94$ kg per capita from 2019 onwards, reaching $91$ to $122$ kg per capita in exposed treated clusters), untreated municipalities bordering adopting clusters experience a statistically significant increase in residual waste of $18$ to $36$ kg per capita ($ASN > 0$). At the municipal level, this cross-border waste displacement (``waste tourism'') corresponds to roughly one-fifth to one-half of the direct per-capita reduction achieved by an adopting municipality, underscoring both the bias of conventional DiD estimators that use neighbouring towns as controls and the policy value of coordinated territorial rollouts across contiguous jurisdictions.

Several extensions are left for future research. These include developing doubly robust and flexible machine-learning first-step estimators for the treatment and spillover propensity scores under network dependence, extending the framework to multi-valued or continuous spillover exposure regimes, and accommodating settings with endogenous network formation. These topics will be the object of future study.

\bibliographystyle{apalike}
\small
\bibliography{References}

\appendix
\titleformat{\section}
  {\normalfont\Large\bfseries}
  {Appendix \thesection\ --}
  {0.5em}
  {}
\newpage
\section{Proofs of main results}\label{Appendix_A}
\setcounter{theorem}{0}
\setcounter{assumption}{0}
\setcounter{equation}{0}
\renewcommand{\theequation}{A.\arabic{equation}}
\renewcommand{\thetheorem}{A.\arabic{theorem}}
\renewcommand{\theassumption}{A.\arabic{assumption}}
\renewcommand{\thesubsection}{A.\arabic{subsection}}

In this appendix, we present the proofs of the main results, together with auxiliary lemmas and the explicit expressions for the influence functions of our estimators.

\subsection{Conditional finite-population and superpopulation causal parameters}\label{app:FP_to_SP}

We show how the conditional finite-population parameter $ATT_0(g,t)$ in \eqref{ATT0} is obtained from, and collapses to, the classical average treatment effect on the treated under i.i.d.\ sampling \citep{Abadie2005,Callaway2021}. The derivations for $ATT_S(g,t)$, $AST(g,t)$, and $ASN(t)$ in \eqref{ATTS}--\eqref{ASN} follow from identical arguments.

In the classical i.i.d.\ sampling framework where the pre-treatment covariates $\X$ are random variables with marginal distribution $F_{\mathbf{x}}$ and $\P(\Gig=1)>0$, the average treatment effect on the treated in the absence of spillovers for cohort $g$ at time $t$ is defined unconditionally on covariates as
\begin{equation*}
    \E\!\left[\yit(g,0)-\yit(0,0)\mid \Gig=1\right].
\end{equation*}
Applying the law of iterated expectations by conditioning on $\X$ inside the event $\{\Gig=1\}$ gives
\begin{equation*}
    \E\!\left[\yit(g,0)-\yit(0,0)\mid \Gig=1\right]
    = \int \E\!\left[\yit(g,0)-\yit(0,0)\mid \Gig=1,\X\right] dF_{\mathbf{x}\mid \Gig=1}(\X).
\end{equation*}
By Bayes' rule, the distribution of covariates among units in cohort $g$, $F_{\mathbf{x}\mid \Gig=1}$, is linked to the marginal covariate distribution of the population, $F_{\mathbf{x}}$, by
\begin{equation*}
    dF_{\mathbf{x}\mid \Gig=1}(\X)
    = \frac{\P(\Gig=1\mid \X)}{\P(\Gig=1)}\,dF_{\mathbf{x}}(\X)
    = \frac{\E[\Gig\mid \X]}{\int \E[\Gig\mid \X]\,dF_{\mathbf{x}}(\X)}\,dF_{\mathbf{x}}(\X).
\end{equation*}
Substituting this expression into the integral above yields the identity
\begin{equation}\label{eq:app_Bayes_ATT0}
    \E\!\left[\yit(g,0)-\yit(0,0)\mid \Gig=1\right]
    = \frac{\int \E[\Gig\mid \X]\,\E\!\left[\yit(g,0)-\yit(0,0)\mid \Gig=1,\X\right] dF_{\mathbf{x}}(\X)}{\int \E[\Gig\mid \X]\,dF_{\mathbf{x}}(\X)}.
\end{equation}
In our conditional finite-population framework \citep{Abadie2014,Jin2024}, the pre-treatment covariates $(\mathbf{x}_1,\dots,\mathbf{x}_n)'$ of the $n$ units in the population are treated as fixed, so the marginal distribution of covariates across the finite population assigns weight $1/n$ to each unit $i\in\{1,\dots,n\}$. Replacing the population integral $\int (\cdot)\,dF_{\mathbf{x}}(\X)$ in \eqref{eq:app_Bayes_ATT0} with the finite-population average $\En$ directly yields $ATT_0(g,t)$ in \eqref{ATT0}:
\begin{equation*}
    ATT_0(g,t)=\frac{\En \E[\Gig\mid\X]\E\left[\yit(g,0)-\yit(0,0)\mid \Gig=1,\X\right]}{\En \E[\Gig\mid\X]}.
\end{equation*}
Conversely, if $\{(\yit(g,0),\yit(0,0),\Gig,\Si,\X)\}_{i=1}^n$ are i.i.d.\ draws from a superpopulation distribution, taking unconditional expectations over $\X$ in the numerator and denominator of $ATT_0(g,t)$ recovers \eqref{eq:app_Bayes_ATT0} for every $n\geq 1$, and $ATT_0(g,t)\xrightarrow{\mathrm{a.s.}} \E[\yit(g,0)-\yit(0,0)\mid \Gig=1]$ as $n\to\infty$ by the strong law of large numbers. By contrast, an unweighted finite-population average $\En \E[\yit(g,0)-\yit(0,0)\mid \Gig=1,\Si=0,\X]$ as in \citet{xu2025} omits the Bayes weight $\E[\Gig\mid\X]/\En\E[\Gig\mid\X]$ and therefore averages the conditional effect over the covariate distribution of the entire population $F_{\mathbf{x}}$ rather than that of the treated cohort $F_{\mathbf{x}\mid \Gig=1}$.

\subsection{Identification results}

For each $g\in\G$ and $t\in\{\underline{g},\dots,T\}$, denote the covariate-specific conditional effects appearing in \eqref{ATT0}--\eqref{ASN} by $ATT_{0,x}(g,t)=\E[\yit(g,0)-\yit(0,0)\mid \Gig=1,\X]$, $ATT_{S,x}(g,t)=\E[\yit(g,1)-\yit(0,0)\mid \Gig=1,\X]$, $AST_x(g,t)=\E[\yit(g,1)-\yit(g,0)\mid \Gig=1,\X]$, and $ASN_x(t)=\E[\yit(0,1)-\yit(0,0)\mid \C=1,\X]$.

\begin{lemma}\label{lemma_a1}
Let \hyperref[as_irreversibility]{Assumption~\ref*{as_irreversibility}} hold. Then, for each $g\in\G$ and $t\in\{\underline{g},\dots,T\}$, the following conditional identification results hold almost surely:
\begin{enumerate}
    \item[(i)] Under Assumptions~\ref{as_NA:a}, \ref{as_PT}, \ref{as_PT2:a}, \ref{as_PT2:b}, and~\ref{as_Overlap}, for all $t\geq g$:
    \begin{equation*}
        ATT_{0,x}(g,t)=\E\left[\DeltaY\mid\Gig=1,\Si=0,\X\right]-\E\left[\DeltaY\mid\C=1,\Si=0,\X\right].
    \end{equation*}

    \item[(ii)] Under Assumptions~\ref{as_NA:b}, \ref{as_PT}, \ref{as_PT2:a}, \ref{as_PT2:c}, and~\ref{as_Overlap}, for all $t\geq g$:
    \begin{equation*}
        ATT_{S,x}(g,t)=\E\left[\DeltaY\mid\Gig=1,\Si=1,\X\right]-\E\left[\DeltaY\mid\C=1,\Si=0,\X\right].
    \end{equation*}

    \item[(iii)] Under Assumptions~\ref{as_NA:a}, \ref{as_NA:b}, \ref{as_PT2:b}, \ref{as_PT2:c}, and~\ref{as_Overlap}\ref{as_Overlap:i}--\ref{as_Overlap:ii}, for all $t\geq g$:
    \begin{equation*}
        AST_x(g,t)=\E\left[\DeltaY\mid\Gig=1,\Si=1,\X\right]-\E\left[\DeltaY\mid\Gig=1,\Si=0,\X\right].
    \end{equation*}

    \item[(iv)] Under Assumptions~\ref{as_NA:c}, \ref{as_PT2:a}, \ref{as_PT2:d}, and~\ref{as_Overlap}\ref{as_Overlap:i}, \ref{as_Overlap:iii}, for all $t\geq \underline{g}$:
    \begin{equation*}
        ASN_x(t)=\E\left[\DeltaY\mid\C=1,\Si=1,\X\right]-\E\left[\DeltaY\mid\C=1,\Si=0,\X\right].
    \end{equation*}
\end{enumerate}
\end{lemma}

\begin{proof}[\bf Proof of Lemma~\ref{lemma_a1}]
We provide the proof for $ATT_{0,x}(g,t)$; parts (ii)--(iv) follow by analogous arguments under their respective conditions. All equalities below hold almost surely. Adding and subtracting $\ygmindelta(0,0)$ and writing the untreated long difference as a telescoping sum over $s=0,\dots,t-\underline{g}$, we have
\footnotesize
\begin{allowdisplaybreaks}
\begin{align}
ATT_{0,x}(g,t)={}&\E\left[\yit(g,0)-\yit(0,0)\mid \Gig=1,\X\right]\nonumber\\
={}&\E\left[\yit(g,0)-\ygmindelta(0,0)\mid \Gig=1,\X\right]-\E\left[\yit(0,0)-\ygmindelta(0,0)\mid \Gig=1,\X\right]\nonumber\\
={}&\E\left[\yit(g,0)-\ygmindelta(0,0)\mid \Gig=1,\X\right]-\sum_{s=0}^{t-\underline{g}}\E\left[Y_{i,t-s}(0,0)-Y_{i,t-s-1}(0,0)\mid \Gig=1,\X\right]\nonumber\\
={}&\E\left[\yit(g,0)-\ygmindelta(0,0)\mid \Gig=1,\X\right]-\sum_{s=0}^{t-\underline{g}}\E\left[Y_{i,t-s}(0,0)-Y_{i,t-s-1}(0,0)\mid \C=1,\X\right]\nonumber\\
={}&\E\left[\yit(g,0)-\ygmindelta(0,0)\mid \Gig=1,\X\right]-\E\left[\yit(0,0)-\ygmindelta(0,0)\mid \C=1,\X\right]\nonumber\\
={}&\E\left[\yit(g,0)-\ygmindelta(0,0)\mid \Gig=1,\Si=0,\X\right]-\E\left[\yit(0,0)-\ygmindelta(0,0)\mid \C=1,\Si=0,\X\right]\nonumber\\
={}&\E\left[\DeltaY\mid \Gig=1,\Si=0,\X\right]-\E\left[\DeltaY\mid \C=1,\Si=0,\X\right],\nonumber
\end{align}
\end{allowdisplaybreaks}
\normalsize
where the fourth equality uses Assumption~\ref{as_PT}, the fifth collapses the telescoping sum, the sixth follows from Assumptions~\ref{as_PT2:b} and~\ref{as_PT2:a} (together with the law of iterated expectations over $\Si$), and the final equality uses Assumptions~\ref{as_irreversibility} and~\ref{as_NA:a} together with \eqref{observed_y} to replace potential outcomes with observed outcomes for units with $(\Gig=1,\Si=0)$ and $(\C=1,\Si=0)$.
\end{proof}

\begin{proof}[\bf Proof of Theorem~\ref*{Th1}]
We prove the result for $ATT_0(g,t)$; the results for $ATT_S(g,t)$, $AST(g,t)$, and $ASN(t)$ follow analogously from \hyperref[lemma_a1]{Lemma~\ref*{lemma_a1}}(ii)--(iv). By the definition of $ATT_0(g,t)$ in \eqref{ATT0} and \hyperref[lemma_a1]{Lemma~\ref*{lemma_a1}}(i),
\begin{equation*}
ATT_0(g,t)=\frac{\En \E[\Gig\mid\X]A_x(g,t)}{\En \E[\Gig\mid\X]}-\frac{\En \E[\Gig\mid\X]B_x(g,t)}{\En \E[\Gig\mid\X]},
\end{equation*}
where $A_x(g,t)=\E[\DeltaY\mid\Gig=1,\Si=0,\X]$ and $B_x(g,t)=\E[\DeltaY\mid\C=1,\Si=0,\X]$.

For the first term, using the identity $\E[Z\mid F=0,T=1,\X]=\E[(1-F)Z\mid T=1,\X]/\E[1-F\mid T=1,\X]$ with $F=\Si$, $T=\Gig$, and $Z=\DeltaY$, we have
\begin{equation*}
\E[\Gig\mid\X]A_x(g,t)=\E[\Gig\mid\X]\frac{\E[(1-\Si)\DeltaY\mid\Gig=1,\X]}{1-p_g^S(\X)}=\E\left[\frac{\Gig(1-\Si)}{1-p_g^S(\X)}\DeltaY\Bigm|\X\right].
\end{equation*}
Setting $\DeltaY\equiv 1$ in the same identity yields $\E\left[\frac{\Gig(1-\Si)}{1-p_g^S(\X)}\Bigm|\X\right]=\E[\Gig\mid\X]$, and hence
\begin{equation}\label{WeightA}
\frac{\En \E[\Gig\mid\X]A_x(g,t)}{\En \E[\Gig\mid\X]}=\frac{\En \E\left[\frac{\Gig(1-\Si)}{1-p_g^S(\X)}\DeltaY\Bigm|\X\right]}{\En \E\left[\frac{\Gig(1-\Si)}{1-p_g^S(\X)}\Bigm|\X\right]}.
\end{equation}

For the second term, applying the same conditional expectation identity with $T=\C$ gives
\begin{equation*}
\E[\Gig\mid\X]B_x(g,t)=\frac{\E[\Gig\mid\X]}{\E[\C\mid\X]}\frac{\E[\C(1-\Si)\DeltaY\mid\X]}{1-p_C^S(\X)}.
\end{equation*}
Since $\Pg=\E[\Gig\mid\X]/\E[\Gig+\C\mid\X]$ and $1-\Pg=\E[\C\mid\X]/\E[\Gig+\C\mid\X]$, we have $\frac{\Pg}{1-\Pg}=\frac{\E[\Gig\mid\X]}{\E[\C\mid\X]}$. Consequently,
\begin{equation*}
\E[\Gig\mid\X]B_x(g,t)=\E\left[\frac{\Pg\C}{1-\Pg}\frac{1-\Si}{1-p_C^S(\X)}\DeltaY\Bigm|\X\right],
\end{equation*}
and setting $\DeltaY\equiv 1$ gives $\E\left[\frac{\Pg\C}{1-\Pg}\frac{1-\Si}{1-p_C^S(\X)}\Bigm|\X\right]=\frac{\Pg}{1-\Pg}\E[\C\mid\X]=\E[\Gig\mid\X]$. Therefore,
\begin{equation}\label{WeightB}
\frac{\En \E[\Gig\mid\X]B_x(g,t)}{\En \E[\Gig\mid\X]}=\frac{\En \E\left[\frac{\Pg\C}{1-\Pg}\frac{1-\Si}{1-p_C^S(\X)}\DeltaY\Bigm|\X\right]}{\En \E\left[\frac{\Pg\C}{1-\Pg}\frac{1-\Si}{1-p_C^S(\X)}\Bigm|\X\right]}.
\end{equation}
Subtracting \eqref{WeightB} from \eqref{WeightA} yields $ATT_0(g,t)=ATT_0^{2IPW}(g,t)$.
\end{proof}

\bigskip

\subsection{Weak dependence of oracle scores}

For $\boldsymbol{\kappa}_{gc}=(\boldsymbol{\pi}_g',\boldsymbol{\pi}_C',\boldsymbol{\gamma}_g')'$, define the individual oracle score contributions:
\begin{allowdisplaybreaks}\begin{align}
&b_{igt}^{ATT_0}(W_i;\boldsymbol{\kappa}_{gc})=\left(w_{ig}^{G,1-S}(W_i;\boldsymbol{\pi}_g)-w_{ig}^{C,1-S}(W_i;\boldsymbol{\gamma}_g,\boldsymbol{\pi}_C)\right)\DeltaY,\label{b_ATT0}\\
&b_{igt}^{ATT_S}(W_i;\boldsymbol{\kappa}_{gc})=\left(w_{ig}^{G,S}(W_i;\boldsymbol{\pi}_g)-w_{ig}^{C,1-S}(W_i;\boldsymbol{\gamma}_g,\boldsymbol{\pi}_C)\right)\DeltaY,\label{b_ATTS}\\
&b_{igt}^{AST}(W_i;\boldsymbol{\pi}_g)=\left(w_{ig}^{G,S}(W_i;\boldsymbol{\pi}_g)-w_{ig}^{G,1-S}(W_i;\boldsymbol{\pi}_g)\right)\DeltaY,\label{b_AST}\\
&b_{it}^{ASN}(W_i;\boldsymbol{\pi}_C)=\left(w_{iC}^{S}(W_i;\boldsymbol{\pi}_C)-w_{iC}^{1-S}(W_i;\boldsymbol{\pi}_C)\right)\DeltaY,\label{b_ASN}
\end{align}\end{allowdisplaybreaks}
where the population-normalized weights are given by
\begin{allowdisplaybreaks}\begin{align}
&w_{ig}^{G,S}(W_i;\boldsymbol{\pi}_g)=\frac{\frac{\Gig\Si}{\PspillG}}{\E_n\left[\E\left[\left.\frac{\Gig\Si}{\PspillG}\right|\X\right]\right]},\qquad w_{ig}^{G,1-S}(W_i;\boldsymbol{\pi}_g)=\frac{\frac{\Gig(1-\Si)}{1-\PspillG}}{\E_n\left[\E\left[\left.\frac{\Gig(1-\Si)}{1-\PspillG}\right|\X\right]\right]},\\
&w_{ig}^{C,1-S}(W_i;\boldsymbol{\gamma}_g,\boldsymbol{\pi}_C)=\frac{\frac{\Pggamma C_i}{1-\Pggamma}\frac{1-\Si}{1-\PspillC}}{\E_n\left[\E\left[\left.\frac{\Pggamma C_i}{1-\Pggamma}\frac{1-\Si}{1-\PspillC}\right|\X\right]\right]},\\
&w_{iC}^{S}(W_i;\boldsymbol{\pi}_C)=\frac{\frac{\C\Si}{\PspillC}}{\E_n\left[\E\left[\left.\frac{\C\Si}{\PspillC}\right|\X\right]\right]},\qquad w_{iC}^{1-S}(W_i;\boldsymbol{\pi}_C)=\frac{\frac{\C(1-\Si)}{1-\PspillC}}{\E_n\left[\E\left[\left.\frac{\C(1-\Si)}{1-\PspillC}\right|\X\right]\right]}.
\end{align}\end{allowdisplaybreaks}

\begin{proof}[\bf Proof of Theorem~\ref*{thm_oracle_psi}]
Fix an admissible $(g,t)$ and $\tau\in\{ATT_0,ATT_S,AST,ASN\}$. Write the oracle score evaluated at $\boldsymbol{\kappa}_{gc0}$ as
\begin{equation*}
b_{igt}^{\tau}=b_{igt}^{\tau}(W_i;\boldsymbol{\kappa}_{gc0})=a_{ig}^{\tau}\DeltaY(\mathbf D,\boldsymbol{\zeta}_i),
\end{equation*}
where $a_{ig}^{\tau}$ denotes the corresponding difference of population-normalized weights at $\boldsymbol{\kappa}_{gc0}$ and $\DeltaY(\mathbf D,\boldsymbol{\zeta}_i)=Y_{it}(\mathbf D,\zeta_{it})-Y_{i,\underline{g}-1}(\mathbf D,\zeta_{i,\underline{g}-1})$. By Assumption~\ref{as_Overlap}, there exists a finite constant $C_{w,\tau}<\infty$ such that
\begin{equation}\label{eq:T2_weight_bound}
|a_{ig}^{\tau}|\leq C_{w,\tau}\qquad \text{for all } n \text{ and } i.
\end{equation}

Let $(H',H'')\in\mathcal P_n(h',h'';s)$, so that $|H'|=h'$, $|H''|=h''$, and $\ell(H',H'')\geq s$. Set $r_s=\left\lfloor\frac{\lceil s\rceil-1}{3}\right\rfloor$. When $s\leq 3\max\{K,1\}$, the trivial covariance bound $|\Cov(f'(b_{H'}^\tau),f''(b_{H''}^\tau))|\leq 2\|f'\|_\infty\|f''\|_\infty\leq \psi_{h',h''}(f',f'')$ holds automatically with $\widetilde{\theta}_{t,n,s}^{\Delta}=1$. Suppose henceforth that $s>3\max\{K,1\}$, so that $K\leq r_s<s/3$.

Let $\mathbf D'$ and $\mathbf D''$ be two mutually independent copies of $\mathbf D$, both independent of $(\mathbf D,\{\boldsymbol{\zeta}_i\}_{i=1}^n)$ conditional on the fixed covariates and network structure. For each $i\in H'$ and $j\in H''$, define the localized assignment paths
\begin{equation*}
\mathbf D^{(i,r_s)\prime}=\left(\mathbf D_{\mathcal N(i,r_s)},\mathbf D'_{-\mathcal N(i,r_s)}\right),\qquad
\mathbf D^{(j,r_s)\prime\prime}=\left(\mathbf D_{\mathcal N(j,r_s)},\mathbf D''_{-\mathcal N(j,r_s)}\right).
\end{equation*}
Since $r_s\geq K$, Assumption~\ref{as_exp_map} ensures that replacing treatment assignments outside $\mathcal N(i,r_s)$ leaves $S_i$ (and unit $i$'s own treatment history) invariant, so $a_{ig}^{\tau}$ and $a_{jg}^{\tau}$ are unchanged by the localization. Define the localized long differences and scores as
\begin{align*}
\DeltaY^{(r_s)\prime}&=Y_{it}(\mathbf D^{(i,r_s)\prime},\zeta_{it})-Y_{i,\underline{g}-1}(\mathbf D^{(i,r_s)\prime},\zeta_{i,\underline{g}-1}),\qquad b_{igt}^{\tau,(r_s)\prime}=a_{ig}^{\tau}\DeltaY^{(r_s)\prime},\\
\Delta Y_{jt\underline{g}}^{(r_s)\prime\prime}&=Y_{jt}(\mathbf D^{(j,r_s)\prime\prime},\zeta_{jt})-Y_{j,\underline{g}-1}(\mathbf D^{(j,r_s)\prime\prime},\zeta_{j,\underline{g}-1}),\qquad b_{jgt}^{\tau,(r_s)\prime\prime}=a_{jg}^{\tau}\Delta Y_{jt\underline{g}}^{(r_s)\prime\prime}.
\end{align*}
By Assumption~\ref{as_ANI}, \eqref{theta_delta}, and \eqref{eq:T2_weight_bound},
\begin{equation}\label{eq:T2_local_approx}
\max_{i\in H'}\E\left|b_{igt}^{\tau}-b_{igt}^{\tau,(r_s)\prime}\right|\leq C_{w,\tau}\theta_{t,n,r_s}^{\Delta},\qquad
\max_{j\in H''}\E\left|b_{jgt}^{\tau}-b_{jgt}^{\tau,(r_s)\prime\prime}\right|\leq C_{w,\tau}\theta_{t,n,r_s}^{\Delta}.
\end{equation}

Let $b_{H'}^\tau=(b_{igt}^{\tau}:i\in H')$, $b_{H''}^\tau=(b_{jgt}^{\tau}:j\in H'')$, and define $b_{H'}^{\tau,(r_s)\prime}$ and $b_{H''}^{\tau,(r_s)\prime\prime}$ analogously. For $f'\in\mathcal L_{h'}$ and $f''\in\mathcal L_{h''}$, set $\xi=f'(b_{H'}^\tau)$, $\xi^{(r_s)}=f'(b_{H'}^{\tau,(r_s)\prime})$, $\nu=f''(b_{H''}^\tau)$, and $\nu^{(r_s)}=f''(b_{H''}^{\tau,(r_s)\prime\prime})$. By the bilinear decomposition of covariance and the triangle inequality,
\begin{equation}\label{eq:T2_cov_decomposition}
|\Cov(\xi,\nu)|\leq |\Cov(\xi-\xi^{(r_s)},\nu)|+|\Cov(\xi^{(r_s)},\nu-\nu^{(r_s)})|+|\Cov(\xi^{(r_s)},\nu^{(r_s)})|.
\end{equation}
Since $|\nu-\E[\nu]|\leq 2\|f''\|_\infty$, the Lipschitz continuity of $f'$ and \eqref{eq:T2_local_approx} yield
\begin{equation}\label{eq:T2_cov_1}
\begin{aligned}
|\Cov(\xi-\xi^{(r_s)},\nu)|&\leq 2\|f''\|_\infty\E|\xi-\xi^{(r_s)}|\leq 2\|f''\|_\infty\Lip(f')\E\left\|b_{H'}^\tau-b_{H'}^{\tau,(r_s)\prime}\right\|\\
&\leq 2h'\|f''\|_\infty\Lip(f')C_{w,\tau}\theta_{t,n,r_s}^{\Delta},
\end{aligned}
\end{equation}
and, by symmetry,
\begin{equation}\label{eq:T2_cov_2}
|\Cov(\xi^{(r_s)},\nu-\nu^{(r_s)})|\leq 2h''\|f'\|_\infty\Lip(f'')C_{w,\tau}\theta_{t,n,r_s}^{\Delta}.
\end{equation}

To bound $|\Cov(\xi^{(r_s)},\nu^{(r_s)})|$, observe that for any $i\in H'$ and $j\in H''$, the triangle inequality implies that any $k\in\mathcal N(i,r_s)$ and $m\in\mathcal N(j,r_s)$ satisfy $\ell(k,m)\geq \ell(i,j)-2r_s\geq s-2r_s>s/3>0$, so the neighbourhoods $\bigcup_{i\in H'}\mathcal N(i,r_s)$ and $\bigcup_{j\in H''}\mathcal N(j,r_s)$ are disjoint. Because $\{G_i\}_{i=1}^n$ are independent across units and $\mathbf D',\mathbf D''$ are independent copies, the localized assignment collections $\mathbf D^{(H',r_s)\prime}=(\mathbf D^{(i,r_s)\prime}:i\in H')$ and $\mathbf D^{(H'',r_s)\prime\prime}=(\mathbf D^{(j,r_s)\prime\prime}:j\in H'')$ are mutually independent. By the law of total covariance, conditioning on $(\mathbf D^{(H',r_s)\prime},\mathbf D^{(H'',r_s)\prime\prime})$ eliminates the covariance between conditional expectations, leaving only the expected conditional covariance driven by $\{\boldsymbol{\zeta}_i\}_{i\in H'}$ and $\{\boldsymbol{\zeta}_j\}_{j\in H''}$. Conditional on the localized assignments, \eqref{Lipschitz_long_diff} and \eqref{eq:T2_weight_bound} imply that $b_{igt}^{\tau,(r_s)\prime}(\boldsymbol{\zeta}_i)$ is Lipschitz in $\boldsymbol{\zeta}_i$ with constant $C_{w,\tau}L_\Delta$, so $\xi^{(r_s)}$ and $\nu^{(r_s)}$ are bounded Lipschitz functions of $\boldsymbol{\zeta}_{H'}$ and $\boldsymbol{\zeta}_{H''}$ with sup-norms bounded by $\|f'\|_\infty,\|f''\|_\infty$ and Lipschitz constants bounded by $C_{w,\tau}L_\Delta\Lip(f')$ and $C_{w,\tau}L_\Delta\Lip(f'')$. Since $\ell(H',H'')\geq s$, Assumption~\ref{as_shocks} implies
\begin{equation}\label{eq:T2_cov_3}
|\Cov(\xi^{(r_s)},\nu^{(r_s)})|\leq C_{Y,\tau}\psi_{h',h''}(f',f'')\widetilde{\theta}^{\zeta}_{n,s},\qquad C_{Y,\tau}=\max\{1,C_{w,\tau}L_\Delta\}.
\end{equation}
Combining \eqref{eq:T2_cov_1}--\eqref{eq:T2_cov_3} into \eqref{eq:T2_cov_decomposition} and using the definition of $\psi_{h',h''}(f',f'')$ in \eqref{psi_functional_def} gives
\begin{equation*}
|\Cov(\xi,\nu)|\leq \psi_{h',h''}(f',f'')\left(C_{w,\tau}\theta_{t,n,r_s}^{\Delta}+C_{Y,\tau}\widetilde{\theta}^{\zeta}_{n,s}\right)=\psi_{h',h''}(f',f'')\widetilde{\theta}_{t,n,s}^{\Delta},
\end{equation*}
with $\widetilde{\theta}_{t,n,s}^{\Delta}$ defined in \eqref{theta_delta_def}, establishing $\psi$-dependence of $\{b_{igt}^{\tau}(W_i;\boldsymbol{\kappa}_{gc0})\}_{i=1}^n$.

Finally, to establish the covariance bound \eqref{cov_bound_identity} for the unbounded identity map, let $X_i=b_{igt}^{\tau}(W_i;\boldsymbol{\kappa}_{gc0})$, $X_j=b_{jgt}^{\tau}(W_j;\boldsymbol{\kappa}_{gc0})$ with $\ell(i,j)\geq s$, and $\vartheta_{n,s}=\min\{\widetilde{\theta}_{t,n,s}^{\Delta},1\}$. For $M\geq 1$, decompose $X_i=T_M(X_i)+R_M(X_i)$, where $T_M(x)=\max\{-M,\min\{x,M\}\}$ satisfies $\|T_M\|_\infty\leq M$ and $\Lip(T_M)=1$. By the $\psi$-dependence bound just proved, $|\Cov(T_M(X_i),T_M(X_j))|\leq C_1 M^2\vartheta_{n,s}$. Moreover, under Assumption~\ref{as_oracle_moment}, $\sup_n\max_i\E|X_i|^p<\infty$ for $p>4$, which implies $\E|R_M(X_i)|^2\leq M^{-(p-2)}\E|X_i|^p$. Applying the Cauchy--Schwarz inequality to the three cross-terms in $\Cov(X_i,X_j)-\Cov(T_M(X_i),T_M(X_j))$ yields $|\Cov(X_i,X_j)-\Cov(T_M(X_i),T_M(X_j))|\leq C_2 M^{-(p-2)}$. Choosing $M=\vartheta_{n,s}^{-1/p}$ (or letting $M\to\infty$ if $\vartheta_{n,s}=0$) balances the two terms and gives $|\Cov(X_i,X_j)|\leq C\vartheta_{n,s}^{1-2/p}$, proving \eqref{cov_bound_identity}.
\end{proof}

\subsection{Asymptotic results}

We state the second-step convergence conditions used to linearize the sample-normalized Hájek estimators around the true first-step parameters $\boldsymbol{\kappa}_{gc0}$. Under the primitive moment, smoothness, and network dependence-decay conditions in Assumptions~\ref{as_Overlap} and \ref{as_oracle_moment}--\ref{as_clt_rates}, these conditions follow from a standard uniform law of large numbers for $\psi$-dependent arrays \citep{Kojevnikov2021}.

\begin{assumption}[\textit{Second-Step Regularity Conditions}]\label{as_second_step}
For each parameter $\tau\in\{ATT_0,ATT_S,AST,ASN\}$ and each admissible $(g,t)$:
\begin{enumerate}
\item[(a)] There exists $\varepsilon>0$ such that $b_{igt}^\tau(W_i;\boldsymbol{\kappa}_{gc})$ is continuously differentiable on $\|\boldsymbol{\kappa}_{gc}-\boldsymbol{\kappa}_{gc0}\|\leq\varepsilon$ and
\begin{equation*}
\sup_{\|\boldsymbol{\kappa}_{gc}-\boldsymbol{\kappa}_{gc0}\|\leq\varepsilon}\left\|\frac{1}{n}\sum_{i=1}^n\frac{\partial b_{igt}^\tau(W_i;\boldsymbol{\kappa}_{gc})}{\partial \boldsymbol{\kappa}_{gc}}-\frac{1}{n}\sum_{i=1}^n\E\left[\left.\frac{\partial b_{igt}^\tau(W_i;\boldsymbol{\kappa}_{gc})}{\partial \boldsymbol{\kappa}_{gc}}\right|\X\right]\right\|=o_p(1).
\end{equation*}
\item[(b)] The population expected derivatives are equicontinuous at $\boldsymbol{\kappa}_{gc0}$:
\begin{equation*}
\lim_{\varepsilon\downarrow0}\sup_n\sup_{\|\boldsymbol{\kappa}_{gc}-\boldsymbol{\kappa}_{gc0}\|\le \varepsilon}\left\|\frac{1}{n}\sum_{i=1}^n\E\left[\left.\frac{\partial b_{igt}^\tau(W_i;\boldsymbol{\kappa}_{gc})}{\partial \boldsymbol{\kappa}_{gc}}-\frac{\partial b_{igt}^\tau(W_i;\boldsymbol{\kappa}_{gc0})}{\partial \boldsymbol{\kappa}_{gc}}\right|\X\right]\right\|=0.
\end{equation*}
\item[(c)] For each normalized weighting component entering the estimators, the sample denominator converges at rate $O_p(n^{-1/2})$ to its finite-population expectation at $\boldsymbol{\kappa}_{gc0}$, so that the quadratic remainder from sample normalization is $o_p(n^{-1/2})$. Specifically, for the treated-unexposed component,
\begin{equation*}
\frac{\E_n\left[\frac{\Gig(1-\Si)}{1-\PspillGhat}\right]}{\E_n\left[\E\left[\left.\frac{\Gig(1-\Si)}{1-\PspillGnot}\right|\X\right]\right]}=1+O_p(n^{-1/2}),
\end{equation*}
with the analogous condition holding for the other weighting components.
\end{enumerate}
\end{assumption}

\begin{lemma}[\textit{Asymptotic Linear Representation}]\label{lemma_a2}
Under Assumptions~\ref{as_irreversibility}--\ref{as_score_smoothness} and~\ref{as_second_step}, for each parameter $\tau\in\{ATT_0,ATT_S,AST,ASN\}$ identified by \hyperref[Th1]{Theorem~\ref*{Th1}} and each admissible $(g,t)$,
\begin{equation}
\sqrt n\left(\widehat{\tau}^{2IPW}(g,t)-\tau(g,t)\right)=\frac{1}{\sqrt n}\sum_{i=1}^n\psi_{igt}^{\tau}(W_i;\boldsymbol{\kappa}_{gc0})+o_p(1),
\end{equation}
where
\begin{equation*}
\psi_{igt}^{\tau}(W_i;\boldsymbol{\kappa}_{gc0})=\psi_{igt}^{\operatorname{oracle},\tau}(W_i;\boldsymbol{\kappa}_{gc0})+\psi_{igt}^{\operatorname{est},\tau}(W_i;\boldsymbol{\kappa}_{gc0}),
\end{equation*}
with explicit expressions given in Section~\ref{sec:app_IF}.
\end{lemma}

\begin{proof}[\bf Proof of Lemma~\ref{lemma_a2}]
We prove the result in detail for $\tau=ATT_0$; the representations for $ATT_S$, $AST$, and $ASN$ follow by identical arguments applied to their respective weighting components. For each admissible $(g,t)$, write
\begin{equation*}
\widehat{ATT}_0^{2IPW}(g,t)=\E_n\left[\left(\hat w_{ig}^{G,1-S}-\hat w_{ig}^{C,1-S}\right)\DeltaY\right]=:\widehat{ATT}_{0,1}(g,t)-\widehat{ATT}_{0,2}(g,t),
\end{equation*}
where $\hat w_{ig}^{G,1-S}$ and $\hat w_{ig}^{C,1-S}$ are defined in \eqref{estimatedweightsa}. By \hyperref[Th1]{Theorem~\ref*{Th1}}, $ATT_0(g,t)=ATT_{0,1}(g,t)-ATT_{0,2}(g,t)$, where
\begin{align*}
ATT_{0,1}(g,t) &= \frac{\E_n\left[\E\left[\left.\frac{\Gig(1-\Si)}{1-p_g^S(\X;\boldsymbol{\pi}_{g0})}\DeltaY\right|\X\right]\right]}{\E_n\left[\E\left[\left.\frac{\Gig(1-\Si)}{1-p_g^S(\X;\boldsymbol{\pi}_{g0})}\right|\X\right]\right]}, \\
ATT_{0,2}(g,t) &= \frac{\E_n\left[\E\left[\left.\frac{p_g(\X;\boldsymbol{\gamma}_{g0})\C}{1-p_g(\X;\boldsymbol{\gamma}_{g0})}\frac{1-\Si}{1-p_C^S(\X;\boldsymbol{\pi}_{C0})}\DeltaY\right|\X\right]\right]}{\E_n\left[\E\left[\left.\frac{p_g(\X;\boldsymbol{\gamma}_{g0})\C}{1-p_g(\X;\boldsymbol{\gamma}_{g0})}\frac{1-\Si}{1-p_C^S(\X;\boldsymbol{\pi}_{C0})}\right|\X\right]\right]}.
\end{align*}
Thus,
\begin{equation}\label{ALR_decomp_clean}
\sqrt{n}\left(\widehat{ATT}^{2IPW}_0(g,t)-ATT_0(g,t)\right)=\sqrt{n}\left(\widehat{ATT}_{0,1}(g,t)-ATT_{0,1}(g,t)\right)-\sqrt{n}\left(\widehat{ATT}_{0,2}(g,t)-ATT_{0,2}(g,t)\right).
\end{equation}

\noindent\textbf{Step 1: Linearization of $\widehat{ATT}_{0,1}(g,t)$.} 
Let $\hat N_1(\hat{\boldsymbol{\pi}}_g)=\E_n\left[\frac{\Gig(1-\Si)}{1-p_g^S(\X;\hat{\boldsymbol{\pi}}_g)}\DeltaY\right]$, $\hat D_1(\hat{\boldsymbol{\pi}}_g)=\E_n\left[\frac{\Gig(1-\Si)}{1-p_g^S(\X;\hat{\boldsymbol{\pi}}_g)}\right]$, and $D_{10}=\E_n\left[\E\left[\left.\frac{\Gig(1-\Si)}{1-p_g^S(\X;\boldsymbol{\pi}_{g0})}\right|\X\right]\right]$. Using the identity
\begin{equation*}
\begin{aligned}
\frac{\hat N_1(\hat{\boldsymbol{\pi}}_g)}{\hat D_1(\hat{\boldsymbol{\pi}}_g)} - ATT_{0,1}(g,t) ={}& \frac{\hat N_1(\hat{\boldsymbol{\pi}}_g) - ATT_{0,1}(g,t)\hat D_1(\hat{\boldsymbol{\pi}}_g)}{D_{10}} \\
&- \frac{\hat D_1(\hat{\boldsymbol{\pi}}_g) - D_{10}}{D_{10} \hat D_1(\hat{\boldsymbol{\pi}}_g)}\left(\hat N_1(\hat{\boldsymbol{\pi}}_g) - ATT_{0,1}(g,t)\hat D_1(\hat{\boldsymbol{\pi}}_g)\right),
\end{aligned}
\end{equation*}
Assumption~\ref{as_second_step}(c) implies that the second term is $O_p(n^{-1})=o_p(n^{-1/2})$, so that
\begin{equation}\label{Hajek_linearization_1_clean}
\sqrt{n}\left(\widehat{ATT}_{0,1}(g,t) - ATT_{0,1}(g,t)\right) = \sqrt{n}\,\E_n\left[m_{1i}(\hat{\boldsymbol{\pi}}_g)\right] + o_p(1),
\end{equation}
where $m_{1i}(\boldsymbol{\pi}_g)=\frac{1}{D_{10}}\frac{\Gig(1-\Si)}{1-p_g^S(\X;\boldsymbol{\pi}_g)}\left(\DeltaY - ATT_{0,1}(g,t)\right)$. Note that $m_{1i}(\boldsymbol{\pi}_{g0})=\psi_{igt}^{G,1-S}(W_i;\boldsymbol{\pi}_{g0})$ and $\frac{\partial m_{1i}(\boldsymbol{\pi}_g)}{\partial \boldsymbol{\pi}_g}=\alpha_{ig}^{G,1-S}(W_i;\boldsymbol{\pi}_g)\dot p_g^S(\X;\boldsymbol{\pi}_g)\left(\DeltaY - ATT_{0,1}(g,t)\right)$. A mean-value expansion around $\boldsymbol{\pi}_{g0}$ together with Assumptions~\ref{as_spill_ps}(iv) and~\ref{as_second_step}(a)--(b) yields
\begin{align}\label{ATT01_final_linear_clean}
\sqrt{n}\left(\widehat{ATT}_{0,1}(g,t)-ATT_{0,1}(g,t)\right)
&=\frac{1}{\sqrt{n}}\sum_{i=1}^n\Bigg\{\psi_{igt}^{G,1-S}(W_i;\boldsymbol{\pi}_{g0}) \nonumber\\
&\quad +\mathbf{l}_{ig}(W_i;\boldsymbol{\pi}_{g0})^\prime\E_n\left[\E\left[\left.\alpha_{ig}^{G,1-S}(W_i;\boldsymbol{\pi}_{g0})\dot p_g^S(\X;\boldsymbol{\pi}_{g0})\left(\DeltaY - ATT_{0,1}(g,t)\right)\right|\X\right]\right]\Bigg\} + o_p(1).
\end{align}

\noindent\textbf{Step 2: Linearization of $\widehat{ATT}_{0,2}(g,t)$.} 
Similarly, let $D_{20}=\E_n\left[\E\left[\left.\frac{p_g(\X;\boldsymbol{\gamma}_{g0})\C}{1-p_g(\X;\boldsymbol{\gamma}_{g0})}\frac{1-\Si}{1-p_C^S(\X;\boldsymbol{\pi}_{C0})}\right|\X\right]\right]$ and define
\begin{equation*}
m_{2i}(\boldsymbol{\gamma}_g,\boldsymbol{\pi}_C) = \frac{1}{D_{20}}\frac{p_g(\X;\boldsymbol{\gamma}_g)\C}{1-p_g(\X;\boldsymbol{\gamma}_g)}\frac{1-\Si}{1-p_C^S(\X;\boldsymbol{\pi}_C)}\left(\DeltaY - ATT_{0,2}(g,t)\right),
\end{equation*}
so that $m_{2i}(\boldsymbol{\gamma}_{g0},\boldsymbol{\pi}_{C0})=\psi_{igt}^{C,1-S}(W_i;\boldsymbol{\gamma}_{g0},\boldsymbol{\pi}_{C0})$ and
\begin{align*}
\frac{\partial m_{2i}(\boldsymbol{\gamma}_g,\boldsymbol{\pi}_C)}{\partial \boldsymbol{\pi}_C} &= \alpha_{ig}^{C,1-S}(W_i;\boldsymbol{\gamma}_g,\boldsymbol{\pi}_C)\,\dot p_C^S(\X;\boldsymbol{\pi}_C)\left(\DeltaY - ATT_{0,2}(g,t)\right), \\
\frac{\partial m_{2i}(\boldsymbol{\gamma}_g,\boldsymbol{\pi}_C)}{\partial \boldsymbol{\gamma}_g} &= \beta_{ig}^{C,1-S}(W_i;\boldsymbol{\gamma}_g,\boldsymbol{\pi}_C)\,\dot p_g(\X;\boldsymbol{\gamma}_g)\left(\DeltaY - ATT_{0,2}(g,t)\right).
\end{align*}
By Assumption~\ref{as_second_step}(c), $\sqrt{n}(\widehat{ATT}_{0,2}(g,t)-ATT_{0,2}(g,t))=\sqrt{n}\,\E_n[m_{2i}(\hat{\boldsymbol{\gamma}}_g,\hat{\boldsymbol{\pi}}_C)]+o_p(1)$. Expanding around $(\boldsymbol{\gamma}_{g0},\boldsymbol{\pi}_{C0})$ and substituting the first-step representations from Assumptions~\ref{as_treat_ps}(iv), \ref{as_spill_ps}(iv), and~\ref{as_second_step}(a)--(b) gives
\begin{align}\label{ATT02_final_linear_clean}
\sqrt{n}\left(\widehat{ATT}_{0,2}(g,t)-ATT_{0,2}(g,t)\right)
&=\frac{1}{\sqrt{n}}\sum_{i=1}^n\Bigg\{\psi_{igt}^{C,1-S}(W_i;\boldsymbol{\gamma}_{g0},\boldsymbol{\pi}_{C0}) \nonumber\\
&\quad + \mathbf{l}_{iC}(W_i;\boldsymbol{\pi}_{C0})^\prime\E_n\left[\E\left[\left.\alpha_{ig}^{C,1-S}(W_i;\boldsymbol{\gamma}_{g0},\boldsymbol{\pi}_{C0})\dot p_C^S(\X;\boldsymbol{\pi}_{C0})\left(\DeltaY - ATT_{0,2}(g,t)\right)\right|\X\right]\right] \nonumber\\
&\quad + \mathbf{l}_{ig}(W_i;\boldsymbol{\gamma}_{g0})^\prime\E_n\left[\E\left[\left.\beta_{ig}^{C,1-S}(W_i;\boldsymbol{\gamma}_{g0},\boldsymbol{\pi}_{C0})\dot p_g(\X;\boldsymbol{\gamma}_{g0})\left(\DeltaY - ATT_{0,2}(g,t)\right)\right|\X\right]\right]\Bigg\} + o_p(1).
\end{align}

\noindent\textbf{Step 3: Combining terms.} 
Subtracting \eqref{ATT02_final_linear_clean} from \eqref{ATT01_final_linear_clean} as in \eqref{ALR_decomp_clean} yields the stated representation with $\psi_{igt}^{ATT_0}(W_i;\boldsymbol{\kappa}_{gc0})=\psi_{igt}^{G,1-S}(W_i;\boldsymbol{\pi}_{g0})-\psi_{igt}^{C,1-S}(W_i;\boldsymbol{\gamma}_{g0},\boldsymbol{\pi}_{C0})+\psi_{igt}^{\operatorname{est},ATT_0}(W_i;\boldsymbol{\kappa}_{gc0})$ as defined in \eqref{psi_ATT0} and \eqref{IF_est_ATT0}.
\end{proof}

\begin{lemma}[\textit{Weak dependence of the influence function}]\label{lem:IF_psi}
Let $\tau\in\{ATT_0,ATT_S,AST,ASN\}$ and fix an admissible $(g,t)$. Under Assumptions~\ref{as_irreversibility}--\ref{as_score_smoothness}, the triangular array $\left\{\psi_{igt}^{\tau}(W_i;\boldsymbol{\kappa}_{gc0})\right\}_{i=1}^n$ is $\psi$-dependent with dependence coefficient proportional to $\widetilde{\theta}_{t,n,s}^{\Delta}$ given in \hyperref[thm_oracle_psi]{Theorem~\ref*{thm_oracle_psi}}.
\end{lemma}

\begin{proof}[\bf Proof of Lemma~\ref{lem:IF_psi}]
Fix an admissible $(g,t)$ and $\tau\in\{ATT_0,ATT_S,AST,ASN\}$. By \hyperref[lemma_a2]{Lemma~\ref*{lemma_a2}}, $\psi_{igt}^{\tau}=\psi_{igt}^{\operatorname{oracle},\tau}+\psi_{igt}^{\operatorname{est},\tau}$. By \hyperref[thm_oracle_psi]{Theorem~\ref*{thm_oracle_psi}}, the oracle component $\psi_{igt}^{\operatorname{oracle},\tau}(W_i;\boldsymbol{\kappa}_{gc0})=b_{igt}^\tau(W_i;\boldsymbol{\kappa}_{gc0})-\E_n[\E[b_{igt}^\tau(W_i;\boldsymbol{\kappa}_{gc0})\mid\X]]$ is $\psi$-dependent with dependence coefficient $\widetilde{\theta}_{t,n,s}^{\Delta}$, since subtracting a deterministic centering constant leaves covariances unchanged.

The first-step component $\psi_{igt}^{\operatorname{est},\tau}(W_i;\boldsymbol{\kappa}_{gc0})$ is a finite linear combination of the first-step influence functions $\mathbf{l}_{ig}(W_i;\boldsymbol{\gamma}_{g0})$, $\mathbf{l}_{ig}(W_i;\boldsymbol{\pi}_{g0})$, and $\mathbf{l}_{iC}(W_i;\boldsymbol{\pi}_{C0})$ multiplied by deterministic, uniformly bounded finite-population expectations. By Assumptions~\ref{as_treat_ps}(iv) and~\ref{as_spill_ps}(iv), these first-step influence functions are uniformly bounded and depend on the treatment-assignment array $\mathbf D$ only through unit $i$'s own treatment history or its $K$-neighbourhood $\mathcal N(i,K)$. Hence, under the localized coupling construction in the proof of \hyperref[thm_oracle_psi]{Theorem~\ref*{thm_oracle_psi}} with radius $r_s\geq K$, perturbing treatment assignments outside $\mathcal N(i,r_s)$ leaves $\psi_{igt}^{\operatorname{est},\tau}(W_i;\boldsymbol{\kappa}_{gc0})$ strictly invariant. Consequently, for any $(H',H'')\in\mathcal P_n(h',h'';s)$ and $f'\in\mathcal L_{h'}$, $f''\in\mathcal L_{h''}$,
\begin{equation*}
\left|\Cov\left(f'(\psi_{H'}^\tau),f''(\psi_{H''}^\tau)\right)\right|\leq C\psi_{h',h''}(f',f'')\widetilde{\theta}_{t,n,s}^{\Delta},
\end{equation*}
for a finite constant $C<\infty$ independent of $n$ and $s$. Since $\sup_n \widetilde{\theta}_{t,n,s}^{\Delta} \to 0$ as $s\to\infty$, $\{\psi_{igt}^{\tau}(W_i;\boldsymbol{\kappa}_{gc0})\}_{i=1}^n$ is $\psi$-dependent. Moreover, by Lemma~A.3 of \citet{Kojevnikov2021}, $\psi$-dependence is preserved under finite linear combinations and vector stacking across all finitely many admissible $(g,t)$ pairs.
\end{proof}

\begin{proof}[\bf Proof of Theorem~\ref*{thm_asymptotic_normality}]
The componentwise asymptotic linear representation \eqref{asymptotic_linear_rep} follows directly from \hyperref[lemma_a2]{Lemma~\ref*{lemma_a2}}. To establish the joint limiting distribution \eqref{joint_clt}, note that since $T$ is fixed, the number of admissible $(g,t)$ pairs, $d_\tau$, is finite. Let $\boldsymbol{\Psi}^{\tau}_{t\geq g}(W_i)\in\mathbb R^{d_\tau}$ stack the influence functions across all admissible $(g,t)$ pairs, with covariance matrix $\boldsymbol{\Sigma}_n^\tau=\V\left(n^{-1/2}\sum_{i=1}^n\boldsymbol{\Psi}^{\tau}_{t\geq g}(W_i)\right)$.

By \hyperref[lem:IF_psi]{Lemma~\ref*{lem:IF_psi}}, any arbitrary finite linear combination of the components of $\boldsymbol{\Psi}^{\tau}_{t\geq g}(W_i)$ is $\psi$-dependent with dependence coefficient proportional to $\widetilde{\theta}_{t,n,s}^{\Delta}$. Furthermore, Assumption~\ref{as_oracle_moment} imposes a uniform $p$-th moment bound ($p>4$) on the oracle score contributions, while Assumptions~\ref{as_treat_ps}--\ref{as_score_smoothness} ensure that the first-step adjustment terms $\psi_{igt}^{\operatorname{est},\tau}(W_i;\boldsymbol{\kappa}_{gc0})$ are uniformly bounded and thus possess uniformly bounded $p$-th moments. Finally, Assumption~\ref{as_clt_rates} imposes the dependence-decay and neighbourhood-growth rate conditions required by Theorem~3.2 of \citet{Kojevnikov2021}. Applying Theorem~3.2 of \citet{Kojevnikov2021} together with the Cramér--Wold device therefore yields
\begin{equation}\label{eq:joint_clt}
\left(\boldsymbol{\Sigma}_n^\tau\right)^{-1/2}\frac{1}{\sqrt n}\sum_{i=1}^n\boldsymbol{\Psi}^{\tau}_{t\geq g}(W_i)\xrightarrow{d}\mathcal N\left(\mathbf 0,\mathbf I_{d_\tau}\right),
\end{equation}
provided that $\boldsymbol{\Sigma}_n^\tau$ is nonsingular with eigenvalues bounded away from zero and infinity. Stacking the $d_\tau$ componentwise representations from \hyperref[lemma_a2]{Lemma~\ref*{lemma_a2}} gives
\begin{equation*}
\sqrt n\left(\widehat{\boldsymbol{\tau}}^{2IPW}_{t\geq g}-\boldsymbol{\tau}_{t\geq g}\right)=\frac{1}{\sqrt n}\sum_{i=1}^n\boldsymbol{\Psi}^{\tau}_{t\geq g}(W_i)+o_p(1),
\end{equation*}
which combined with \eqref{eq:joint_clt} and Slutsky's theorem establishes \eqref{joint_clt}.
\end{proof}

\subsection{Explicit expressions for the influence functions}\label{sec:app_IF}

Here we provide the explicit expressions for the influence functions appearing in \hyperref[thm_asymptotic_normality]{Theorem~\ref*{thm_asymptotic_normality}} and \hyperref[lemma_a2]{Lemma~\ref*{lemma_a2}}:
\begin{allowdisplaybreaks}\begin{align}
&\psi^{ATT_0}_{igt}(W_i;\boldsymbol{\kappa}_{gc})=\psi^{G,1-S}_{igt}(W_i;\boldsymbol{\pi}_g)-\psi^{C,1-S}_{igt}(W_i;\boldsymbol{\gamma}_g,\boldsymbol{\pi}_C)+\psi^{\operatorname{est},ATT_0}_{igt}(W_i;\boldsymbol{\kappa}_{gc}),\label{psi_ATT0}\\
&\psi^{ATT_S}_{igt}(W_i;\boldsymbol{\kappa}_{gc})=\psi^{G,S}_{igt}(W_i;\boldsymbol{\pi}_g)-\psi^{C,1-S}_{igt}(W_i;\boldsymbol{\gamma}_g,\boldsymbol{\pi}_C)+\psi^{\operatorname{est},ATT_S}_{igt}(W_i;\boldsymbol{\kappa}_{gc}),\label{psi_ATTS}\\
&\psi^{AST}_{igt}(W_i;\boldsymbol{\pi}_g)=\psi^{G,S}_{igt}(W_i;\boldsymbol{\pi}_g)-\psi^{G,1-S}_{igt}(W_i;\boldsymbol{\pi}_g)+\psi^{\operatorname{est},AST}_{igt}(W_i;\boldsymbol{\pi}_g),\label{psi_AST}\\
&\psi^{ASN}_{it}(W_i;\boldsymbol{\pi}_C)=\psi^{S}_{itC}(W_i;\boldsymbol{\pi}_C)-\psi^{1-S}_{itC}(W_i;\boldsymbol{\pi}_C)+\psi^{\operatorname{est},ASN}_{itC}(W_i;\boldsymbol{\pi}_C),\label{psi_ASN}
\end{align}\end{allowdisplaybreaks}
where the oracle Hájek-centered components are given by
\small
\begin{allowdisplaybreaks}\begin{align}
&\nonumber \psi^{G,S}_{igt}(W_i;\boldsymbol{\pi}_g)=w_{ig}^{G,S}(W_i;\boldsymbol{\pi}_g)\left(\DeltaY-\E_n\left[\E\left[\left.w_{ig}^{G,S}(W_i;\boldsymbol{\pi}_g)\DeltaY\right|\X\right]\right]\right),\\
&\nonumber \psi^{G,1-S}_{igt}(W_i;\boldsymbol{\pi}_g)=w_{ig}^{G,1-S}(W_i;\boldsymbol{\pi}_g)\left(\DeltaY-\E_n\left[\E\left[\left.w_{ig}^{G,1-S}(W_i;\boldsymbol{\pi}_g)\DeltaY\right|\X\right]\right]\right),\\
&\nonumber \psi^{C,1-S}_{igt}(W_i;\boldsymbol{\gamma}_g,\boldsymbol{\pi}_C)=w_{ig}^{C,1-S}(W_i;\boldsymbol{\gamma}_g,\boldsymbol{\pi}_C)\left(\DeltaY-\E_n\left[\E\left[\left.w_{ig}^{C,1-S}(W_i;\boldsymbol{\gamma}_g,\boldsymbol{\pi}_C)\DeltaY\right|\X\right]\right]\right),\\
&\nonumber \psi^{S}_{itC}(W_i;\boldsymbol{\pi}_C)=w_{iC}^{S}(W_i;\boldsymbol{\pi}_C)\left(\DeltaY-\E_n\left[\E\left[\left.w_{iC}^{S}(W_i;\boldsymbol{\pi}_C)\DeltaY\right|\X\right]\right]\right),\\
&\nonumber \psi^{1-S}_{itC}(W_i;\boldsymbol{\pi}_C)=w_{iC}^{1-S}(W_i;\boldsymbol{\pi}_C)\left(\DeltaY-\E_n\left[\E\left[\left.w_{iC}^{1-S}(W_i;\boldsymbol{\pi}_C)\DeltaY\right|\X\right]\right]\right).
\end{align}\end{allowdisplaybreaks}
\normalsize
The terms $\psi^{\operatorname{est},\tau}$ account for the first-step estimation of the treatment and spillover propensity scores and are given by
\scriptsize
\begin{allowdisplaybreaks}\begin{align}
\nonumber \psi^{\operatorname{est},ATT_0}_{igt}(W_i;\boldsymbol{\kappa}_{gc})={}&\mathbf{l}_{ig}(W_i;\boldsymbol{\pi}_g)^\prime\E_n\left[\E\left[\left.\alpha_{ig}^{G,1-S}(W_i;\boldsymbol{\pi}_g)\dot p_g^S(\X;\boldsymbol{\pi}_g)\left(\DeltaY-\E_n\left[\E\left[\left.w_{ig}^{G,1-S}(W_i;\boldsymbol{\pi}_g)\DeltaY\right|\X\right]\right]\right)\right|\X\right]\right]\\
&\nonumber-\mathbf{l}_{iC}(W_i;\boldsymbol{\pi}_C)^\prime\E_n\left[\E\left[\left.\alpha_{ig}^{C,1-S}(W_i;\boldsymbol{\gamma}_g,\boldsymbol{\pi}_C)\dot p_C^S(\X;\boldsymbol{\pi}_C)\left(\DeltaY-\E_n\left[\E\left[\left.w_{ig}^{C,1-S}(W_i;\boldsymbol{\gamma}_g,\boldsymbol{\pi}_C)\DeltaY\right|\X\right]\right]\right)\right|\X\right]\right]\\
&-\mathbf{l}_{ig}(W_i;\boldsymbol{\gamma}_g)^\prime\E_n\left[\E\left[\left.\beta_{ig}^{C,1-S}(W_i;\boldsymbol{\gamma}_g,\boldsymbol{\pi}_C)\dot p_g(\X;\boldsymbol{\gamma}_g)\left(\DeltaY-\E_n\left[\E\left[\left.w_{ig}^{C,1-S}(W_i;\boldsymbol{\gamma}_g,\boldsymbol{\pi}_C)\DeltaY\right|\X\right]\right]\right)\right|\X\right]\right],\label{IF_est_ATT0}\\
\nonumber \psi^{\operatorname{est},ATT_S}_{igt}(W_i;\boldsymbol{\kappa}_{gc})={}&\mathbf{l}_{ig}(W_i;\boldsymbol{\pi}_g)^\prime\E_n\left[\E\left[\left.\alpha_{ig}^{G,S}(W_i;\boldsymbol{\pi}_g)\dot p_g^S(\X;\boldsymbol{\pi}_g)\left(\DeltaY-\E_n\left[\E\left[\left.w_{ig}^{G,S}(W_i;\boldsymbol{\pi}_g)\DeltaY\right|\X\right]\right]\right)\right|\X\right]\right]\\
&\nonumber-\mathbf{l}_{iC}(W_i;\boldsymbol{\pi}_C)^\prime\E_n\left[\E\left[\left.\alpha_{ig}^{C,1-S}(W_i;\boldsymbol{\gamma}_g,\boldsymbol{\pi}_C)\dot p_C^S(\X;\boldsymbol{\pi}_C)\left(\DeltaY-\E_n\left[\E\left[\left.w_{ig}^{C,1-S}(W_i;\boldsymbol{\gamma}_g,\boldsymbol{\pi}_C)\DeltaY\right|\X\right]\right]\right)\right|\X\right]\right]\\
&-\mathbf{l}_{ig}(W_i;\boldsymbol{\gamma}_g)^\prime\E_n\left[\E\left[\left.\beta_{ig}^{C,1-S}(W_i;\boldsymbol{\gamma}_g,\boldsymbol{\pi}_C)\dot p_g(\X;\boldsymbol{\gamma}_g)\left(\DeltaY-\E_n\left[\E\left[\left.w_{ig}^{C,1-S}(W_i;\boldsymbol{\gamma}_g,\boldsymbol{\pi}_C)\DeltaY\right|\X\right]\right]\right)\right|\X\right]\right],\label{IF_est_ATTS}\\
\nonumber \psi^{\operatorname{est},ASN}_{itC}(W_i;\boldsymbol{\pi}_C)={}&\mathbf{l}_{iC}(W_i;\boldsymbol{\pi}_C)^\prime\E_n\left[\E\left[\left.\alpha_{iC}^{S}(W_i;\boldsymbol{\pi}_C)\dot p_C^S(\X;\boldsymbol{\pi}_C)\left(\DeltaY-\E_n\left[\E\left[\left.w_{iC}^{S}(W_i;\boldsymbol{\pi}_C)\DeltaY\right|\X\right]\right]\right)\right|\X\right]\right]\\
&-\mathbf{l}_{iC}(W_i;\boldsymbol{\pi}_C)^\prime\E_n\left[\E\left[\left.\alpha_{iC}^{1-S}(W_i;\boldsymbol{\pi}_C)\dot p_C^S(\X;\boldsymbol{\pi}_C)\left(\DeltaY-\E_n\left[\E\left[\left.w_{iC}^{1-S}(W_i;\boldsymbol{\pi}_C)\DeltaY\right|\X\right]\right]\right)\right|\X\right]\right],\label{IF_est_ASN}\\
\nonumber \psi^{\operatorname{est},AST}_{igt}(W_i;\boldsymbol{\pi}_g)={}&\mathbf{l}_{ig}(W_i;\boldsymbol{\pi}_g)^\prime\E_n\left[\E\left[\left.\alpha_{ig}^{G,S}(W_i;\boldsymbol{\pi}_g)\dot p_g^S(\X;\boldsymbol{\pi}_g)\left(\DeltaY-\E_n\left[\E\left[\left.w_{ig}^{G,S}(W_i;\boldsymbol{\pi}_g)\DeltaY\right|\X\right]\right]\right)\right|\X\right]\right]\\
&-\mathbf{l}_{ig}(W_i;\boldsymbol{\pi}_g)^\prime\E_n\left[\E\left[\left.\alpha_{ig}^{G,1-S}(W_i;\boldsymbol{\pi}_g)\dot p_g^S(\X;\boldsymbol{\pi}_g)\left(\DeltaY-\E_n\left[\E\left[\left.w_{ig}^{G,1-S}(W_i;\boldsymbol{\pi}_g)\DeltaY\right|\X\right]\right]\right)\right|\X\right]\right].\label{IF_est_AST}
\end{align}\end{allowdisplaybreaks}
\normalsize
Here, $\mathbf{l}_{ig}(W_i;\boldsymbol{\gamma}_g)$ denotes the influence function associated with the first-step estimator of the treatment propensity score, while $\mathbf{l}_{ig}(W_i;\boldsymbol{\pi}_g)$ and $\mathbf{l}_{iC}(W_i;\boldsymbol{\pi}_C)$ denote the influence functions associated with the first-step estimators of the spillover propensity scores, as characterized in Assumptions~\ref{as_treat_ps} and~\ref{as_spill_ps}, respectively. Further, $\dot p(\boldsymbol{\eta})=\partial p(\boldsymbol{\eta})/\partial\boldsymbol{\eta}$, and
\begin{allowdisplaybreaks}\begin{align}
&\nonumber \alpha_{ig}^{G,S}(W_i;\boldsymbol{\pi}_g)=-\frac{\Gig\Si}{\left(\PspillG\right)^2}\Bigg/\E_n\left[\E\left[\left.\frac{\Gig\Si}{\PspillG}\right|\X\right]\right],\\
&\nonumber \alpha_{ig}^{G,1-S}(W_i;\boldsymbol{\pi}_g)=\frac{\Gig(1-\Si)}{\left(1-\PspillG\right)^2}\Bigg/\E_n\left[\E\left[\left.\frac{\Gig(1-\Si)}{1-\PspillG}\right|\X\right]\right],\\
&\nonumber \alpha_{ig}^{C,1-S}(W_i;\boldsymbol{\gamma}_g,\boldsymbol{\pi}_C)=\left(\frac{\Pggamma\C}{1-\Pggamma}\frac{1-\Si}{\left(1-\PspillC\right)^2}\right)\Bigg/\E_n\left[\E\left[\left.\frac{\Pggamma\C}{1-\Pggamma}\frac{1-\Si}{1-\PspillC}\right|\X\right]\right],\\
&\nonumber \beta_{ig}^{C,1-S}(W_i;\boldsymbol{\gamma}_g,\boldsymbol{\pi}_C)=\left(\frac{\C}{\left(1-\Pggamma\right)^2}\frac{1-\Si}{1-\PspillC}\right)\Bigg/\E_n\left[\E\left[\left.\frac{\Pggamma\C}{1-\Pggamma}\frac{1-\Si}{1-\PspillC}\right|\X\right]\right],\\
&\nonumber \alpha_{iC}^{S}(W_i;\boldsymbol{\pi}_C)=-\frac{\C\Si}{\left(\PspillC\right)^2}\Bigg/\E_n\left[\E\left[\left.\frac{\C\Si}{\PspillC}\right|\X\right]\right],\\
&\nonumber \alpha_{iC}^{1-S}(W_i;\boldsymbol{\pi}_C)=\frac{\C(1-\Si)}{\left(1-\PspillC\right)^2}\Bigg/\E_n\left[\E\left[\left.\frac{\C(1-\Si)}{1-\PspillC}\right|\X\right]\right].
\end{align}\end{allowdisplaybreaks}
\newpage
\section{Summarizing main parameters of interest}\label{Appendix_B}
\setcounter{theorem}{0}
\setcounter{corollary}{0}
\setcounter{equation}{0}
\renewcommand{\theequation}{B.\arabic{equation}}
\renewcommand{\thetheorem}{B.\arabic{theorem}}
\renewcommand{\thecorollary}{B.\arabic{corollary}}
\renewcommand{\thesubsection}{B.\arabic{subsection}}

In Section~\ref{Non_param_Ident}, we established nonparametric identification of the group-time causal parameters $ATT_0(g,t)$, $ATT_S(g,t)$, $AST(g,t)$, and $ASN(t)$. While these group-time parameters allow treatment and spillover effects to vary freely across treatment cohorts and calendar periods, empirical applications often require lower-dimensional summary measures that aggregate effects across cohorts or over time.

\sloppy Following \citet{Callaway2021}, for any $\tau(g,t)\in\{ATT_0(g,t),ATT_S(g,t),AST(g,t)\}$, we consider summary parameters of the form
\begin{equation}\label{agg_schemes}
\theta^\tau=\sum_{g\in\G}\sum_{t=g}^T w(g,t)\tau(g,t),
\end{equation}
where $w(g,t)$ are non-negative weights chosen to reflect the empirical question of interest. Since $ASN(t)$ varies only over calendar time, its aggregated counterpart is defined analogously as $\theta^{ASN}=\sum_{t=\underline{g}}^T w(t)ASN(t)$.

Different choices of $w(g,t)$ yield different summary parameters. For example, let $e=t-g\geq 0$ denote event time (time elapsed since treatment adoption). Under our conditional finite-population framework, the event-study weights are given by
\begin{equation*}
w_e^{es}(g,t)=\i\{g+e\leq T\}\i\{t-g=e\}\frac{\E_n\left[\E[\Gig\mid\X]\right]}{\sum_{g'\in\G}\i\{g'+e\leq T\}\E_n\left[\E[G_{ig'}\mid\X]\right]},
\end{equation*}
yielding the event-study parameter
\begin{equation*}
\theta_{es}^\tau(e)=\sum_{g\in\G}\i\{g+e\leq T\}\frac{\E_n\left[\E[\Gig\mid\X]\right]}{\sum_{g'\in\G}\i\{g'+e\leq T\}\E_n\left[\E[G_{ig'}\mid\X]\right]}\tau(g,g+e).
\end{equation*}
Thus, $\theta_{es}^\tau(e)$ averages the group-time effects observed at relative time $e$ across all cohorts observed for at least $e$ post-treatment periods, weighted by their relative cohort shares. Depending on the choice of $\tau(g,t)$, this aggregation summarizes the dynamic profile of direct treatment effects, treatment effects under interference, or spillover effects on treated units. Other aggregation schemes---including overall, cohort-specific, and calendar-time averages---can be constructed analogously; see \citet{Callaway2021} for a detailed taxonomy.

\subsection{Asymptotic theory for summary parameters}

Let $\theta^\tau$ denote a generic summary parameter of the form \eqref{agg_schemes}, and consider its plug-in estimator
\begin{equation}\label{agg_estimator}
\hat\theta^\tau=\sum_{g\in\G}\sum_{t=g}^T\hat w(g,t)\widehat{\tau}^{2IPW}(g,t),
\end{equation}
where $\hat w(g,t)$ is a consistent estimator of $w(g,t)$. We assume that, for each $g\in\G$ and $t\in\{g,\ldots,T\}$,
\begin{equation}\label{weight_ALR}
\sqrt{n}\left(\hat w(g,t)-w(g,t)\right)=\frac{1}{\sqrt{n}}\sum_{i=1}^n\xi_{gt}^w(W_i)+o_p(1),
\end{equation}
where $\E[\xi_{gt}^w(W_i)]=0$ and the array $\{\xi_{gt}^w(W_i)\}_{i=1}^n$ satisfies the moment and $\psi$-dependence conditions of \hyperref[thm_asymptotic_normality]{Theorem~\ref*{thm_asymptotic_normality}}. Condition~\eqref{weight_ALR} holds automatically for standard sample-share weights (such as $\hat w_e^{es}(g,t)$), for which $\xi_{gt}^w(W_i)$ is a uniformly bounded function of unit $i$'s own treatment cohort $G_i$ and is therefore independent across units.

\begin{corollary}\label{corollary_thetas}
Suppose that Assumptions~\ref{as_irreversibility}--\ref{as_clt_rates} and condition~\eqref{weight_ALR} hold. Then
\begin{equation*}
\sqrt{n}\left(\hat\theta^\tau-\theta^\tau\right)=\frac{1}{\sqrt{n}}\sum_{i=1}^n l^{w,\tau}(W_i)+o_p(1),
\end{equation*}
where
\begin{equation*}
l^{w,\tau}(W_i)=\sum_{g\in\G}\sum_{t=g}^T\left\{w(g,t)\psi_{igt}^\tau(W_i;\boldsymbol{\kappa}_{gc0})+\tau(g,t)\xi_{gt}^w(W_i)\right\},
\end{equation*}
and $\psi_{igt}^\tau(W_i;\boldsymbol{\kappa}_{gc0})$ is the influence function of $\widehat{\tau}^{2IPW}(g,t)$ defined in \eqref{psi_ATT0}--\eqref{psi_ASN}. Furthermore, let
\begin{equation*}
\sigma_{\theta^\tau,n}^2:=\V\left(\frac{1}{\sqrt{n}}\sum_{i=1}^n l^{w,\tau}(W_i)\right).
\end{equation*}
If $\sigma_{\theta^\tau,n}^2$ is bounded away from zero and infinity, then as $n\to\infty$,
\begin{equation*}
\sigma_{\theta^\tau,n}^{-1}\sqrt{n}\left(\hat\theta^\tau-\theta^\tau\right)\xrightarrow{d}\mathcal{N}(0,1).
\end{equation*}
\end{corollary} 

\hyperref[corollary_thetas]{Corollary~\ref*{corollary_thetas}} implies that standard errors and confidence intervals for summary parameters can be obtained by applying the network-HAC variance estimator in \eqref{cov_hac} to the estimated influence function $\hat l^{w,\tau}(W_i)$ or via the HAC Gaussian bootstrap procedure described in Section~\ref{Estimation}.

\begin{proof}
Using the identity $\hat a\hat b - ab = a(\hat b - b) + b(\hat a - a) + (\hat a - a)(\hat b - b)$ for each pair $(g,t)$, we have
\begin{equation}\label{decomp_theta}
\begin{aligned}
\sqrt{n}\left(\hat\theta^\tau-\theta^\tau\right)={}&\sum_{g\in\G}\sum_{t=g}^T w(g,t)\sqrt{n}\left(\widehat{\tau}^{2IPW}(g,t)-\tau(g,t)\right)+\sum_{g\in\G}\sum_{t=g}^T\tau(g,t)\sqrt{n}\left(\hat w(g,t)-w(g,t)\right)\\
&+\sqrt{n}\sum_{g\in\G}\sum_{t=g}^T\left(\hat w(g,t)-w(g,t)\right)\left(\widehat{\tau}^{2IPW}(g,t)-\tau(g,t)\right).
\end{aligned}
\end{equation}
By \hyperref[thm_asymptotic_normality]{Theorem~\ref*{thm_asymptotic_normality}} and \eqref{weight_ALR}, $\widehat{\tau}^{2IPW}(g,t)-\tau(g,t)=O_p(n^{-1/2})$ and $\hat w(g,t)-w(g,t)=O_p(n^{-1/2})$ for each $(g,t)$. Since $T$ is fixed, the number of $(g,t)$ pairs is finite, so the last sum in \eqref{decomp_theta} is $\sqrt{n}\,O_p(n^{-1})=o_p(1)$. Substituting the asymptotic linear representations from \hyperref[thm_asymptotic_normality]{Theorem~\ref*{thm_asymptotic_normality}} and \eqref{weight_ALR} into the first two sums of \eqref{decomp_theta} yields
\begin{align*}
\sqrt{n}\left(\hat\theta^\tau-\theta^\tau\right)&=\frac{1}{\sqrt{n}}\sum_{i=1}^n\sum_{g\in\G}\sum_{t=g}^T\left\{w(g,t)\psi_{igt}^{\tau}(W_i;\boldsymbol{\kappa}_{gc0})+\tau(g,t)\xi_{gt}^w(W_i)\right\}+o_p(1)\\
&=\frac{1}{\sqrt{n}}\sum_{i=1}^n l^{w,\tau}(W_i)+o_p(1).
\end{align*}
Finally, since $l^{w,\tau}(W_i)$ is a finite linear combination of $\psi_{igt}^{\tau}(W_i;\boldsymbol{\kappa}_{gc0})$ and $\xi_{gt}^w(W_i)$, it inherits their $\psi$-dependence and moment bounds by Lemma~A.3 of \citet{Kojevnikov2021}. Applying Theorem~3.2 of \citet{Kojevnikov2021} and Slutsky's theorem yields $\sigma_{\theta^\tau,n}^{-1}\sqrt{n}(\hat\theta^\tau-\theta^\tau)\xrightarrow{d}\mathcal{N}(0,1)$.
\end{proof}

\end{document}